\documentclass[a4paper,11pt]{article}

\PassOptionsToPackage{table,dvipsnames}{xcolor}

\usepackage{jheppub}

\usepackage[utf8]{inputenc}

\usepackage{xcolor}

\usepackage[colorlinks=true,
            citecolor=blue,
            linkcolor=blue]{hyperref}

\usepackage[normalem]{ulem}

\usepackage{amsmath,amssymb}
\usepackage{bm}

\usepackage{graphicx}
\usepackage{epsfig}
\usepackage{epstopdf}
\usepackage{subcaption}

\usepackage{url}
\usepackage{slashed}
\usepackage{multirow}
\usepackage{placeins}
\usepackage{soul}
\usepackage{comment}

\usepackage{array}
\usepackage{booktabs}
\usepackage{siunitx}
\usepackage{xspace}
\usepackage{mathtools}

\usepackage{hhline}

\usepackage{tikz}
\usetikzlibrary{
    trees,
    decorations.pathmorphing,
    decorations.markings
}

\usepackage[capitalise,english]{cleveref}
\crefname{appendix}{App.}{Apps.}

\newcommand\myshade{80}
\colorlet{mylinkcolor}{ForestGreen}
\colorlet{mycitecolor}{Red}
\colorlet{myurlcolor}{violet}

\hypersetup{
  linkcolor  = mylinkcolor!\myshade!black,
  citecolor  = mycitecolor!\myshade!black,
  urlcolor   = myurlcolor!\myshade!black,
  colorlinks = true
}

\definecolor{lightred}{rgb}{1,0.88,0.88}
\definecolor{jblue}{RGB}{20,50,100}
\definecolor{npurple}{RGB} {153, 51, 204}
\definecolor{wred}{RGB}{217,0,56}
\definecolor{white}{RGB}{255,255,255}

\definecolor{lightred}{rgb}{1,0.88,0.88}
\definecolor{lightyellow}{rgb}{1,0.96,0.75}
\definecolor{jblue}{RGB}{20,50,100}
\definecolor{npurple}{RGB} {153, 51, 204}
\definecolor{wred}{RGB}{217,0,56}
\definecolor{white}{RGB}{255,255,255}

\definecolor{korange}{RGB}{235, 80,  43}
\definecolor{korange2}{RGB}{245, 100,  63}
\definecolor{kyelloworange}{RGB}{255, 210,  110}
\definecolor{kyelloworange2}{RGB}{240, 170,  90}
\definecolor{kred}{RGB}{204,  102, 153}
\definecolor{kpurple}{RGB}{153,  61, 190}
\definecolor{kpurplelight}{RGB}{213,  161, 230}

\allowdisplaybreaks

\newcommand{\largeerr}[1]{\cellcolor{red!25}#1}

\newcommand{\alphas}{\alpha_s}
\newcommand{\alphaem}{\alpha_{\rm em}}

\newcommand{\mt}{m_t ^{\rm PS}}

\makeatletter
\gdef\@fpheader{}
\makeatother
\begin{document}


\title{New Physics in Disguise: Standard Model Parameters at a Tera-$Z$ Factory}

\author[a]{Admir Greljo,}
\emailAdd{admir.greljo@unibas.ch}

\author[b]{Victor Maura,}
\emailAdd{victor.maura\_breick@kcl.ac.uk}

\author[c]{Ben A. Stefanek,}
\emailAdd{bstefan@ific.uv.es}

\author[a,d]{and Alessandro Valenti}
\emailAdd{alessandro.valenti@uzh.ch}

\affiliation[a]{Department of Physics, University of Basel, Klingelbergstrasse 82, CH-4056 Basel, Switzerland}

\affiliation[b]{Physics Department, King’s College London, Strand, London, WC2R 2LS, United Kingdom}

\affiliation[c]{Instituto de F\'isica Corpuscular (IFIC), Consejo Superior de Investigaciones \\Cient\'ificas (CSIC) and Universitat de Val\`{e}ncia (UV), 46980 Valencia, Spain}

\affiliation[d]{Physik-Institut, Universit\"at Z\"urich, CH-8057 Z\"urich, Switzerland}

\date{\today}


\abstract{
A Tera-$Z$ factory will measure electroweak precision observables so accurately that the precision of the Standard Model parameters entering their predictions, notably $m_t$, $\alpha_s$ and $\alpha_{\rm em}$, becomes a limiting factor. Within the SM, this is an opportunity: a global fit to the projected FCC-ee $Z$- and $W$-pole data determines these parameters far better than projected independent determinations. Beyond the SM, it is a caveat: new physics aligned with a SM parameter variation can be absorbed into its fitted value, and the sensitivity is then limited by the independent determination. We identify these approximately flat directions and the models that populate them. Correlated corrections to the $\rho$ parameter and the $Zb\bar b$ vertex mimic $m_t$, precisely the pattern predicted by classic solutions to the electroweak hierarchy problem. For composite top partners, stops and the heavy Higgs doublet of the MSSM, omitting the $t\bar t$ threshold run reduces the mass reach by factors of up to three. Flavor universal shifts of the quark couplings to the $Z$ boson mimic $\alpha_s$, while the oblique parameters, in particular $\widehat S$ and $Y$, mimic $\alpha_{\rm em}$ unless large-angle Bhabha scattering is used to disentangle them. The top threshold scan and improved lattice inputs are therefore integral to the new physics case of the Tera-$Z$ program.
}

\maketitle


\section{Introduction}
\label{sec:intro}

Radiative corrections to electroweak precision observables (EWPOs) provide sensitivity to Standard Model (SM) parameters beyond the electroweak gauge sector, enabling their indirect determination. A notable example is the constraint on the top quark mass obtained before its discovery at the Tevatron. Measurements of the $Z$ lineshape, forward-backward asymmetries, and the partial-width ratio $R_b$ at LEP~\cite{ALEPH:2005ab}, together with left--right asymmetries measured at SLC~\cite{SLD:1994cex}, constrained $m_t$ through its contributions to gauge-boson self-energies and the $Zb\bar b$ vertex. The resulting global electroweak fit favored a top quark mass range subsequently confirmed by direct measurements, providing a quantitative test of the SM beyond tree level~\cite{Jacobsen:1994ct,CDF:1995wbb,D0:1995jca}. This success shows how precision measurements can determine the properties of particles beyond the experiment's direct production reach.

Future $e^+e^-$ colliders offer the opportunity to extend this program to substantially greater precision. In particular, the large samples of electroweak bosons envisaged at FCC-ee would enable precise measurements of their masses, widths, and couplings~\cite{FCC:2025lpp}. These measurements are also sensitive, through radiative corrections, to other SM parameters such as $m_t$ and $\alpha_s(m_Z)$. Extracting $\alpha_s$ from hadronic $Z$ and $W$ decays provides an established example, with prospects for substantial improvements at future facilities~\cite{dEnterria:2020cpv}. More generally, the precision attainable from an electroweak fit can rival or even surpass that expected from independent measurements or theoretical calculations, as already noted in previous studies \cite{TLEPDesignStudyWorkingGroup:2013myl,Freitas:2019bre, deBlas:2026vrz}. Assessing this potential requires comparisons with projected experimental and theoretical progress, 
including lattice determinations of $\alpha_s$~\cite{DallaBrida:2025ymw} and calculations of the hadronic contribution to the running electromagnetic coupling~\cite{Conigli:2026stl}.

The theoretical prediction for an EWPO depends on the parameters of the theory used to interpret the measurement. Within the SM, uncertainties on parameters determined from independent measurements or calculations induce correlated parametric uncertainties in the predictions of EWPOs. These are distinct from uncertainties due to missing higher-order corrections. If parametric uncertainties exceed experimental errors, this does not, by itself, establish an irreducible limitation within the SM: the same sensitivity can allow electroweak data to improve parameter determination. A simultaneous fit, however, is needed to establish the attainable precision. The distinction between input parameters and fitted quantities is consequently a choice in organizing the analysis; the physical information resides in the measured observables and the relations among them predicted by the model~\cite{Wells:2014pga}.

When interactions beyond the Standard Model (BSM) are admitted, these predictions depend on additional parameters, such as the Wilson coefficients of higher-dimensional operators in the SM effective field theory (SMEFT). Their effects must be included consistently in the relations between observables and in the extraction of constraints \cite{Han:2004az,Falkowski:2014tna,Berthier:2015oma,Berthier:2015gja,Haisch:2026eyq}. A BSM contribution can produce approximately the same pattern of shifts in the EW observables as a variation of the SM parameters, creating a degeneracy in their simultaneous determination. BSM contributions of this type can be weakly constrained even when the corresponding SM parameter is precisely determined in an SM-only fit. The resulting parameter constraints therefore cannot be reused as independent inputs in a BSM analysis of the same electroweak data.

Independent parameter determinations can provide a prior that restricts the shifts that compensate BSM contributions in the electroweak fit. For the top mass, a scan across the $t\bar t$ production threshold provides such information through the energy dependence of the production cross section. Its precision depends on higher-order corrections in the nonrelativistic QCD calculation of the threshold cross section, as well as experimental uncertainties and correlations with parameters such as $\alpha_s$~\cite{Defranchis:2025auz, Bai:2025buy}. Comparing electroweak fits with and without this information determines how BSM sensitivity depends on the threshold mass constraint. This comparison is particularly relevant to proposed staged programs in which the top-threshold run is deferred or omitted~\cite{Blondel:2026mdc}.

In this work, we quantify the precision of SM parameter determinations and their impact on BSM sensitivity using projected FCC-ee electroweak measurements. We consider several scenarios for theoretical uncertainties on the EWPO predictions and their extraction from data~\cite{deBlas:2026vrz}. Within the SM, these measurements can substantially improve the independent parameter determinations assumed in the analysis. For example, in an idealized benchmark retaining only experimental EWPO uncertainties, the projected FCC-ee program producing $6\times10^{12}$ $Z$ bosons yields absolute uncertainties of $6\times10^{-6}$ on $\alpha_s(m_Z)$ and $12\,\mathrm{MeV}$ on $m_t^{\rm PS}$ without a top-threshold scan. These results represent an improvement by about a factor of 20 over the uncertainties of $10^{-4}$ and $250\,\mathrm{MeV}$, respectively, that are currently assumed for pre-FCC independent determinations.

We then show that concrete BSM models can populate the approximately flat directions of the electroweak fit. Models addressing the electroweak hierarchy problem provide the most consequential examples, as they typically come with new states whose contributions to EWPOs can resemble shifts in the top quark mass. The two-Higgs-doublet (2HDM) sector of the minimal supersymmetric SM (MSSM) generates radiative corrections to the $Zb\bar b$ vertex that can be partially absorbed into a top mass shift, with $m_W$ providing complementary information to distinguish the two effects~\cite{Greljo:2025ggc}. A singlet top partner, representative of those in composite Higgs models~\cite{DeSimone:2012fs}, produces an even more closely aligned pattern: its tree-level modification of the $Zt\bar t$ interaction induces correlated 1-loop corrections to $m_W$ and the $Zb\bar b$ vertex that approximately reproduce the SM's leading $m_t^2$ dependence. We find that omitting the top-threshold scan reduces the mass reach at fixed couplings by factors approaching three for top partners and two for both the 2HDM and top squarks. The $t\bar t$ threshold run therefore plays a critical role in probing models that can stabilize the electroweak scale.

Analogous degeneracies arise for $\alpha_s$ and $\alphaem$. At tree level, a custodial $U+D$ vectorlike quark model generates flavor universal shifts in the hadronic $Z$ and $W$ couplings whose effects on EWPOs can mimic a change in $\alpha_s$. Allowing $\alpha_s$ to vary within its projected independent uncertainty can reduce BSM scale sensitivity by more than a factor of two. For $\alphaem$, analogous degeneracies arise with the oblique parameters $\widehat S$ and $Y$~\cite{Barbieri:2004qk}, reducing the new physics scale reach by almost a factor of two unless large-angle Bhabha scattering at the $Z$-pole is included~\cite {Riembau:2025ppc}.

The paper is organized as follows. In \cref{sec:SMfit}, we set up the SM electroweak fit, quantify the parametric uncertainties of the EWPOs, and determine the precision attainable on the SM parameters. \cref{sec:NP} is devoted to the interplay with new physics (NP): after estimating the theoretical maximal loss of sensitivity, we examine the approximately flat directions associated with the top quark mass (\cref{sec:mt}), the strong coupling (\cref{sec:alphas}) and the electromagnetic coupling (\cref{sec:alphaem}), identifying their SMEFT description and explicit, ultraviolet (UV) complete models that populate them. Our conclusions and a summary of the results in \cref{tab:summary} appear in \cref{sec:conc}. Further details of the analysis are provided in the appendices.

\section{Standard Model Electroweak Fit}
\label{sec:SMfit}

The SM predictions for EWPOs depend on the gauge couplings, particle masses, and electroweak vacuum expectation value (VEV). In principle, these parameters could be simultaneously determined through a global analysis of all experimental measurements available in particle physics. In practice, certain observables provide particularly precise determinations of individual parameters or their combinations, making them natural reference determinations for an electroweak analysis. A familiar example is muon decay, which determines $G_F$ with an exceptional precision of 0.5 parts per million and allows the electroweak VEV to be expressed in terms of this observable by inverting the relation $G_F\propto v^{-2}(1+\dots)$. More generally, the choice of observables used to determine the SM parameters defines an electroweak input scheme, a well-established framework in electroweak precision physics that has been extensively developed in both the SM and the SMEFT~\cite{Sirlin:1980nh,Hollik:1988ii,Langacker:1991zr,Altarelli:1997et,Han:2004az,Wells:2005vk,Falkowski:2014tna,Falkowski:2017pss,Brivio:2017vri}.

The expected precision of future electroweak measurements places increasingly stringent demands on these reference determinations. The parameters entering the EWPO predictions are currently constrained through a variety of measurements and theoretical calculations, with different prospects for future improvement~\cite{ParticleDataGroup:2026mpi}. However, even with substantial progress, residual uncertainties in $\alphas$, $\alphaem$, $m_t$, and $m_Z$ can induce EWPO uncertainties that exceed the projected experimental errors in FCC-ee, potentially limiting the sensitivity to NP.

We employ the $\{\alpha(0),G_F,m_Z\}$ electroweak input scheme and use the 2-loop SM predictions for EWPOs from Refs.~\cite{Awramik:2003rn, Awramik:2006uz, Dubovyk:2019szj}, expressed through fitted parametrizations of their dependence on the SM parameters.\footnote{These include the QCD corrections to $\Delta\rho$ up to $\mathcal{O}(\alpha_t\alpha_s^3)$. Effects of the $t\bar t$ threshold and of toponium on EWPOs~\cite{Kniehl:1992dx,Bai:2025buy} are therefore already accounted for: $\Delta\rho$ is determined by vacuum polarizations at $q^2=0$, far below threshold, where the bound-state and continuum contributions are reproduced order by order in perturbation theory~\cite{Smith:1994ev,Melnikov:2014lwa}.} We fix $\alpha(0)$ and $G_F$ to their measured values and parametrize electromagnetic running through $\alphaem\equiv\alpha(m_Z^2)=\alpha(0)/[1-\Delta\alpha(m_Z^2)]$. We also define $\alphas\equiv\alpha_s^{(5),\overline{\mathrm{MS}}}(m_Z)$, with further details given in \cref{app:input}.

The second column of \cref{tab:inputs} lists the assumed uncertainties of the parameter determinations used later as constraints in the fit, which we refer to as \emph{reference uncertainties}. Throughout, $\sigma(p)$ denotes the one standard deviation uncertainty on a SM input parameter $p$, corresponding to a one-dimensional 68\% confidence interval in the Gaussian approximation, while $\delta p$ denotes its absolute variation. These determinations come from external measurements and calculations, as well as dedicated FCC-ee measurements. We include them in all fits and treat the $t\bar t$ threshold scan as a separate contribution to the likelihood, allowing us to assess the impact of its possible exclusion from the FCC-ee program~\cite{Blondel:2026mdc,Celada:2026ite}.

For the $Z$- and $W$-pole observables collected in \cref{tab:EWPOs}, we adopt three uncertainty scenarios following  \cite{Greljo:2025ggc}, with the theoretical uncertainties updated according to Ref.~\cite{deBlas:2026vrz}. In particular, ``CONS'' assumes conservative estimates of the theoretical uncertainties due to missing higher orders and the extraction of pseudo-observables from data, while ``AGGR'' assumes more aggressive progress in higher-order perturbative calculations. ``EXP'' retains only the combined statistical and systematic experimental uncertainties~\cite{FCC:2025lpp,Selvaggi:2025kmd} and thus represents the most optimistic benchmark.

\begin{table}[!htb]
\centering
\small
\setlength{\tabcolsep}{5pt}
\renewcommand{\arraystretch}{1.2}

\newcommand{\refcell}[2]{%
  \begin{tabular}[t]{@{}c@{}}
    $#1$\\[-1ex]
    {\scriptsize #2}
  \end{tabular}%
}

\begin{tabular}{@{}l|c|cc|cc|cc@{}}
\toprule
&
\multirow{2}{*}{\shortstack{Reference\\uncertainty}}
& \multicolumn{2}{c|}{CONS}
& \multicolumn{2}{c|}{AGGR}
& \multicolumn{2}{c}{EXP} \\

\noalign{\vskip-\aboverulesep}
\cmidrule(lr){3-4}
\cmidrule(lr){5-6}
\cmidrule(lr){7-8}
\noalign{\vskip-\belowrulesep}

Parameter &
& with $t\bar t$ & no $t\bar t$
& with $t\bar t$ & no $t\bar t$
& with $t\bar t$ & no $t\bar t$ \\
\midrule

$\sigma(\alphas)\times10^{4}$
& \refcell{1.0}{(future lattice)}
& $0.67$ & $0.68$
& $0.17$ & $0.17$
& $0.060$ & $0.060$ \\[0.7ex]

$\sigma(\alphaem)/\alphaem\times10^{5}$
& \refcell{3\,(1)}{(future lattice)}
& $1.2$ & $1.7$
& $0.29$ & $0.46$
& $0.21$ & $0.22$ \\[0.7ex]

$\sigma(m_t^{\rm PS})$ [MeV]
& \refcell{250}{(HL-LHC)}
& $25$ & $151$
& $6.4$ & $50$
& $5.6$ & $12$ \\[0.7ex]

$\sigma(m_Z)$ [MeV]
& \refcell{0.10}{(FCC-ee $Z$ lineshape)}
& $0.10$ & $0.10$
& $0.09$ & $0.10$
& $0.07$ & $0.07$ \\[0.7ex]

\bottomrule
\end{tabular}

\caption{Reference uncertainties on SM input parameters (second column) and
marginalized uncertainties obtained from the global SM electroweak fit in the
CONS, AGGR, and EXP scenarios, with and without the FCC-ee $t\bar t$ threshold
scan. The reference uncertainties are included as priors in every fit.
For $\alphaem$, the entry $3\,(1)$ denotes a relative reference uncertainty of
$3\times10^{-5}$ in CONS and $1\times10^{-5}$ in AGGR and EXP.
When included, the threshold likelihood retains the correlation between
$m_t^{\rm PS}$ and $\alphas$, with an effective theory uncertainty of $25$ MeV
on $m_t^{\rm PS}$ in CONS and negligible theory uncertainty in AGGR and EXP.
The EXP fits additionally include the large-angle Bhabha ratios of
Ref.~\cite{Riembau:2025ppc}.}
\label{tab:inputs}
\end{table}

\begin{table}[!htbp]
\centering
\captionsetup{font=small}
\small
\setlength{\tabcolsep}{3.5pt}
\renewcommand{\arraystretch}{1.05}

\newcommand{\ewpocell}[2]{%
  \parbox[t]{3em}{\centering
    \setlength{\baselineskip}{10.5pt}%
    #1\\#2\par\vspace{0.25pt}}%
}

\begin{tabular*}{\linewidth}{@{\extracolsep{\fill}}l|ccc|ccc|ccc@{}}
\toprule
& \multicolumn{3}{c|}{CONS}
& \multicolumn{3}{c|}{AGGR}
& \multicolumn{3}{c}{EXP} \\[2pt]

\multirow{2}{*}{Observable}
& \multirow{2}{*}{\small\shortstack{exp.\,+\,th.\\cons.}} & \multicolumn{2}{c|}{\small + parametric}
& \multirow{2}{*}{\small\shortstack{exp.\,+\,th.\\aggr.}} & \multicolumn{2}{c|}{\small + parametric}
& \multirow{2}{*}{\small exp.} & \multicolumn{2}{c}{\small + parametric} \\
\noalign{\vskip-\aboverulesep}
\cmidrule(lr){3-4}
\cmidrule(lr){6-7}
\cmidrule(lr){9-10}
\noalign{\vskip-\belowrulesep}
& & with $t\bar t$ & no $t\bar t$
& & with $t\bar t$ & no $t\bar t$
& & with $t\bar t$ & no $t\bar t$ \\[2pt]
\midrule
\multicolumn{10}{@{}l}{\small{\itshape Relative uncertainties} ($10^{-5}$)}  \\[2pt]

$R_e$
& 6.1 & \ewpocell{6.9}{$(\alpha_s)$} & \ewpocell{6.9}{$(\alpha_s)$}
& 1.0 & \largeerr{\ewpocell{3.3}{$(\alpha_s)$}} & \largeerr{\ewpocell{3.3}{$(\alpha_s)$}}
& 0.41 & \largeerr{\ewpocell{3.1}{$(\alpha_s)$}} & \largeerr{\ewpocell{3.2}{$(\alpha_s)$}} \\[2pt]

$R_\mu$
& 6.1 & \ewpocell{6.9}{$(\alpha_s)$} & \ewpocell{6.9}{$(\alpha_s)$}
& 1.0 & \largeerr{\ewpocell{3.3}{$(\alpha_s)$}} & \largeerr{\ewpocell{3.3}{$(\alpha_s)$}}
& 0.33 & \largeerr{\ewpocell{3.1}{$(\alpha_s)$}} & \largeerr{\ewpocell{3.2}{$(\alpha_s)$}} \\[2pt]

$R_\tau$
& 6.1 & \ewpocell{6.9}{$(\alpha_s)$} & \ewpocell{6.9}{$(\alpha_s)$}
& 1.0 & \largeerr{\ewpocell{3.3}{$(\alpha_s)$}} & \largeerr{\ewpocell{3.3}{$(\alpha_s)$}}
& 0.35 & \largeerr{\ewpocell{3.1}{$(\alpha_s)$}} & \largeerr{\ewpocell{3.2}{$(\alpha_s)$}} \\[2pt]

$R_b$
& 22 & \ewpocell{22}{$(m_t)$} & \ewpocell{22}{$(m_t)$}
& 4.5 & \ewpocell{4.5}{$(\alpha_s)$} & \ewpocell{6.0}{$(m_t)$}
& 0.20 & \largeerr{\ewpocell{0.30}{$(\alpha_s)$}} & \largeerr{\ewpocell{3.9}{$(m_t)$}} \\[2pt]

$R_c$
& 99 & \ewpocell{99}{$(\alpha_s)$} & \ewpocell{99}{$(m_t)$}
& 20 & \ewpocell{20}{$(\alpha_s)$} & \ewpocell{20}{$(m_t)$}
& 0.26 & \largeerr{\ewpocell{1.2}{$(\alpha_s)$}} & \largeerr{\ewpocell{2.0}{$(m_t)$}} \\[2pt]

$R_s {}^{\dagger}$
& 21 & \ewpocell{21}{$(\alpha_s)$} & \ewpocell{21}{$(\alpha_s)$}
& 4.5 & \ewpocell{4.6}{$(\alpha_s)$} & \ewpocell{4.6}{$(\alpha_s)$}
& 1.1 & \ewpocell{1.3}{$(\alpha_s)$} & \ewpocell{1.5}{$(\alpha_s)$} \\[2pt]

$A_{\rm FB}^e$
& 277 & \ewpocell{297}{$(\alpha_{\rm em})$} & \ewpocell{307}{$(\alpha_{\rm em})$}
& 26 & \largeerr{\ewpocell{45}{$(\alpha_{\rm em})$}} & \largeerr{\ewpocell{91}{$(m_t)$}}
& 25 & \largeerr{\ewpocell{44}{$(\alpha_{\rm em})$}} & \largeerr{\ewpocell{91}{$(m_t)$}} \\[2pt]

$A_{\rm FB}^\mu$
& 277 & \ewpocell{297}{$(\alpha_{\rm em})$} & \ewpocell{307}{$(\alpha_{\rm em})$}
& 22 & \largeerr{\ewpocell{42}{$(\alpha_{\rm em})$}} & \largeerr{\ewpocell{90}{$(m_t)$}}
& 21 & \largeerr{\ewpocell{42}{$(\alpha_{\rm em})$}} & \largeerr{\ewpocell{89}{$(m_t)$}} \\[2pt]

$A_{\rm FB}^\tau$
& 277 & \ewpocell{297}{$(\alpha_{\rm em})$} & \ewpocell{307}{$(\alpha_{\rm em})$}
& 24 & \largeerr{\ewpocell{43}{$(\alpha_{\rm em})$}} & \largeerr{\ewpocell{90}{$(m_t)$}}
& 23 & \largeerr{\ewpocell{43}{$(\alpha_{\rm em})$}} & \largeerr{\ewpocell{90}{$(m_t)$}} \\[2pt]

$A_{\rm FB}^b$
& 49 & \largeerr{\ewpocell{73}{$(\alpha_{\rm em})$}} & \largeerr{\ewpocell{83}{$(\alpha_{\rm em})$}}
& 6.9 & \largeerr{\ewpocell{20}{$(\alpha_{\rm em})$}} & \largeerr{\ewpocell{44}{$(m_t)$}}
& 5.5 & \largeerr{\ewpocell{19}{$(\alpha_{\rm em})$}} & \largeerr{\ewpocell{44}{$(m_t)$}} \\[2pt]

$A_{\rm FB}^c$
& 52 & \largeerr{\ewpocell{78}{$(\alpha_{\rm em})$}} & \largeerr{\ewpocell{89}{$(\alpha_{\rm em})$}}
& 11 & \largeerr{\ewpocell{23}{$(\alpha_{\rm em})$}} & \largeerr{\ewpocell{49}{$(m_t)$}}
& 9.6 & \largeerr{\ewpocell{22}{$(\alpha_{\rm em})$}} & \largeerr{\ewpocell{49}{$(m_t)$}} \\[2pt]

$A_{\rm FB}^{s} {}^{\dagger}$
& 52 & \largeerr{\ewpocell{75}{$(\alpha_{\rm em})$}} & \largeerr{\ewpocell{85}{$(\alpha_{\rm em})$}}
& 11 & \largeerr{\ewpocell{21}{$(\alpha_{\rm em})$}} & \largeerr{\ewpocell{45}{$(m_t)$}}
& 10 & \largeerr{\ewpocell{21}{$(\alpha_{\rm em})$}} & \largeerr{\ewpocell{45}{$(m_t)$}} \\[2pt]

$A_e^{\tau{\rm pol}} {}^{\dagger}$
& 40 & \largeerr{\ewpocell{66}{$(\alpha_{\rm em})$}} & \largeerr{\ewpocell{77}{$(\alpha_{\rm em})$}}
& 14 & \largeerr{\ewpocell{23}{$(\alpha_{\rm em})$}} & \largeerr{\ewpocell{46}{$(m_t)$}}
& 14 & \largeerr{\ewpocell{23}{$(\alpha_{\rm em})$}} & \largeerr{\ewpocell{46}{$(m_t)$}} \\[2pt]

$A_\tau^{\tau{\rm pol}} {}^{\dagger}$
& 144 & \ewpocell{153}{$(\alpha_{\rm em})$} & \ewpocell{158}{$(\alpha_{\rm em})$}
& 136 & \ewpocell{137}{$(\alpha_{\rm em})$} & \ewpocell{143}{$(m_t)$}
& 136 & \ewpocell{137}{$(\alpha_{\rm em})$} & \ewpocell{143}{$(m_t)$} \\[2pt]

\midrule
\multicolumn{10}{@{}l}{\small\itshape Absolute uncertainties} \\[2pt]

$\Gamma_Z$ [MeV]
& 0.088 & \ewpocell{0.11}{$(\alpha_s)$} & \ewpocell{0.12}{$(m_t)$}
& 0.020 & \largeerr{\ewpocell{0.058}{$(\alpha_s)$}} & \largeerr{\ewpocell{0.081}{$(m_t)$}}
& 0.013 & \largeerr{\ewpocell{0.055}{$(\alpha_s)$}} & \largeerr{\ewpocell{0.079}{$(m_t)$}} \\[2pt]

$\sigma_{\rm had}^0$ [pb]
& 2.5 & \ewpocell{2.6}{$(\alpha_s)$} & \ewpocell{2.6}{$(\alpha_s)$}
& 0.85 & \ewpocell{0.99}{$(\alpha_s)$} & \ewpocell{1.0}{$(\alpha_s)$}
& 0.80 & \ewpocell{0.95}{$(\alpha_s)$} & \ewpocell{0.97}{$(\alpha_s)$} \\

\midrule

$m_W$ [MeV]
& 1.2 & \ewpocell{1.3}{$(\alpha_{\rm em})$} & \largeerr{\ewpocell{2.0}{$(m_t)$}}
& 0.26 & \ewpocell{0.34}{$(\alpha_{\rm em})$} & \largeerr{\ewpocell{1.5}{$(m_t)$}}
& 0.24 & \ewpocell{0.33}{$(\alpha_{\rm em})$} & \largeerr{\ewpocell{1.5}{$(m_t)$}} \\[2pt]

$\Gamma_W{}^\dagger$ [MeV]
& 0.45 & \ewpocell{0.45}{$(\alpha_s)$} & \ewpocell{0.47}{$(m_t)$}
& 0.34 & \ewpocell{0.34}{$(\alpha_s)$} & \ewpocell{0.36}{$(m_t)$}
& 0.34 & \ewpocell{0.34}{$(\alpha_s)$} & \ewpocell{0.36}{$(m_t)$} \\

\bottomrule
\end{tabular*}

\caption{Projected EWPO uncertainties at FCC-ee. Within each scenario,
the first column combines experimental and nonparametric theory uncertainties,
with the latter omitted in EXP. The remaining columns add parametric uncertainties
in quadrature, with and without the $t\bar t$ threshold run. Parentheses identify
the dominant parametric source; red cells indicate that the combined parametric
uncertainty is at least as large as the first-column uncertainty.
We assume top-mass priors of $\sigma(m_t^{\rm PS})=25$~MeV
in CONS and $6.8$~MeV in AGGR and EXP with the threshold run, and $250$~MeV
from HL-LHC without it. Other input uncertainties are given in \cref{tab:inputs}.
Daggers mark approximations described in \cref{app:input}.}
\label{tab:EWPOs}
\end{table}

\Cref{tab:EWPOs} illustrates how the reference uncertainties propagate into individual EWPO predictions. For each scenario, the first column combines the experimental uncertainties with the assumed nonparametric theoretical ones. The next two columns additionally include the propagated parametric uncertainties, with and without the information provided by the $t\bar t$ threshold scan. A detailed breakdown is given in \cref{app:input}. We now discuss the individual parameter determinations and their impact on the EWPOs.

\begin{itemize}

\item \textbf{Strong coupling, $\alphas$.}
The sensitivity to $\alphas$ arises primarily from QCD corrections to the hadronic $Z$ widths. Its uncertainty consequently induces correlated shifts in the leptonic ratios $R_\ell=\Gamma_{\rm had}/\Gamma_\ell$, $\Gamma_Z$ and $\sigma_{\rm had}^0$. For FCC-ee, we adopt the optimistic lattice projection $\sigma(\alphas)=10^{-4}$ of~\cite{dEnterria:2022hzv, deBlas:2025gyz} as our reference determination; other projected determinations are either less precise or rely on $Z$-pole data~\cite{dEnterria:2022hzv}. Even at this precision, however, the propagated uncertainty dominates the error budget for several observables, especially the leptonic ratios and $\Gamma_Z$ in AGGR and EXP.

\item \textbf{Electromagnetic coupling, $\alphaem$.}
In our convention, the uncertainty in $\alphaem$ is associated with QED running from the Thomson limit to $m_Z$ and is dominated by the hadronic vacuum polarization contribution.
Lattice QCD provides an independent determination of this contribution,
complementing dispersive evaluations based on
$e^+e^-\to\mathrm{hadrons}$ data~\cite{Davier:2019can,Keshavarzi:2019abf}, although the two exhibit significant tensions at space-like momenta \cite{Conigli:2025qvh,Conigli:2026stl}.
Motivated by the improvement scenarios discussed
in \cite{Conigli:2026stl}, we adopt $\sigma(\alphaem)/\alphaem= 3\times10^{-5}$ in CONS and 
$1\times 10^{-5}$ in AGGR and EXP. These are benchmarks for future precision, with the more ambitious target requiring substantial improvements in both the lattice calculation and the perturbative evolution to the $Z$ scale.

The $\alphaem$ uncertainty propagates into the effective weak mixing angle through
the electroweak input relations and radiative corrections to the
$Zf\bar f$ couplings \cite{Wells:2005vk}. Its impact is especially pronounced for the
forward-backward asymmetries $A_{\rm FB}^f$, whose sensitivity to the
mixing angle is enhanced by the small charged-lepton vector coupling.

\item \textbf{Top quark mass, $\mt$.}
The top mass enters EWPOs through custodial-breaking radiative corrections, notably $\Delta\rho\propto m_t^2$. These affect the predictions for $m_W$ and the weak mixing angle through the muon decay correction $\Delta r$~\cite{Wells:2005vk}, as well as the $Zf\bar f$ couplings. Additional flavor non-universal corrections to the $Zb\bar b$ vertex that also scale as $m_t^2$ are particularly important for $R_b$. The precision of the top mass determination therefore affects several distinct observables.

For this parameter, we employ the potential-subtracted mass $m_t^{\rm PS}$~\cite{Beneke:1998rk, Beneke:2013jia, Beneke:2024sfa}, retaining the $\alphas$ dependence of its conversion to the pole mass entering the SM predictions (see \cref{app:input} for more details about the conversion). As a baseline, we assume a projected HL-LHC determination of $\sigma(m_t^{\rm PS})=250$ MeV~\cite{Schwienhorst:2022yqu}, which we include in all scenarios. When the FCC-ee $t\bar t$ threshold scan is included, we use the likelihood of Ref.~\cite{Defranchis:2025auz}, marginalized over $y_t$ and $\Gamma_t$ and retaining the correlation between $m_t^{\rm PS}$ and $\alphas$. We assume negligible theory uncertainty on the threshold cross section in AGGR and EXP, while in CONS we include it as an effective $25$ MeV uncertainty on the extracted $m_t^{\rm PS}$ \cite{deBlas:2025gyz}. Combining this likelihood with the lattice $\alphas$ constraint yields a reference top mass precision of approximately $6.8$ MeV in AGGR and EXP, and $25$ MeV in CONS.\footnote{These marginalized mass uncertainties are used for the illustrative propagation in \cref{tab:EWPOs}. The simultaneous fits in \cref{tab:inputs} retain the full correlated threshold likelihood.} Without the threshold scan, \cref{tab:EWPOs} shows that the reference top mass uncertainty becomes a leading parametric contribution to several EWPOs, notably $R_b$, $m_W$, and $A_{\rm FB}^f$.

\item \textbf{$Z$-boson mass, $m_Z$.}
The projected FCC-ee lineshape precision, $\sigma(m_Z)= 0.1$~MeV~\cite{FCC:2025lpp}, provides the mass entering the predictions for the other EWPOs. Its propagated uncertainty remains below the total uncertainty for each observable considered here.

\item \textbf{Bottom and charm quark masses, $m_b$ and $m_c$.}
Apart from the top quark, fermion masses enter EWPOs mainly through mass-suppressed corrections to the hadronic $Z$ widths. We find these effects important only for the bottom and charm quarks. Using the latest weighted averages from PDG~\cite{ParticleDataGroup:2026mpi}, $\sigma(\overline m_b(\overline m_b))\simeq3.4$~MeV and $\sigma(\overline m_c(\overline m_c))\simeq2.7$~MeV, the bottom mass uncertainty contributes approximately $3.3$ and $0.7$ times the experimental uncertainties of $R_b$ and $R_c$, respectively, while the charm mass contributions are $0.1$ and $0.5$ (more details on the evaluation in \cref{app:input}).
A reduction in the $m_b$ uncertainty by at least a factor of 3 is therefore needed to match the EXP precision of $R_b$.\footnote{This requirement is more stringent than the one from the projected $ 0.21\%$ precision on $\sigma({ZH})\times{\rm Br}(H\to b\bar b)$ \cite{DelVecchio:2025gzw}, corresponding to $\sigma(\overline m_b(\overline m_b))\lesssim9$~MeV.}
Progress from lattice QCD
\cite{Lepage:2014fla, Colquhoun:2025pnh} and QCD sum rules
\cite{Aparisi:2022yfn} is thus particularly important, although the precision needed for EXP is not yet envisaged
in available projections. Our subsequent analyses neglect these $m_b$ and $m_c$ uncertainties and hence optimistically assume sufficient progress in these determinations.

\item \textbf{Other SM parameters.}
The current muon decay determination gives $\sigma(G_F)/G_F\simeq5\times10^{-7}$ \cite{MuLan:2012sih}, so its uncertainty is subleading for the EWPOs considered here. The projected HL-LHC Higgs mass precision of about $20$ MeV \cite{ATLAS:2025eii} also gives a small contribution owing to the weak logarithmic Higgs mass dependence of these observables.
Assuming CKM unitarity removes the leading CKM dependence of the inclusive hadronic $W$ width~\cite{dEnterria:2020cpv}. The residual dependence of $R_b$ through the non-universal $Zb_L\bar b_L$ correction $\propto m_t^2|V_{tb}|^2$ induces a relative uncertainty of about half the projected EXP precision, using $|V_{tb}|$ from the unitarity fit~\cite{ParticleDataGroup:2026mpi}.

\end{itemize}

The large parametric contributions in \cref{tab:EWPOs} are consistent with earlier FCC-ee estimates \cite{Freitas:2019bre} and do not, by themselves, establish an irreducible limit on precision within the SM. Indeed, the same sensitivity that makes an observable strongly dependent on a parameter also allows that observable to determine it. Moreover, variations of common inputs produce correlated shifts across the EWPOs. Treating the total uncertainties in \cref{tab:EWPOs} as independent would discard these correlations. A consistent assessment of the attainable precision \emph{requires} a simultaneous fit.

We therefore combine the projected EWPO measurements with the reference constraints and fit $\alphas$, $\alphaem$, $m_t^{\rm PS}$, and $m_Z$ simultaneously, using an Asimov dataset. In EXP, we additionally include the $Z$-pole angular ratios $\mathcal{R}_{ee}^i$ and $\mathcal{R}_{e\mu}^i$ proposed in \cite{Riembau:2025ppc}, which provide complementary sensitivity to $\alphaem$ through photon exchange in Bhabha scattering at large angles. We include these observables only in EXP, using their projected statistical uncertainties, since a complete assessment of the experimental and theoretical systematics is not yet available.\footnote{A complementary FCC-ee determination based on the off-peak muon forward-backward asymmetry has also been proposed, with a projected relative precision of approximately $3\times10^{-5}$ \cite{Janot:2015gjr, FCC:2025lpp}. We do not include this measurement, since its projected uncertainty is not smaller than that of our independent lattice determination, and it would also require a dedicated assessment of systematics.}

The results, reported in the rightmost columns of \cref{tab:inputs}, show that the electroweak fit can substantially improve the determination of $\alphas$, $\alphaem$ and, without the threshold run, $m_t^{\rm PS}$. In EXP, the determination reaches $\sigma(\alphas)\simeq 6.0\times10^{-6}$ and $\sigma(\alphaem)/\alphaem\simeq2.1\times10^{-6}$. Without the threshold scan, the indirect top mass uncertainty reaches $12$~MeV, more than an order of magnitude smaller than the assumed HL-LHC uncertainty and close to the ideal threshold-scan precision.

The comparison with AGGR and CONS shows how these gains depend on theoretical progress. In particular, our CONS determination of $\alphas$ is close to the FCC-ee projection of $\sigma(\alphas)\approx10^{-4}$ in Ref.~\cite{FCC:2025lpp}, obtained from a combined fit to $R_\ell^Z$, $\Gamma_Z$, and $\sigma_{\rm had}^0$. Our AGGR and EXP scenarios indicate that substantially higher precision is possible with further reductions in theoretical uncertainties. For $\alphaem$, including the additional angular ratios~\cite{Riembau:2025ppc} reduces the relative uncertainty in EXP from $2.6\times10^{-6}$ to approximately $2.1\times10^{-6}$. As discussed in \cref{sec:alphaem}, their impact is more pronounced in the presence of NP, where their distinct sensitivity to photon exchange helps disentangle shifts in $\alphaem$ from oblique corrections.

\begin{figure}[!tb]
    \centering
    \includegraphics[width=0.8\linewidth]{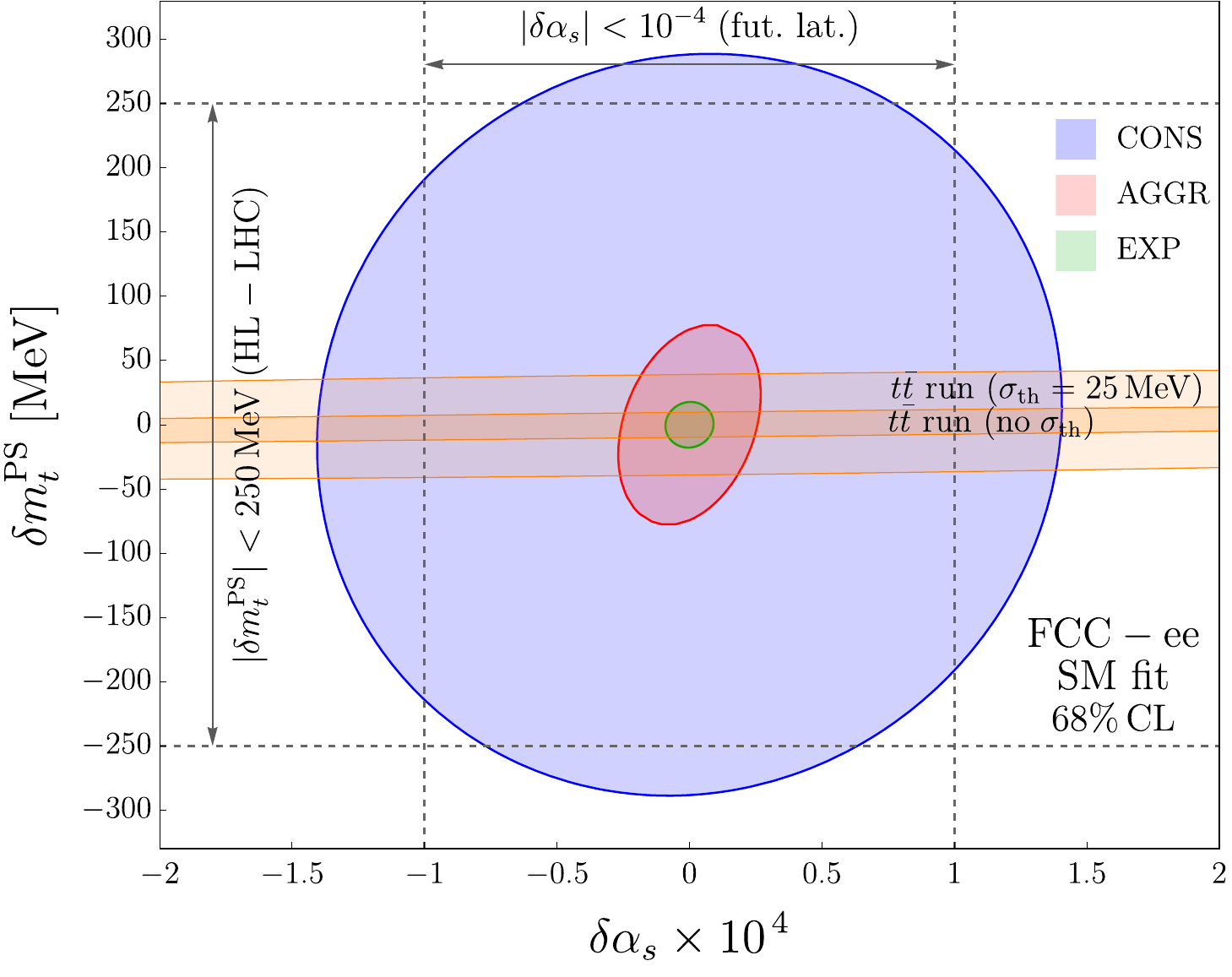}
    \caption{Projected $68\%$ CL contours in the $(\delta\alphas,\delta\mt)$ plane from the global SM fit to FCC-ee EWPOs in the CONS, AGGR and EXP scenarios, with Asimov data, marginalizing over $\alphaem$ and $m_Z$. The external $\alphas$ and $m_t^{\rm PS}$ priors are omitted to isolate the FCC-ee sensitivity. The dashed lines indicate the reference determinations of \cref{tab:inputs}. The projected $t\bar t$ threshold scan constraints (bands, with and without the $25$~MeV theory uncertainty assumed in CONS) are shown separately and are not included in the electroweak fits displayed here.}
    \label{fig:SMfit}
\end{figure}

The interplay between $\alphas$ and $m_t^{\rm PS}$ is illustrated in \cref{fig:SMfit}, after marginalizing over $\alphaem$ and $m_Z$. To isolate the information supplied by the EWPOs, these contours omit the lattice $\alphas$ and HL-LHC $\mt$ constraints. The $t\bar t$ threshold scan is also shown separately.

These precise determinations, however, assume the SM. An NP contribution that produces the same pattern of observable shifts as a variation of an SM parameter can be partially absorbed into that parameter's fitted value. Sensitivity to such contributions then relies on complementary observable combinations and reference determinations that distinguish the two effects. This interplay was already recognized in LEP-era electroweak precision analyses~\cite{Altarelli:1997et,Wells:2005vk} and has close analogues in flavor physics, where NP can affect the extraction of CKM parameters~\cite{Descotes-Genon:2018foz}, and in LHC analyses, where it can be absorbed into fitted parton distribution functions~\cite{Carrazza:2019sec, Greljo:2021kvv, Hammou:2023heg}. In the next section, we investigate how these degeneracies can weaken FCC-ee NP sensitivity.

\section{Limitations for New Physics Interpretation}
\label{sec:NP}
In the previous section, we showed how EWPO measurements can substantially improve the determination of the SM input parameters. However, this improvement comes with a serious limitation. When SM parameters and NP contributions are fitted simultaneously, the latter can be partially absorbed into shifts of the former. We can estimate the maximal theoretical impact on the NP reach by considering a contribution perfectly aligned with the variation of a single SM input parameter, with no additional effects in orthogonal observable combinations. In this limit, the EWPOs cannot distinguish the two contributions, and the degeneracy is lifted only by the external input determination. The resulting loss of sensitivity is then set by the ratio of the external and fitted input uncertainties. For heavy NP contributing through dimension-six operators, $C_i\sim1/\Lambda^2$, the corresponding reduction in the effective scale reach is
\begin{align}
\vcenter{
\hbox{$\displaystyle
\frac{\Lambda_{\rm fix}}{\Lambda_{\rm fit}}
\simeq
\sqrt{\frac{\sigma_{p,\rm prior}}{\sigma_{p,\rm fit}}}
$}}
\;\simeq\;
\left\{ \begin{array}[c]{ccc@{\qquad}l}
\mathrm{CONS} & \mathrm{AGGR} & \mathrm{EXP} & \\[1pt]
\cmidrule(r{1.5em}){1-3}
1.3 & 2.2 & 4.6 & \text{for }\mt \; (\text{no $t\bar t$ run}),\\
1.2 & 2.4 & 4.1 & \text{for }\alphas,\\
1.6 & 1.8 & 2.2 & \text{for }\alphaem.
\end{array}
\right.
\label{eq:maxLoss}
\end{align}
where $\sigma_{p,\rm prior}$ is the reference uncertainty of $p$ (second column of \cref{tab:inputs}), $\sigma_{p,\rm fit}$ its marginalized uncertainty from the global fit including that prior, and $\Lambda_{\rm fix}$ ($\Lambda_{\rm fit}$) the reach with $p$ fixed (profiled), the other SM inputs being profiled in both cases. For $\alphas$ and $\alphaem$ we take $\sigma_{p,\rm fit}$ with the $t\bar t$ run, and for the top mass without it, to highlight its importance. We omit $m_Z$ from this comparison, since its direct lineshape determination is already more precise than the indirect EWPO constraint.\footnote{NP can also be absorbed into $m_Z$, an input in our scheme, but without the $m_Z$ prior the fit gives only $\sigma(m_Z)=(0.7,0.2,0.1)$~MeV in (CONS, AGGR, EXP) with the $t\bar t$ threshold scan and $(1.0,0.5,0.1)$~MeV without it, at best comparable to the lineshape. With the uncertainties of \cref{tab:inputs}, \cref{eq:maxLoss} then gives a loss of only $(1.0,1.1,1.2)$ for $m_Z$. Likewise, EXP EWPOs, including above-pole data, determine $G_F$ less precisely than muon decay (cf.~\cite{Crivellin:2021njn}).}

These estimates illustrate the potentially substantial loss of NP sensitivity when SM inputs are allowed to vary. As FCC-ee is expected to improve the reach on heavy NP scales by roughly one order of magnitude \cite{Allwicher:2024sso, Maura:2024zxz, deBlas:2025gyz}, a degradation by a factor of $4$--$5$ could erase a substantial fraction of this anticipated gain. In the following, we investigate to what extent such degeneracies arise in practice, both within the SMEFT and in concrete simplified models.
We employ the SMEFT expressions for EWPOs in the $\{\alphaem,G_F,m_Z\}$ electroweak input scheme \cite{Breso-Pla:2021qoe, Allwicher:2023aql, Biekotter:2025nln}.

\subsection{Top Quark Mass}
\label{sec:mt}

The electroweak fit is sensitive to $m_t$ mainly through two effects. First, the top-bottom mass splitting breaks custodial symmetry and induces the universal correction $\Delta\rho$, probed by $m_W$ and, through the effective weak mixing angle, by the forward-backward asymmetries. Second, the top quark induces a non-universal correction to the $Zb_L\bar b_L$ vertex, to which $R_b=\Gamma_b/\Gamma_{\rm had}$ is particularly sensitive. At 1-loop, the leading $m_t$ dependence in the SM is
\begin{equation}
 \Delta\rho^t _{\rm SM}=3X_t,\qquad
 (\delta g_L^{Zb})^t _{\rm SM}=X_t,\qquad
 X_t\equiv\frac{G_Fm_t^2}{8\sqrt{2}\pi^2},
 \label{eq:mt-direction-sm}
\end{equation}
where $\delta g_L^{Zb}$ is the additive correction to $g_L^{Zb}=-1/2+s_W^2/3$ and $m_t$ is the pole mass; later we use $m_t^{\rm PS}$ in the fit, with the conversion given in \cref{app:input}. A variation of $m_t$ leaves the combination $\mathcal D^t\equiv\Delta\rho-3\,\delta g_L^{Zb}$ unchanged at this order, since $\mathcal D^t_{\rm SM}=0$ for any $m_t$.\footnote{In the notation of Ref.~\cite{Altarelli:1997et}, $\epsilon_1=\Delta\rho$ and $\epsilon_b=-2\delta g_L^{Zb}$ for the leading top contributions, hence the same cancellation occurs in $\epsilon_1+\tfrac32\epsilon_b$.} An NP contribution can therefore be compensated by a shift of the fitted mass if it obeys the same relation,
\begin{equation}
 \mathcal D^t_{\rm NP}=\Delta\rho_{\rm NP}-3(\delta g_L^{Zb})_{\rm NP}=0.
 \label{eq:mt-leading-flat-direction}
\end{equation}
For the actual comparison with the EW fit, we must include
corrections beyond the leading $m_t^2$ power to the relation above. Using the SM predictions of \cite{Dubovyk:2019szj}, which include the complete 2-loop
electroweak corrections and selected higher-order terms, we find that
the ratio $r_t$ of the shifts in $\Delta\rho$ and $\delta g_L^{Zb}$ induced by
a small variation of $m_t$ alone changes from $r_t =3$ to $r_t\simeq 2.22$ at our
reference point. 

\begin{figure}[!tb]
\centering
\includegraphics[width=\textwidth]{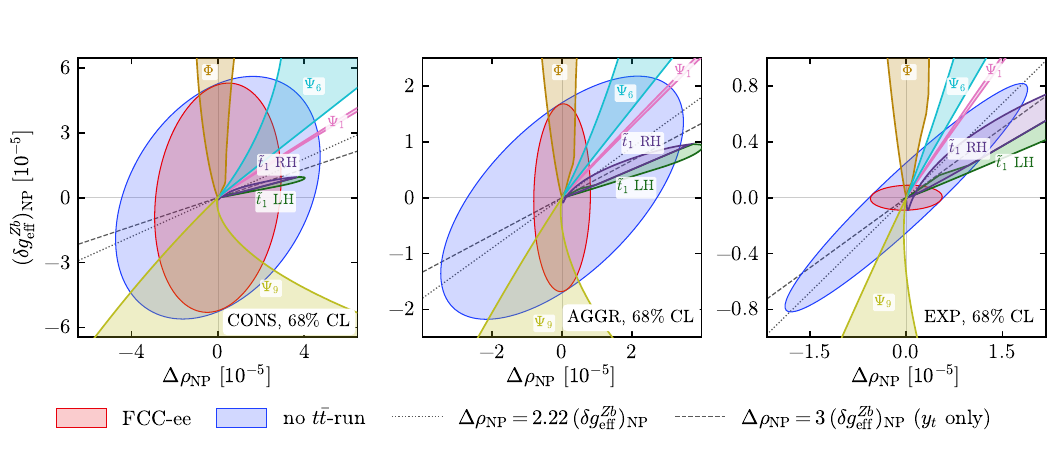}
\caption{Projected FCC-ee $68\%$ CL constraints in the $(\Delta\rho _{\rm NP},(\delta g_{\rm eff}^{Zb}) _{\rm NP} )$ plane for CONS, AGGR and EXP (left to right). The red and blue contours show the fits with and without the $t\bar t$ threshold scan, respectively, marginalizing over $\delta g_{R}^{Zb}$ and the SM inputs with the priors of \cref{tab:inputs}. The dashed and dotted lines indicate $\Delta\rho _{\rm NP} =3(\delta g_{\rm eff}^{Zb}) _{\rm NP} $ and $\Delta\rho _{\rm NP} =2.22(\delta g_{\rm eff}^{Zb}) _{\rm NP} $, respectively. The colored regions show the projections of the custodial top partners ($\Psi_{1,6,9}$), predominantly left- and right-handed stops ($\tilde t_1$ LH, RH), and the MSSM heavy Higgs doublet ($\Phi$), obtained as described in \cref{app:Projection}. }
\label{fig:rho_gb_plane}
\end{figure}

In \cref{fig:rho_gb_plane} we show the 68\% CL contours in the
$(\Delta\rho_{\rm NP},(\delta g_{\rm eff}^{Zb})_{\rm NP})$ plane obtained from a simultaneous fit of the NP corrections and the SM
inputs. To account for what is actually measured in the hadronic $Z$-pole observables, we define
\begin{equation}
  (\delta g_{\rm eff}^{Zb})_{\rm NP} \equiv
 (\delta g_L^{Zb} )_{\rm NP}+\frac{g_R^{Zb}}{ g_L^{Zb}} (\delta g_R^{Zb})_{\rm NP},
 \label{eq:Dt_NP}
\end{equation}
with $g_R^{Zb}=s_W^2/3$. In this way the NP vertex correction reads
\begin{equation}
 \left.\frac{\delta\Gamma_b}{\Gamma_b}\right|_{\rm NP, vertex}
 =\frac{2g_L^{Zb}(\delta g_L^{Zb})_{\rm NP}+2 g_R^{Zb}(\delta g_R^{Zb})_{\rm NP}}
 {(g_L^{Zb})^2+(g_R^{Zb})^2}
 =\frac{2 g_L^{Zb}}{(g_L^{Zb})^2+(g_R^{Zb})^2}\, (\delta g_{\rm eff}^{Zb})_{\rm NP},
 \label{eq:NP-bottom-width-response}
\end{equation}
and $R_b$, as well as $R_c$, $R_\ell$, $\Gamma_Z$ and $\sigma_{\rm had}^0$ through $\Gamma_{\rm had}$, are then sensitive to $(\delta g_{\rm eff}^{Zb})_{\rm NP}$.
Since the leading SM top correction affects
only the left-handed bottom coupling, NP with a different chiral structure can in principle
be distinguished from a shift in $m_t$ through $A_{\rm FB}^b$, although this is
typically measured less precisely than $R_b$ (see \cref{tab:EWPOs}).
To account for this, we profile over $(\delta g_R^{Zb})_{\rm NP}$
in the fit. With these definitions, the direction corresponding to the dominant top mass shift is then
\begin{equation}
 \widetilde{\mathcal D}^t _ {\rm NP}\equiv
 \Delta\rho_{\rm NP}-r_t\,(\delta g_{\rm eff}^{Zb})_{\rm NP}=0,\qquad r_t\simeq2.22,
 \label{eq:mt_effective_flat_direction}
\end{equation}
shown as a dotted line in \cref{fig:rho_gb_plane}, together with the leading power relation $r_t=3$ (dashed).

The figure demonstrates how removing the independent mass constraint from the $t\bar t$ scan considerably enlarges the contours along the line $\widetilde{\mathcal D}^t_{\rm NP}=0$, 
particularly in AGGR and EXP.
The major axes of the ellipses do not coincide exactly with this line: $m_t$ remains constrained by its external prior, part of the $m_t$ dependence of the observables is not of the form of a shift in $\Delta\rho$ and $\delta g^{Zb}_{\rm eff}$, and the other profiled parameters add correlations of their own.
The departure is largest in CONS, where theory uncertainties already widen the contours, so that freeing $m_t$ adds comparatively little and the loss is modest (about $1.3$, mainly along $\Delta\rho$).
The loss is larger in the two scenarios capable of indirectly determining the top mass better:

\begin{itemize}

\item \textbf{EXP.} $R_b$ gives the most precise indirect determination of $\mt$,
followed by the other partial width ratios (see \cref{tab:EWPOs}). A pure
$\Delta\rho$ correction therefore remains well constrained even without
the $t\bar t$ scan, since $R_b$ alone determines the top mass through the
bottom vertex correction with a precision $\sigma(m_t^{\rm PS})\simeq\SI{13}{\mega\electronvolt}$, cf. \cref{tab:EWPOs_input_normalized}.
If NP affects only the bottom vertex, the universal observables still
constrain $\mt$, and omitting the scan reduces the NP scale reach by
a factor of $\approx1.7$. A larger loss requires correlated shifts in the bottom vertex and universal observables, explaining the narrow EXP contour near $\widetilde{\mathcal D}^t_{\rm NP}=0$. The loss of $\approx 3.1$ along this direction remains below the idealized estimate of 4.6 in \cref{eq:maxLoss} because the EWPOs retain some sensitivity
to $\mt$ beyond these two corrections.

\item \textbf{AGGR.} Theory uncertainties on the hadronic ratios weaken the
bottom vertex reach on $\mt$, so the indirect mass determination
is driven mainly by $m_W$. Without the $t\bar t$ scan, a pure
$\Delta\rho$ correction can therefore be partly absorbed into a shift
of the top mass, reducing the NP scale reach by $\approx 1.8$.
The reach for a pure bottom vertex correction changes little. Along the approximate flat
direction, the loss of $\approx 2.1$
is close to the theoretical maximum estimate of $2.2$ in \cref{eq:maxLoss}.

\end{itemize}
The largest losses thus occur for correlated corrections to the $\rho$ parameter and the bottom vertex, although predominantly $\rho$-parameter corrections in AGGR or predominantly bottom vertex corrections in EXP are also affected. The latter arise in several Linear Standard Model Extensions (LSMEs), whose reach we discuss in \cref{app:LSMEs}. Here we focus on models that can populate the top mass flat direction.

\paragraph{SMEFT Interpretation.} To realize the correlated corrections responsible for the largest loss, we pursue the possibility suggested by \cref{eq:mt-direction-sm}: since the $m_t$ dependence of the EWPOs arises in the SM from top quark loops in $\Delta\rho$ and in the $Zb_L\bar b_L$ vertex, NP that modifies the couplings of the left-handed top quark to the $W$ and $Z$ bosons in these loops shifts both in the same ratio. To expose this effect, we need to protect the tree-level $Zb_L\bar b_L$ coupling. In the SMEFT, defining
\begin{equation}
 C_{Hq}^{\pm}\equiv[C_{Hq}^{(1)}]_{33}\pm[C_{Hq}^{(3)}]_{33},
 \label{eq:mt-direction-current-definitions}
\end{equation}
this amounts to $C_{Hq}^{+}=0$ at the tree level. A nonzero $C_{Hq}^{-}$ then shifts both $Zt_L\bar t_L$ and $Wt_L\bar b_L$, with $\delta g_L^{Zt}=\delta g_L^{Wtb}=-v^2C_{Hq}^{-}/2$. Together, these shifts generate the leading-log direction~\cite{Jenkins:2013wua}
\begin{equation}
 \Delta\rho_{\rm NP}^{\rm LL}=3(\delta g_L^{Zb})_{\rm NP}^{\rm LL},
 \label{eq:mt-direction-left-ll}
\end{equation}
which is precisely the relation in \cref{eq:mt-leading-flat-direction}.\footnote{The current also enters rare $B$ and $K$ decays through the $Z$ penguin~\cite{Brod:2014hsa}, and at leading order it is absorbed by the same shift of $m_t$ as in the EWPOs. Unfortunately, these decays can not recover the lost reach: $B_s\to\mu^+\mu^-$ and the EWPOs probe comparable scales of a few TeV today, and FCC-ee will improve the EWPOs much more than flavor observables. Even the projected statistical precision of $0.53\%$ on $\mathcal B(B^0\to K^{*0}\nu\bar\nu)$~\cite{FCC:2025lpp} gives $\sigma(\mt)\simeq\SI{400}{\mega\electronvolt}$ in the SM with the other inputs fixed, weaker than the HL-LHC direct measurement.} Note that a right-handed top current $[C_{Hu}]_{33}$ modifies $Zt_R\bar t_R$ and gives the non-SM like prediction of $\Delta\rho_{\rm NP}^{\rm LL}=24(\delta g_L^{Zb})_{\rm NP}^{\rm LL}$.\footnote{The direct $t\bar t$ run bound on $\delta g^{Zt}_{L,R}$ is much weaker than the indirect EWPO one even at fixed $\mt$ \cite{DePiccoli:2026gcg}, hence the degeneracy with $\mt$ within the threshold scan likelihood is irrelevant.}

Whether this leading-log alignment survives in a given model depends on finite terms of the same loop order: the finite parts of the 1-loop SMEFT matrix elements of the tree-level coefficient $[C_{Hq}^{-}]_{\rm TL}$, and the finite 1-loop matching contributions at the UV scale $\Lambda$ to $C_{HD}$ and $C_{Hq}^{+}$. With on-shell SM inputs and in
$\overline{\rm MS}$ scheme, the relevant terms at dimension six are \cite{Biekotter:2025nln}
\begin{align}
 \Delta\rho_{\rm NP}
 &=-\frac{v^2}{2}C_{HD}(\Lambda)
   +\frac{3y_t^2v^2}{16\pi^2}[C_{Hq}^{-}]_{\rm TL}
    \left(\log\frac{\Lambda^2}{m_t^2}-\frac12\right),\notag\\
 (\delta g_L^{Zb})_{\rm NP}
 &=-\frac{v^2}{2}C_{Hq}^{+}(\Lambda)
   +\frac{y_t^2v^2}{16\pi^2}[C_{Hq}^{-}]_{\rm TL}
    \log\frac{\Lambda^2}{m_t^2},
 \label{eq:mt-direction-eft-amplitudes}
\end{align}
where $y_t=\sqrt{2}m_t/v$ at this order. The explicit logarithms cancel
in $\mathcal D^t _{\rm NP}=\Delta\rho_{\rm NP}-3(\delta g_L^{Zb})_{\rm NP}$,
leaving
\begin{equation}
 \mathcal D^t _{\rm NP}=-\frac{v^2}{2}\left[
 C_{HD}(\Lambda)-3C_{Hq}^{+}(\Lambda)
 +\frac{3y_t^2}{16\pi^2}[C_{Hq}^{-}]_{\rm TL}
 \right].
 \label{eq:mt-direction-diagnostic}
\end{equation}
The last term comes from the finite term in the SMEFT matrix
element for $\Delta\rho$. The diagnostic for the leading SM relation to survive at 1-loop is therefore that the UV theory should satisfy, at the matching scale $\Lambda$,
\begin{equation}
 C_{HD}(\Lambda) -3C_{Hq}^{+}(\Lambda)
 =-\frac{3y_t^2}{16\pi^2}[C_{Hq}^{-}]_{\rm TL}.
 \label{eq:mt-finite-alignment-condition}
\end{equation}

\subsubsection{Custodial top partners}
\label{sec:mt-direction-custodial-partners}
Custodial top partners provide a motivated realization of the left-handed top current $C_{Hq}^{-}$. In composite Higgs models, $q_L$ can be embedded in the $T_R^3=-1/2$ column of a bidoublet $(\bm{2},\bm{2})$ of $SU(2)_L\times SU(2)_R$. Since $T_L^3=T_R^3=-1/2$ for $b_L$, mixings that respects the left--right parity $P_{LR}$ protects the $Zb_L\bar b_L$ coupling at zero momentum while allowing shifts in $Zt_L\bar t_L$ and $Wt_L\bar b_L$~\cite{Agashe:2006at}. The Higgs also forms a custodial bidoublet in the minimal $SO(5)/SO(4)$ construction~\cite{Agashe:2004rs}, so top partners able to mix with $q_L$ through a single Higgs field follow from
\begin{equation}
 (\bm{2},\bm{2})\otimes(\bm{2},\bm{2})
 =\underbrace{(\bm{1},\bm{1})}_{\Psi_1}
 \oplus\underbrace{\big[(\bm{3},\bm{1})\oplus(\bm{1},\bm{3})\big]}_{\Psi_6}
 \oplus\underbrace{(\bm{3},\bm{3})}_{\Psi_9},
 \label{eq:mt-direction-custodial-representations}
\end{equation}
where $P_{LR}$ pairs the two triplets in $\Psi_6$. We consider each of these three custodial sectors separately as vectorlike color triplet fermions of common mass $M$. Under $SU(2)_L\times U(1)_Y$, $\Psi_1$ contains $U\sim\bm{1}_{2/3}$; $\Psi_6$ contains $U$, $D\sim\bm{1}_{-1/3}$, $T_2\sim\bm{3}_{2/3}$ and a weak singlet of hypercharge $5/3$; and $\Psi_9$ contains $T_1\sim\bm{3}_{-1/3}$, $T_2$ and a weak triplet of hypercharge $5/3$. Neither $Y=5/3$ multiplet can mix with $q_L$ through a single Higgs field. With $\widetilde H=i\sigma_2H^*$, the allowed mixings are
\begin{equation}
 -\mathcal L_{\rm mix}
 =\bar q_L\bigl(\kappa_U\widetilde H U_R+\kappa_D H D_R\bigr)
 +\frac12\bar q_L\sigma^a
  \bigl(\kappa_1 H T_{1R}^a+\kappa_2\widetilde H T_{2R}^a\bigr)
 +\mathrm{h.c.}
 \label{eq:mt-direction-partner-lagrangian}
\end{equation}
\Cref{tab:mt-direction-tree-matching} gives the custodial coupling ratios in terms of a single coupling $\kappa$ per sector, the tree-level matching onto $C_{Hq}^{-}$, and the finite 1-loop corrections.\footnote{The remaining tree-level matching is the pair $\bigl([C_{uH}]_{33},[C_{dH}]_{33}\bigr)$. In units of $|\kappa|^2/M^2$, the values are $(y_t/2,0)$, $(y_t/4,y_b/2)$ and $(5y_t/8,y_b/2)$ for the singlet, six-plet and nine-plet, respectively.} 
\begin{table}[htbp]
  \centering
  \begingroup
  \small
  \setlength{\tabcolsep}{4pt}
  \renewcommand{\arraystretch}{1.7}
  \begin{tabular}{@{}lccccc@{}}
    \toprule
    Model & $(\kappa_U,\kappa_D,\kappa_1,\kappa_2)/\kappa$
    & $\dfrac{M^2}{|\kappa|^2}C_{Hq}^{-}$
    & $\Delta\rho_{\rm NP}^{\rm fin}/A$
    & $(\delta g_L^{Zb})_{\rm NP}^{\rm fin}/A$
    & $\mathcal D^t _ {\rm NP}/A$ \\
    \midrule
    $\Psi_1$ & $(1,0,0,0)$ & $1/2$
    & $12|\kappa|^2-24y_t^2$
    & $4|\kappa|^2-8y_t^2$
    & $0$ \\
    $\Psi_6$ & $(1/2,1/\sqrt{2},0,1)$ & $1/4$
    & $3|\kappa|^2-36y_t^2$
    & $0$
    & $3|\kappa|^2-36y_t^2$ \\
    $\Psi_9$ & $(0,0,\sqrt{2},1)$ & $-3/8$
    & $\tfrac{19}{4}|\kappa|^2+42y_t^2$
    & $\tfrac{5}{4}|\kappa|^2+2y_t^2$
    & $|\kappa|^2+36y_t^2$ \\
    \bottomrule
  \end{tabular}
  \endgroup
  \caption{Custodial coupling ratios, tree-level matching onto $C_{Hq}^{-}$, and finite 1-loop corrections for the three top-partner sectors, with $A\equiv v^2|\kappa|^2/(256\pi^2M^2)$. The finite contributions combine UV matching and EFT matrix elements in the gaugeless limit. The last column gives the leading diagnostic $\mathcal D^t _{\rm NP}=\Delta\rho_{\rm NP}-3(\delta g_L^{Zb})_{\rm NP}$.}
  \label{tab:mt-direction-tree-matching}
\end{table}

Since $C_{Hq}^{-}$ is the only coefficient generated at tree level
that affects EWPO, all three sectors satisfy
$\mathcal D^t_{\rm NP}=0$ at leading-log in $y_t$.
Finite 1-loop terms distinguish them: in $\Psi_6$ and $\Psi_9$,
both the top and bottom quarks mix with heavy fermions, generically
breaking the alignment. For $\Psi_1$, only
the top mixes with $U$, and the relation
$\Delta\rho_{\rm NP}=3(\delta g_L^{Zb})_{\rm NP}$ survives the finite
terms in the gaugeless limit. Still, electroweak gauge corrections break this relation,
enhancing the bottom vertex correction relative
to $\Delta\rho$ in a possibly non-negligible way. For example, for
$M=10\,\mathrm{TeV}$ and $\kappa_U=1$ we get 
$\Delta\rho_U/(\delta g_L^{Zb})_U\simeq 1.5$, compared with the
gaugeless value of 3.
\Cref{fig:rho_gb_plane} demonstrates these points concretely, using the projection method of~\cref{app:Projection} and scanning $|\kappa| \leq 3$. For $\Psi_1$, we have a small but detectable deviation from the flat direction, while in $\Psi_6$ the deviations are larger due to misaligned finite terms as shown in the rightmost column of~\cref{tab:mt-direction-tree-matching}. For $\Psi_9$, partial cancellations between contributions near $|\kappa|\simeq3$ produce the extended yellow region in \cref{fig:rho_gb_plane}. At smaller couplings, the model lies closer to the corrected direction $\widetilde{\mathcal D}^t_{\rm NP}=0$, so the large spread of the projected region does not imply a uniformly weak degeneracy.

\begin{figure}[t]
    \centering
    \includegraphics[width=0.98\linewidth]{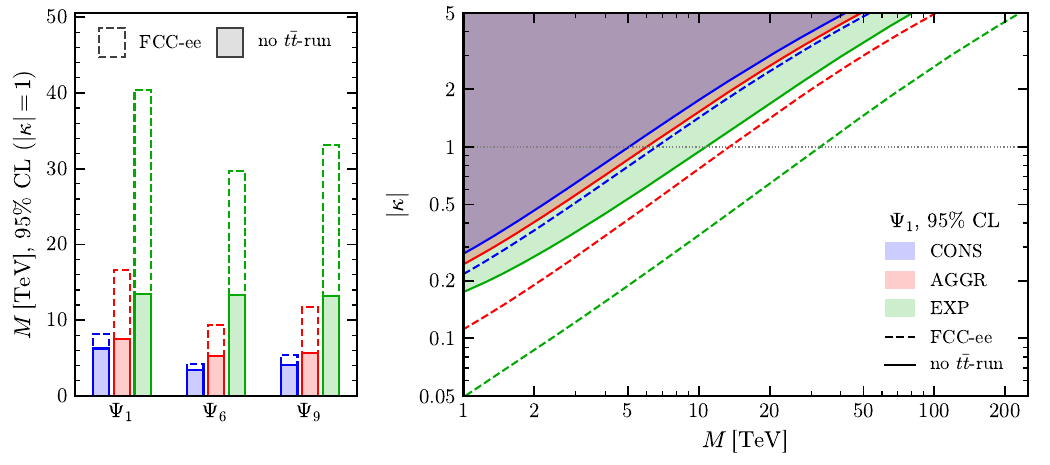}
    \caption{Projected FCC-ee EWPOs $95\%$ CL mass reach for the three custodial top-partner sectors at $|\kappa|=1$ (left) and excluded regions in the $(M,|\kappa|)$ plane for $\Psi_1$ (right). Dashed, unfilled bars and contours include the $t\bar t$ run; solid, filled ones omit it. Blue, red and green denote CONS, AGGR and EXP.
    }
    \label{fig:custodial_constraints}
\end{figure}

The left panel of \Cref{fig:custodial_constraints} shows the resulting mass reach at $|\kappa|=1$ for all three models, together with the $(M,|\kappa|)$ plane on the right panel for the most aligned $\Psi_1$.\footnote{Here and in the following models, the two-dimensional contours are drawn at
$\Delta\chi^2=5.99$, while the bars are
one-parameter bounds at $\Delta\chi^2=2.71$ (such as on $M$ and fixed $|\kappa|$).}
For $|\kappa|=1$, the ratios of the mass reaches from EWPOs with and without the $t\bar t$ run are
\begin{equation}
\frac{M_{\Psi}^{\rm FCC\text{-}ee}}{M_{\Psi}^{{\rm no}\,t\bar t}}
\;=\;
\left\{ \begin{array}[c]{ccc@{\qquad}l}
\mathrm{CONS} & \mathrm{AGGR} & \mathrm{EXP} & \\[1pt]
\cmidrule(r{1.5em}){1-3}
1.3 & 2.2 & 3.0 & \text{for } \Psi_1\\
1.3 & 1.8 & 2.2 & \text{for } \Psi_6\\
1.3 & 2.1 & 2.5 & \text{for } \Psi_9\\
\end{array}
\right.
\label{eq:psiLoss}
\end{equation}
The most striking impact is on the mass reach for the singlet top partner $\Psi_1\sim U$. With EWPOs alone, its loss approaches the maximal estimate of \cref{eq:maxLoss} in CONS and AGGR and reaches a factor of three in EXP.\footnote{Including above-pole observables such as $e^+e^-\to f\bar f, W^+W^-$ can reduce the loss by up to $20\%$, particularly in CONS, where EWPO theory uncertainties dominate and above-pole becomes competitive.} In the most aggressive scenarios $\Psi_6$ and $\Psi_9$ also feature non-negligible losses of around 2.

\subsubsection{MSSM stops and heavy Higgses}
\label{sec:Natural SUSY}

While custodial top partners provide an example of models that populate the $m_t$ flat direction, the sensitivity at Tera-$Z$ can also be limited for other models provided that their leading phenomenology stems from $\Delta \rho$ and $Zb\bar b$. Particles in the spectrum of other naturalness-inspired models, like the MSSM, fall into this category, and here we study the heavy Higgs doublet and stops of the MSSM, as described in~\cite{Greljo:2025ggc}, as another well-motivated example. 

\paragraph{Stops.}
Stops contribute to EWPOs through oblique corrections and the non-universal $Zb\bar b$ vertex. The scalar sector generates mainly $\widehat S$ and $\widehat T$, while mixed stop-higgsino loops induce nonzero $[C_{Hq}^{(1,3)}]_{33}$ and modify the bottom vertex. The latter introduce additional dependence on the higgsino mass $\mu$ and $\tan\beta$. Together, these effects can partially reproduce the top flat direction.

Following \cite{Greljo:2025ggc}, we adopt the maximal-mixing benchmark $X_t^{\rm mix}=\sqrt{6M_{\tilde t_1}M_{\tilde t_2}}$, fix $\mu=\SI{500}{\giga\electronvolt}$ and $\tan\beta=10$. We match the stop and mixed stop-higgsino loops onto the SMEFT at 1-loop, with the SM couplings evaluated
at $m_Z$, and use tree-level SMEFT predictions for the EWPOs without RG evolution, which for these loop-generated coefficients is formally
a 2-loop effect. The remaining dependence is parametrized by the lightest stop mass $M_{\tilde t_1}$ and the mass splitting $\Delta\equiv(M_{\tilde t_2}-M_{\tilde t_1})/M_{\tilde t_1}$. We consider separately a predominantly left-handed (LH) or right-handed (RH) lightest stop, scanning $0<\Delta\leq3$ and retaining only points compatible with a physical stop mixing angle,  $|\sin2\theta_{\tilde t}|\leq1$.

\begin{figure}[t]
    \centering
    \includegraphics[width=\linewidth]{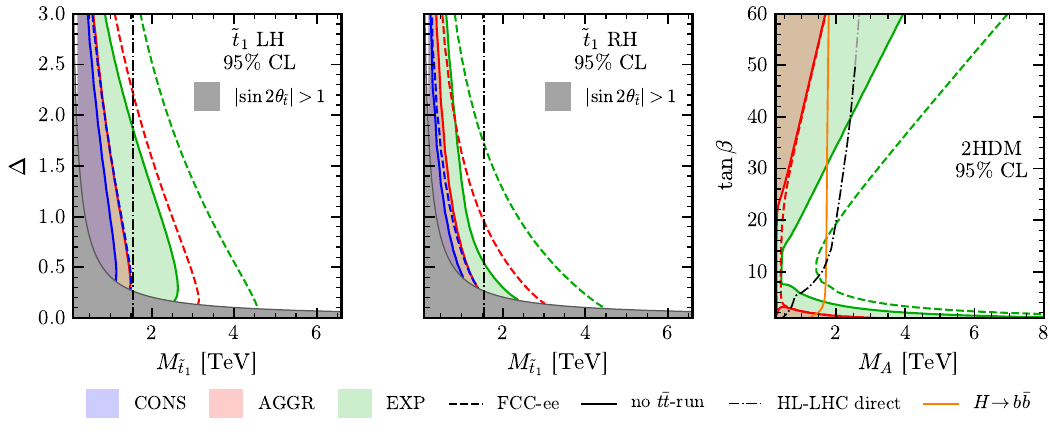}
    \caption{Projected FCC-ee $95\%$ CL constraints for a predominantly LH stop (left), RH stop (middle), and the MSSM heavy Higgs doublet $\Phi$ (right). Blue, red and green denote CONS, AGGR and EXP; for $\Phi$ only AGGR and EXP are shown. Dashed (solid) contours include (omit) the $t\bar t$ run. Grey regions in the stop panels have $|\sin2\theta_{\tilde t}|>1$ and are incompatible with the chosen mixing benchmark. The orange contour denotes the reach from $H\to b\bar{b}$ at FCC-ee for $\Phi$~\cite{Maura:2025rcv}, while black dash-dotted lines show the projected reach from direct searches at HL-LHC \cite{cepeda_higgs_2019,CMS:2019wsm}, extrapolated to $\tan{\beta}=60$ in grey.}
    \label{fig:susy_constraints}
\end{figure}

Among the oblique corrections, $\widehat T$ dominates over most of the parameter space considered, 
and the $(\Delta\rho_{\rm NP},(\delta g_{\rm eff}^{Zb} )_{\rm NP})$ plane provides a good description. The projections in \cref{fig:rho_gb_plane}, restricted to $M_{\tilde t_1}>\SI{1.5}{\tera\electronvolt}$ and obtained following \cref{app:Projection}, show that both LH and RH stops can lie close to the top mass direction. They generally generate a smaller bottom vertex correction at fixed $\Delta\rho$, but the remaining overlap allows part of their signal to be absorbed into a shift of $m_t$. For RH stops at large $\Delta$, $\widehat S$ becomes comparable to $\widehat T$ and the two-parameter description is less adequate. 

\Cref{fig:susy_constraints} shows the sensitivity to LH and RH stops in the left and middle panels, together with the projected HL-LHC direct search reach in the uncompressed regime \cite{CMS:2019wsm}.
The reductions in the stop mass reach at fixed $\Delta$ due to the omission of the $t\bar t$ run is non-negligible,
\begin{equation}
\frac{M_{\tilde t_1}^{\rm FCC\text{-}ee}}{M_{\tilde t_1}^{{\rm no}\,t\bar t}}
\;\simeq\;
\left\{ \begin{array}[c]{ccc@{\qquad}l}
\mathrm{CONS} & \mathrm{AGGR} & \mathrm{EXP} & \\[1pt]
\cmidrule(r{1.5em}){1-3}
1.3 & 2.0 & 1.6 & \text{for LH } \tilde t_1\\
1.2 & 1.9 & 1.9 & \text{for RH } \tilde t_1,\ \Delta \lesssim 0.5\\
\end{array}
\right.
\label{eq:stopLoss}
\end{equation}
These values characterize LH stops across the splittings considered, and RH stops for $\Delta\lesssim0.5$.\footnote{As for the custodial top partners, including above-pole observables reduces the losses at most by $20\%$.} The losses approach the estimate of \cref{eq:maxLoss} in CONS and AGGR, while they are smaller in EXP due to the $R_b$ sensitivity to the top mass.
We do not quote a representative loss for RH stops at large splitting, as the sensitivity to $\widehat S$ in this region makes the uncertainty in $\alphaem$ important through the degeneracy discussed in \cref{sec:alphaem}. Furthermore, the reach overlaps the region accessible at HL-LHC.

Finally, other SM input uncertainties remain relevant even with a precise $\mt$ determination. For LH stops at $\Delta=0.5$ the AGGR contours reach $M_{\tilde t_1}=(4.6,2.9,1.5)\,\si{\tera\electronvolt}$ with all inputs fixed, with the inputs profiled including the $t\bar t$ scan, and with the inputs profiled without it. Thus, the threshold scan recovers a substantial part but not all of the sensitivity. The remaining loss arises mainly because the shift of the effective weak mixing angle induced by $\widehat S$ and $\widehat T$ can be partially absorbed into $\alphaem$ (see \cref{sec:alphaem}). The residual uncertainty in $m_Z$ also mildly weakens the complementary constraints from $\Gamma_Z$ and $m_W$.

\paragraph{Heavy Higgs Doublet.}
The heavy Higgs doublet $\Phi$ is qualitatively different to stops and the custodial partners. At the $Z$-pole it is mainly constrained by its 1-loop contribution to $Z\to b \bar{b}$, either through $(\delta g^{Zb}_R)_{\rm NP}$ for large $\tan{\beta}$ or $(\delta g^{Zb}_L)_{\rm NP}$ for small $\tan{\beta}$, while oblique corrections are generally too weak to matter \cite{Greljo:2025ggc}. Hence, $\Phi$ can mimic the $R_b$ dependence on $m_t$, but fails to reproduce the accompanying universal contributions, as visible in \cref{fig:rho_gb_plane}.

Quantitatively, the phenomenology of $\Phi$ in the decoupling limit is entirely described by $M_A$ and $\tan{\beta}$. On the rightmost panel of \cref{fig:susy_constraints} we show the sensitivity expected at FCC-ee, with the one expected from direct searches at the HL-LHC overlaid as a black dash-dotted line~\cite{cepeda_higgs_2019}. In EXP, FCC-ee can significantly improve the reach on $\Phi$ only if $\mt$ is measured precisely: without the $t\bar t$ run, the reach on $M_A$ drops by a factor of about $1.8$ for $\tan\beta\lesssim3$ and $\tan\beta\gtrsim30$, and by more at intermediate $\tan\beta$, where it is weakest.

In AGGR and CONS, a pure $R_b$ direction is less degenerate with the top mass
(\cref{fig:rho_gb_plane}), hence the 2HDM is much less impacted. Most importantly, in these scenarios the reach is actually dominated by precision measurements of $H\to b \bar{b}$ and direct searches from HL-LHC.

\subsection{Strong Coupling}
\label{sec:alphas}

The strong coupling is primarily constrained by $\Gamma_Z$ and the
leptonic ratios $R_\ell=\Gamma_{\rm had}/\Gamma_\ell$, as evident from \cref{tab:EWPOs,tab:EWPOs_input_normalized}.
Their sensitivity originates from the QCD correction
to the hadronic width,
$\Gamma_{\rm had}=\Gamma_{\rm had}^{(0)}
(1+\alphas/\pi)$ at 1-loop
\cite{Peskin:1995ev}.
Consequently, NP that is aligned to an overall shift in the hadronic width can
be hidden in the fitted value of $\alpha_s$.

This is possible if NP mainly modifies the quark couplings to
the $Z$, $g_{L,R}^{Zq}\to g_{L,R}^{Zq}+\delta g_{L,R}^{Zq}$.
Defining the corrections to the partial widths $\Delta_q \equiv \delta\Gamma_q/\Gamma_q$ and $\Delta_{\rm had}=\sum_q R_q\Delta_q$, at the leading order in $\alphas$ one then obtains 
\begin{align}
    \frac{\delta\Gamma_Z}{\Gamma_Z}
    &=
    \frac{\Gamma_{\rm had}}{\Gamma_Z}
    \left(\Delta_{\rm had}+K_\alpha\delta\alpha_s\right),
    &
    \frac{\delta R_\ell}{R_\ell}
    &=
    \Delta_{\rm had}+K_\alpha\delta\alpha_s,
    \label{eq:alphas_inclusive_direction}
\end{align}
where
$K_\alpha\equiv
\partial\log\Gamma_{\rm had}^{\rm SM}/\partial\alpha_s =  (1/\pi)/(1 + \alphas/\pi) $ at 1-loop.
An NP contribution can therefore be compensated by
$\delta\alpha_s=-\Delta_{\rm had}/K_\alpha$.

Whether other $Z$-pole measurements efficiently lift this
degeneracy depends on the flavor and chiral structure of the vertex corrections. The quark ratios and asymmetries could in principle
disentangle this kind of correction
\begin{align}
    \frac{\delta R_q}{R_q}
    =
    \Delta_q-\Delta_{\rm had}, \qquad
    \frac{\delta A_{\rm FB}^{0,q}}{A_{\rm FB}^{0,q}}
    =
    \frac{\delta A_q}{A_q}
    =
    \frac{1-A_q^2}{A_q}
    \left(
        \frac{\delta g_L^{Zq}}{g_L^{Zq}}
        -
        \frac{\delta g_R^{Zq}}{g_R^{Zq}}
    \right),
    \label{eq:alphas_flavor_discriminants}
\end{align}
which both vanish identically only if every quark coupling receives
the same relative correction,
\begin{equation}
    \delta g_L^{Zq}=\epsilon g_L^{Zq},
    \qquad
    \delta g_R^{Zq}=\epsilon g_R^{Zq},
    \qquad q=u,d,s,c,b.
    \label{eq:alphas_aligned_vertices}
\end{equation}
In the SMEFT, this correlated direction corresponds at leading order
to the flavor universal Warsaw basis coefficients
$\{C_{Hq}^{(1)},C_{Hq}^{(3)},C_{Hu},C_{Hd}\}
=(\epsilon/v^2)\{s_W^2/3,c_W^2,4s_W^2/3,-2s_W^2/3\}$,
altered then by non-universal SM radiative corrections and
SMEFT RG evolution. Enforcing an exactly flat direction in concrete
models is thus unrealistic. Nevertheless, a substantial NP sensitivity loss
can persist even when the degeneracy is only approximate, with maximum loss as in \cref{eq:maxLoss}.

\begin{figure}[!htb]
    \centering
    \includegraphics[width=\textwidth]{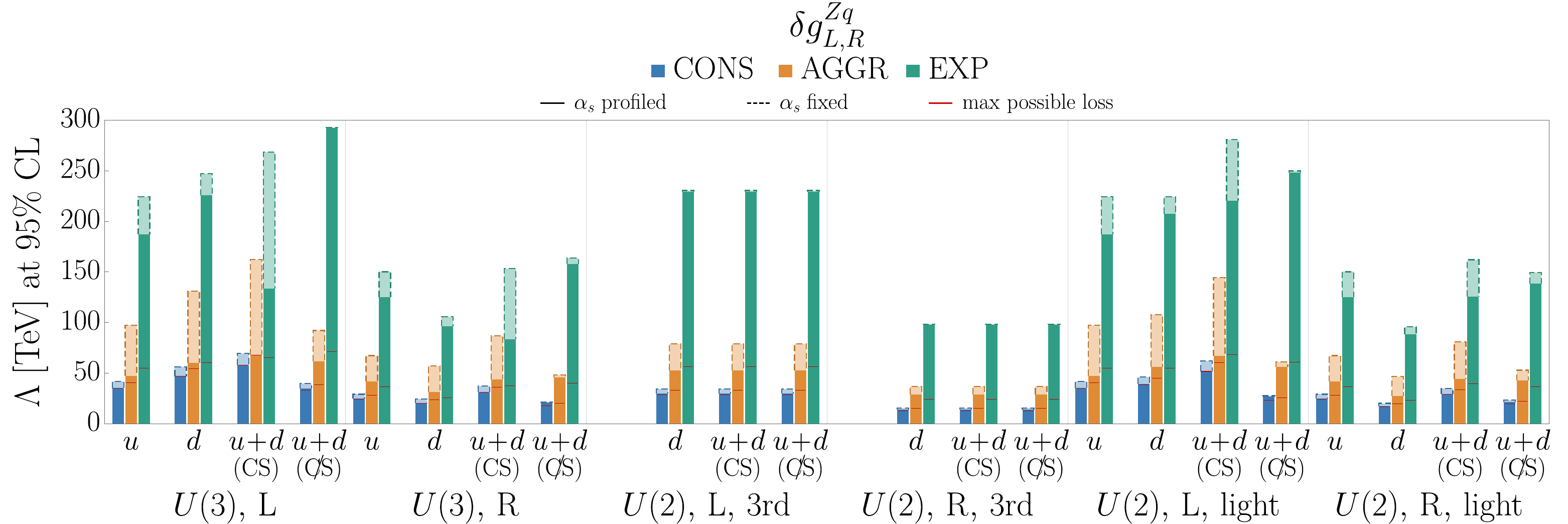}
\caption{Projected $95\%$ CL ($\Delta\chi^2=3.84$) reach on the NP scale $\Lambda$ for shifts of the
left- and right-handed quark $Z$ couplings, flavor universal ($U(3)$) or confined to the third or
the first two generations ($U(2)$), for up quarks ($u$), down quarks ($d$) or both with opposite (CS)
or equal ($\slashed{\mathrm{CS}}$) shifts, see \cref{eq:alphas_chiral_patterns}. Solid and dashed
bars: $\alphas$ profiled and fixed. Red marks: the fixed-$\alphas$ reach divided by the maximal
loss of \cref{eq:maxLoss}.
}
    \label{fig:alphas_vertex_barplot}
\end{figure}

In \cref{fig:alphas_vertex_barplot}, we illustrate this loss for
effective shifts of the left-handed (L) and right-handed (R) quark $Z$ couplings.
We use the full set of EWPOs, including the $t\bar t$ top mass determination, and
compare fits with $\alphas$ fixed or profiled, profiling the remaining
SM inputs in both cases. Each pattern is controlled by a single effective parameter
$\delta g_{L,R}^{Zq}$, expressed in terms of SMEFT Wilson coefficients
evaluated at the $Z$-pole. We consider flavor universal shifts ($U(3)$ flavor symmetry), and
shifts confined to the third generation or common to the
first two ($U(2)$ flavor symmetry).
The labels $u$ and $d$ denote shifts restricted to up or down quarks. For left-handed quarks these require
$C_{Hq}^{(1)}=-C_{Hq}^{(3)}$ and
$C_{Hq}^{(1)}=C_{Hq}^{(3)}$, respectively, while for right-handed
quarks they are generated by $C_{Hu}$ or $C_{Hd}$ individually.
For $u+d$ we consider two benchmarks, defined with respect to the custodial embedding
$q_L\sim(\bm{2},\bm{1})$ and $q_R=(u_R,d_R)\sim(\bm{1},\bm{2})$ under
$SU(2)_L\times SU(2)_R$~\cite{Kribs:2020jgn}:\footnote{The
$P_{LR}$ protection of $Zb_L\bar b_L$ in \cref{sec:mt} uses a different
custodial embedding, corresponding to an LH $u$-only pattern for the
third generation.} opposite-sign vertex shifts (CS), which respect it in the $g'\to0$ limit,
and equal-sign shifts ($\slashed{\mathrm{CS}}$), which maximally violate it. In the SMEFT,
\begin{align}
    \mathrm{CS}:\qquad&
    C_{Hq}^{(1)}=0, C_{Hq}^{(3)} \neq  0 &(\mathrm{L}),&
    & C_{Hu}&=-C_{Hd} &(\mathrm{R}),&
    \nonumber\\
    \slashed{\mathrm{CS}}:\qquad&
    C_{Hq}^{(1)}\neq0, C_{Hq}^{(3)}=0 & (\mathrm{L}),&
    & C_{Hu}&=C_{Hd}  &(\mathrm{R}).&
    \label{eq:alphas_chiral_patterns}
\end{align}
For right-handed quarks, the CS relation in \cref{eq:alphas_chiral_patterns} is
only the neutral-current part of the full combination
$C_{Hu}=-C_{Hd}=-C_{Hud}/2$.

For the flavor universal left-handed CS benchmark, the opposite vertex
shifts approach a common relative correction to the quark widths
as $g'\to0$. Hypercharge controls the residual differences, giving
$\delta R_q/R_q=\mathcal{O}(g'^2)$ and
$\delta A_q/A_q=\mathcal{O}(g'^4)$ at tree level.
This explains why the loss essentially saturates \cref{eq:maxLoss} in CONS and
AGGR, with the flat direction lifted by the $\alphas$ prior. In EXP, the loss stays below this maximum because $R_b$ and $R_c$ partially lift the degeneracy,
mainly through their non-universal SM $\alphas$ dependence: the 1-loop QCD correction cancels in the ratios, but the relatively large custodial breaking
$\mathcal{O}(\alphas^2)$ axial singlet contribution from the
top-bottom mass splitting survives
\cite{Kniehl:1989bb,Dubovyk:2019szj}. For a right-handed correction, the width differences and asymmetry
shifts enter at the same order in $g'$ as the inclusive width
correction, reducing the degeneracy. 
In \cref{sec:alphas_example}, we realize these two directions in simple vectorlike quark models and show that the degeneracy persists once we include 1-loop matching and running.

More generally, the degeneracy is lifted to the extent
that $R_b$ and $R_c$ feature larger shifts than $\Delta_{\rm had}$. The
maximally CS-breaking combination moves the up and down partial widths
in opposite directions, so that $\Delta_{\rm had}$ largely cancels while
$R_q$ shifts in full, and the loss is much reduced. Restricting instead the
correction to either up or down quarks or to light generations gives
$\delta R_{b,c}/R_{b,c}=\mathcal{O}(1)\times\Delta_{\rm had}$, e.g.\
$\delta R_b/R_b\simeq-\Delta_{\rm had}$ for light quarks, which is not
enough in AGGR, where the losses remain about 2. A pure bottom quark
correction has
$\delta R_b/R_b\simeq(1/R_b-1)\Delta_{\rm had}\simeq3.6\,\Delta_{\rm had}$,
and the loss is reduced to $1.3$--$1.5$. A right-handed bottom
shift also leaves a sizable signal in $A_{\rm FB}^{0,b}$. In EXP, $R_b$
and $R_c$ are precise enough to resolve all flavor dependence, greatly limiting the possible loss.

In principle, a flavor universal correction confined to the charged lepton $Z$ couplings can also be compensated by a shift of $\alphas$ in $R_\ell$. However, $\Gamma_Z$ lifts the degeneracy already at leading order, regardless of the custodial properties of the correction: along the flat direction $\delta\Gamma_Z/\Gamma_Z\simeq 0.8\,\Delta_{\rm lep}$, where $\Delta_{\rm lep}$ is defined analogously to $\Delta_{\rm had}$ above. With our $\alphas$ prior, this already reduces the possible loss on the NP scale to $(1.1, 1.4, 1.6)$ in CONS, AGGR, and EXP, respectively. The loss is largest in EXP, where the leptonic ratios are measured more precisely than the total $Z$ width, but remains smaller than for a universal hadronic width correction.\footnote{Generic corrections also shift the forward-backward asymmetries. However, this effect can itself be weakened by a degeneracy with $\alphaem$ (see \cref{sec:alphaem}).}

Finally, as for $m_t$, one can define derived observables whose sensitivity to the uncertainty in $\alphas$ is suppressed. A trivial example is provided by the leptonic ratios \cite{Peskin:1995ev}
\begin{align}
R_{\ell/e}\equiv\frac{R_e}{R_\ell}
=\frac{\Gamma_\ell}{\Gamma_e},
\qquad \ell=\mu,\tau,
\end{align}
which probe lepton flavor non-universality. Flavor universal shifts can be retained by the absolute leptonic width, reconstructed from the basic EWPOs as
\begin{align}
\Gamma_e
=\Gamma_Z\sqrt{\frac{m_Z^2\sigma_{\rm had}^0}{12\pi R_e}},
\end{align}
with relative uncertainty of $\approx 6 (1) \times 10^{-5}$ for the CONS (EXP) scenario.
The explicit dependence on the hadronic width largely cancels; using \cref{tab:EWPOs_input_normalized}, the $\alphas$ lattice prior impact is well below the experimental resolution.

\begin{figure}[!htb]
\centering
\includegraphics[width=0.49\linewidth]{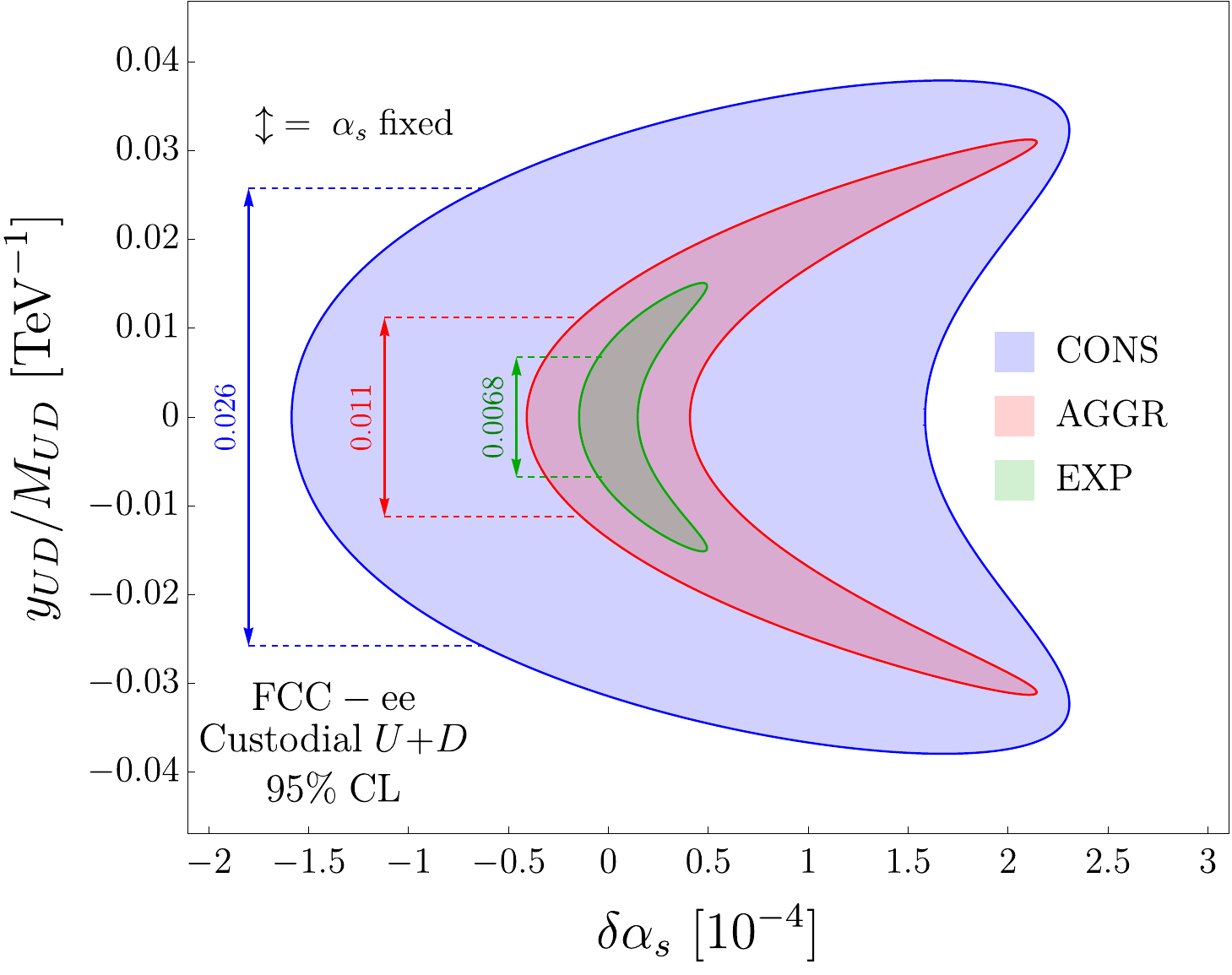}
\hfill
\includegraphics[width=0.49\linewidth]{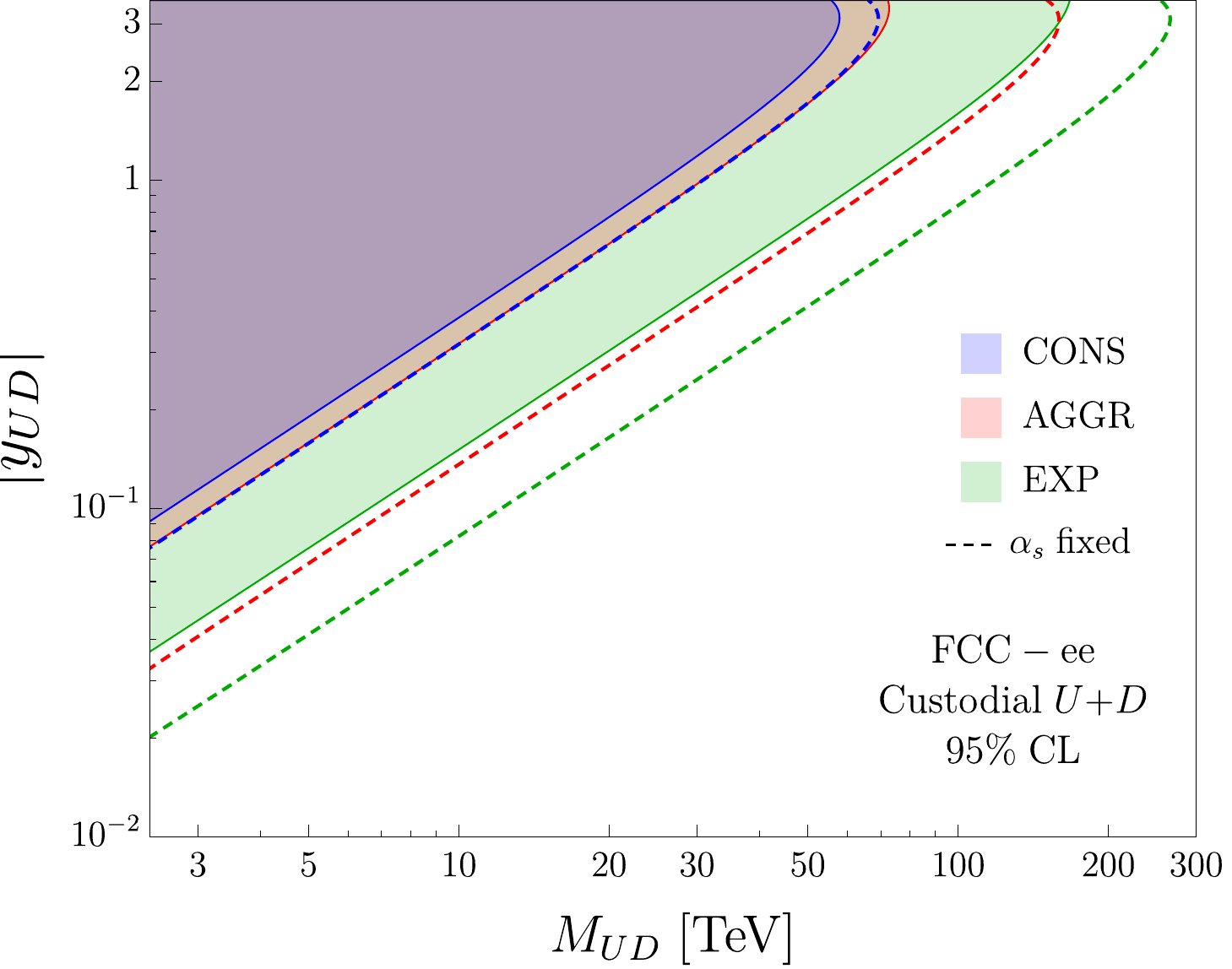}
\hfill
\includegraphics[width=0.49\linewidth]{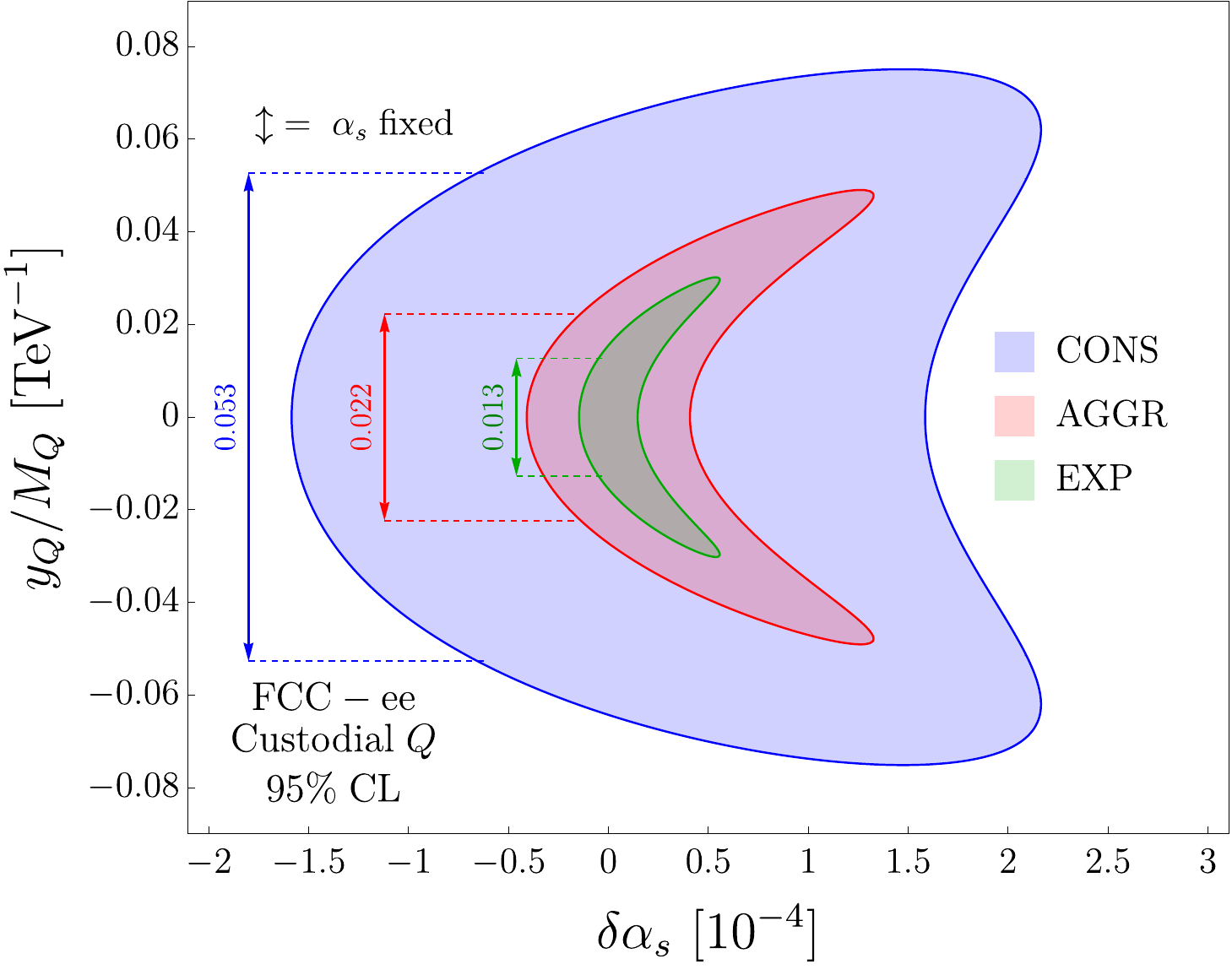}
\hfill
\includegraphics[width=0.49\linewidth]{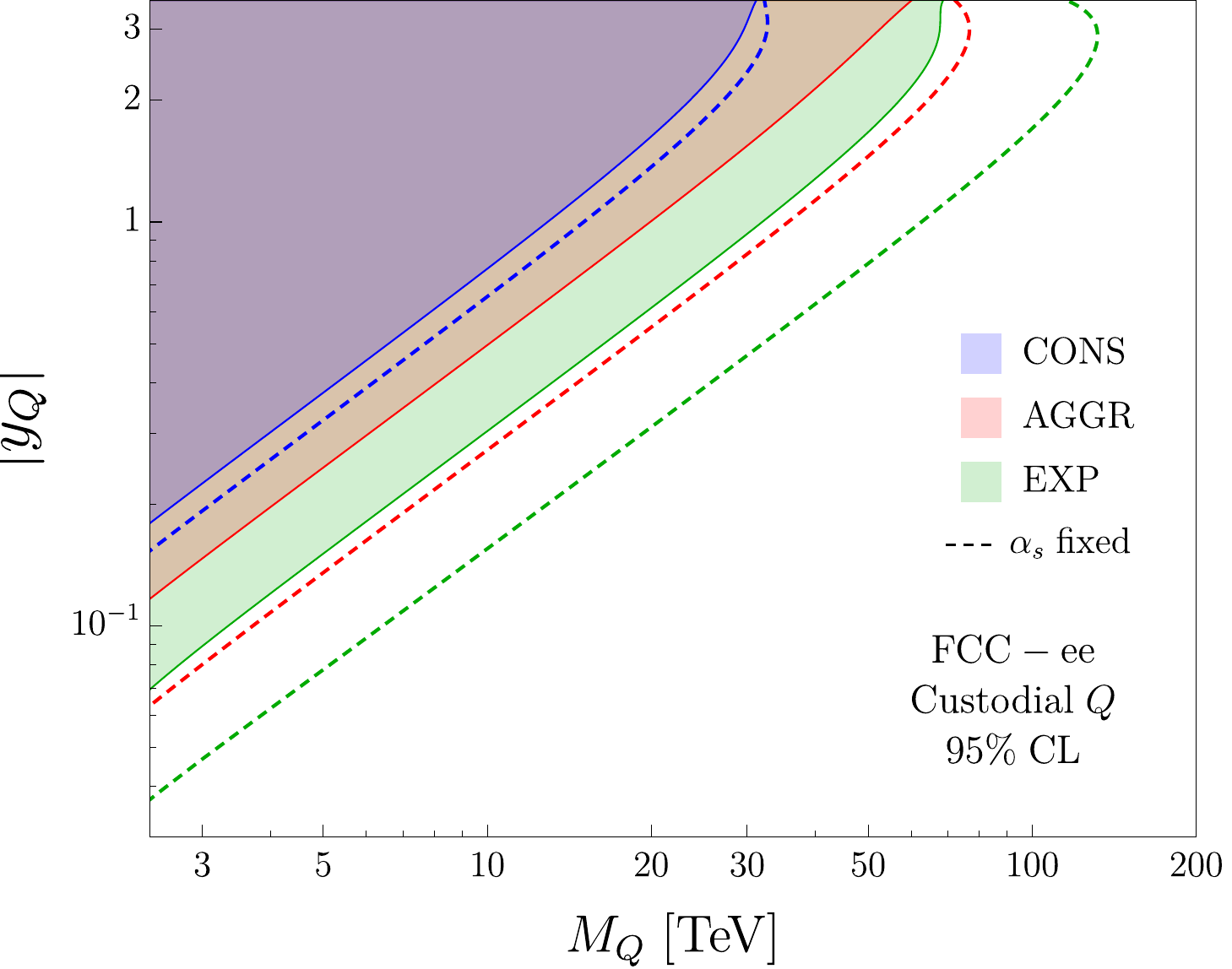}
    \caption{Projected 95\% CL regions for the custodial $U+D$ (top) and $Q$ models (bottom), marginalizing over the remaining SM inputs. Left: $(\delta \alphas,y/M)$ plane, where the arrows show the
    bounds with fixed $\alphas$. Right: reach in the $(M,|y|)$ plane with $\alphas$ profiled (shaded) or fixed (dashed).}
    \label{fig:alphas_model_fit}
\end{figure}

\subsubsection{Flavor universal, custodial vectorlike quarks} 
\label{sec:alphas_example}

The two flavor universal CS directions in
\cref{fig:alphas_vertex_barplot} can be realized in simple
renormalizable vectorlike quark models consisting of a weak doublet $Q$
or two weak singlets $(U,D)$ grouped in a custodial $SU(2)_R$
doublet. Taking them to be flavor triplets~\cite{Greljo:2023adz}, their interactions are
\begin{align}
    \mathcal{L}_{U+D} &\supset
    -y_{UD}\,\delta_{ij}\,\bar q_{L,i}\Sigma
    \begin{pmatrix}
        U_{j}\\
        D_{j}
    \end{pmatrix}
    + \mathrm{h.c.},\\
    \mathcal{L}_{Q} &\supset
    -y_Q\,\delta_{ij}\,\bar Q_{i}\Sigma\,q_{R,j}
    + \mathrm{h.c.},
\end{align}
where $\Sigma=(\widetilde H,H)$ is the Higgs bidoublet
\cite{Sikivie:1980hm}. Tree-level matching gives
\begin{align}
    [C_{Hq}^{(3)}]_{ij}
    &= -\delta_{ij}\frac{|y_{UD}|^2}{2M_{UD}^2},
    \nonumber\\
    [C_{Hu}]_{ij}=-[C_{Hd}]_{ij}
    &=-\frac12[C_{Hud}]_{ij}
    =-\delta_{ij}\frac{|y_Q|^2}{2M_Q^2},
\end{align}
which are precisely the LH and RH CS relations discussed above.
This structure might arise in specific corners of Higgs compositeness
\cite{Redi:2011zi,Bellazzini:2014yua}.

In \cref{fig:alphas_model_fit}, we show the FCC-ee EWPO Asimov
fits for the custodial $U+D$ and $Q$ models, profiling over
the remaining SM inputs. The left panels retain the SMEFT matching up to 1-loop finite terms proportional to
$|y|^2/M^2$, NLO EWPOs \cite{Biekotter:2025nln} and 1-loop RGEs with the SM
running resummed \cite{Fuentes-Martin:2020zaz} from a reference matching scale $\mu=50\,\mathrm{TeV}$, and display the 95\% CL $(\delta\alphas,y/M)$ contours.
The right panels also include the finite $|y|^4/M^2$ and
pure gauge matching contributions and show the corresponding
reach in the $(M,|y|)$ plane, with $\alphas$ profiled
(shaded) or fixed (dashed). The effect of the quartic terms is particularly evident at large $y$, partially canceling against the quadratic terms around $|y|\approx 3$.
We restrict the displayed range to $M\gtrsim2.4\,\mathrm{TeV}$
to stay above the expected reach of direct searches at the HL-LHC~\cite{Altmann:2025feg}, which makes the pure gauge-term contribution irrelevant in these models.

At fixed $|y|=1$, profiling $\alphas$ gives 95\% CL mass reaches of
$(31,37,79)\,\mathrm{TeV}$ for $U+D$ and
$(16,24,39)\,\mathrm{TeV}$ for $Q$, corresponding to losses
of $(1.2,2.3,1.8)$ and $(1.2,1.8,2.0)$, in CONS, AGGR and EXP. This confirms the robustness of
\cref{fig:alphas_vertex_barplot}: in $U+D$, the CONS and
AGGR losses remain close to the maximal
estimate of \cref{eq:maxLoss}, while EXP benefits from the
more precise $R_b$ and $R_c$ measurements.
Notably, top Yukawa SMEFT running generates
$\delta R_b/R_b\simeq
[7y_t^2/(10\pi^2)]\,v^2 C_{Hq}^{(3)}
\log(\mu/m_Z)$
at leading-log for $g'\to0$, numerically comparable to
the $\mathcal{O}(\alphas^2)$ SM contribution along the
cancellation direction discussed above. For $Q$, the ratios and asymmetries already distinguish
the right-handed correction at tree level, consistent with
\cref{fig:alphas_vertex_barplot}. The substantial loss therefore persists in the concrete
models after including finite 1-loop matching and running.

\subsection{Electromagnetic Coupling}
\label{sec:alphaem}

The case of $\alphaem$ has been partially discussed in
\cite{Riembau:2025ppc}.
With the most
aggressive FCC-ee projections, including those for the input parameters in
\cref{tab:inputs}, \cref{eq:maxLoss} already implies a maximal loss of about
a factor of two in the NP scale reach. 

As evident from \cref{tab:EWPOs,tab:EWPOs_input_normalized}, the observables
most sensitive to $\alphaem$ are the asymmetries. This dependence arises
mainly through the effective weak mixing angle $s_{\rm eff}^{2,f}$. At
leading order in the $\{\alphaem,G_F,m_Z\}$ input scheme,
\begin{equation}
  \left.\delta s_{\rm eff}^{2,f}\right|_{\rm SM}
  \supset \frac{s_W^2 c_W^2}{c_W^2-s_W^2} \frac{\delta\alphaem}{\alphaem}.
  \label{eq:alphaem_seff_SM}
\end{equation}
The sensitivity of the asymmetries is
enhanced by the small leptonic vector coupling,
$g_V^\ell/g_A^\ell=1-4s_{\rm eff}^{2,\ell}$. NP that produces the same
universal angle shift is therefore degenerate with an indirect
determination of $\alphaem$ from these asymmetries.

This is naturally realized for universal NP, whose leading corrections to EWPOs are described by the oblique parameters $\widehat S$, $\widehat T$,
$ W$, $ Y$~\cite{Peskin:1991sw,Barbieri:2004qk,Wells:2015uba}. Their contributions can be encoded as, at leading order,
\begin{equation}
\begin{aligned}
\delta s_{\rm eff}^{2,f}  &\supset 
\frac{s_W^2}{c_W^2-s_W^2}
\left[
c_W^2 \frac{\delta \alphaem}{\alphaem}+\widehat S-c_W^2\widehat T
-s_W^2  W-c_W^2  Y
\right],
\\
\delta\rho_Z
&=\widehat T-  W-\frac{s_W^2}{c_W^2}  Y, \\
\frac{\delta m_W}{m_W^{\rm SM}}&=
\frac{
-s_W^2 \frac{\delta \alphaem}{\alphaem}+c_W^2\widehat T-2s_W^2\widehat S
+s_W^2( W+  Y)}
{2(c_W^2-s_W^2)},
\end{aligned}
\label{eq:alphaem_oblique_Z}
\end{equation}
where $\delta\rho_Z$ is the universal fractional shift
of the SM normalization, $\rho_Z^f=(\rho_Z^f)_{\rm SM}(1+\delta\rho_Z)$, entering the $Z$ couplings as $g_V^f=\sqrt{\rho_Z^f}\left(T_3^f-2Q_fs_{\rm eff}^{2,f}\right), g_A^f=\sqrt{\rho_Z^f}\,T_3^f$. 

Among the individual oblique directions, both $\widehat S$ and $ Y$ are aligned with $\alphaem$: the $s^{2,f}_{\rm eff}$ flat directions are $\widehat S=-c_W^2 \delta \alphaem/\alphaem$ or $ Y=\delta \alphaem/\alphaem$, respectively, and along these,
\begin{equation}
\begin{aligned}
\widehat S \text{ flat direction}:\quad
\delta\rho_Z&=0, \qquad
&\frac{\delta m_W}{m_W^{\rm SM}}&=\frac{s_W^2}{2} \frac{\delta \alphaem}{\alphaem},
\\
 Y  \text{ flat direction}:\quad
\delta\rho_Z&=-\frac{s_W^2}{c_W^2}\frac{\delta \alphaem}{\alphaem}, \qquad
&\frac{\delta m_W}{m_W^{\rm SM}}&=0.
\end{aligned}
\label{eq:alphaem_SY_residuals}
\end{equation}
Thus, the $\widehat S$ degeneracy is lifted only by a suppressed $m_W$ shift, while the $Y$ degeneracy is lifted only by a suppressed normalization shift in the $Z$ widths. By contrast, a pure $\widehat T$ or $ W$ flat direction leaves an unsuppressed $\delta m_W/m_W^{\rm SM}=(1/2)\delta \alphaem/\alphaem$, along with a non-vanishing normalization shift. The parameters $ W$ and $ Y$ also induce energy-enhanced contributions to fermion pair production above the $Z$-pole, which can provide complementary constraints. These are efficient for $ W$, but less for $ Y$ due to the $g'{}^2/g^2$ relative suppression upon use of the equations of motion \cite{Greljo:2024ytg}, in particular for the most aggressive scenarios.

\begin{figure}
    \centering
    \includegraphics[width=0.49\linewidth]{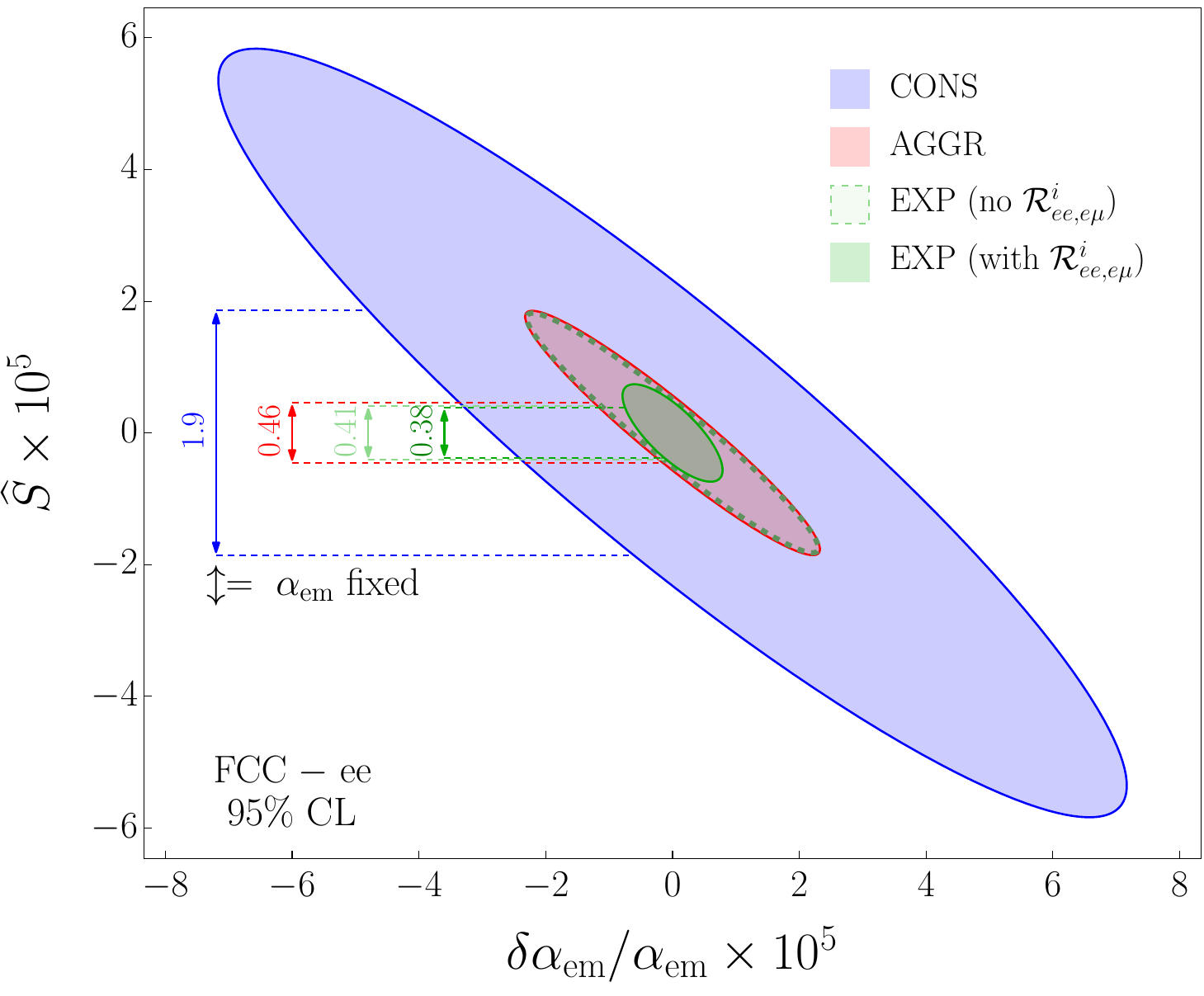}
    \hfill
    \includegraphics[width=0.49\linewidth]{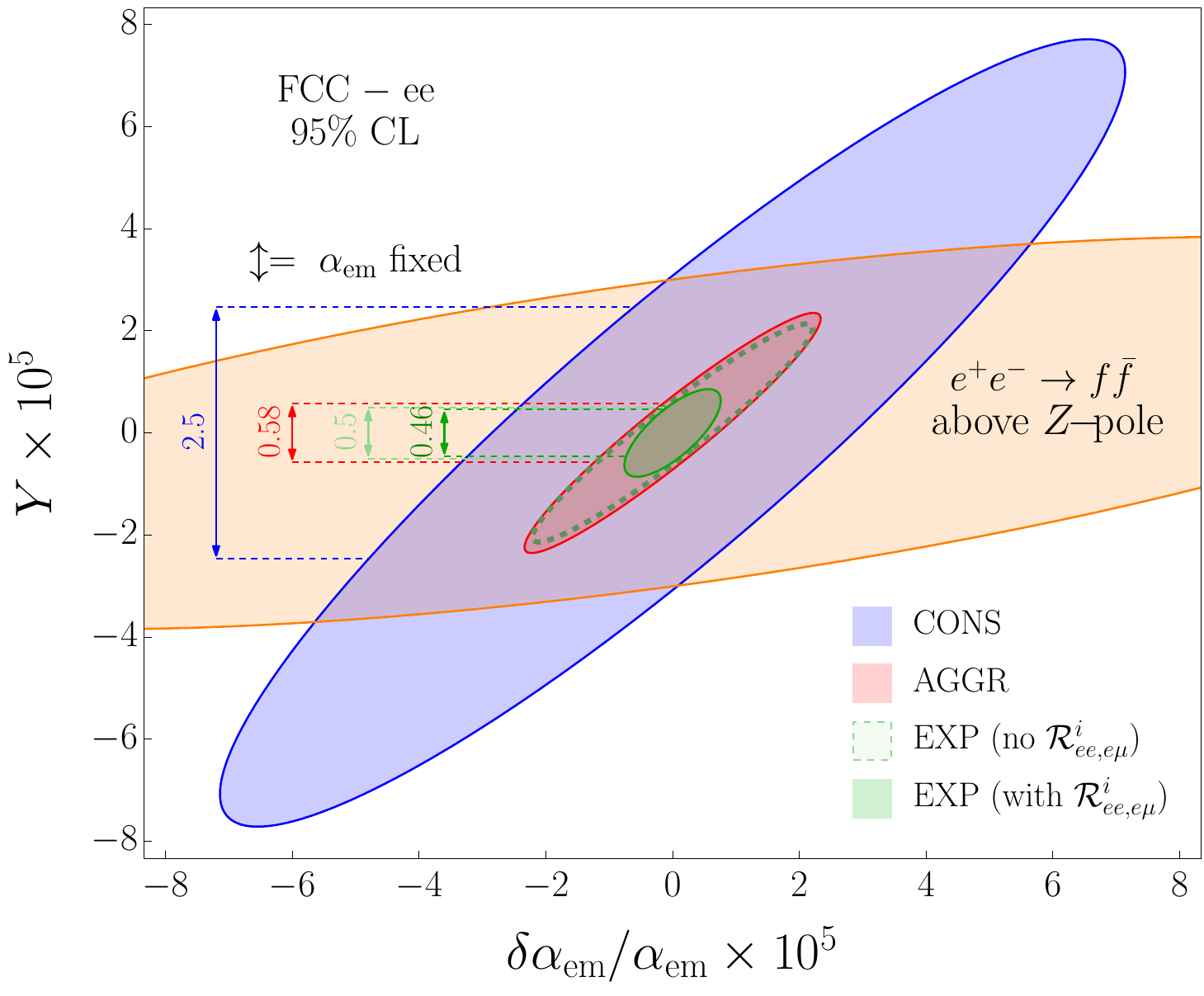}
    \caption{Joint $95\%$ CL regions in the
    $(\delta\alphaem/\alphaem,\widehat S)$ and $(\delta\alphaem/\alphaem, Y)$ planes for the EWPO scenarios
    CONS, AGGR, EXP marginalizing over the remaining
    input parameters and setting all other NP parameters to zero.
    For EXP, the dashed light green and solid dark green contours exclude
    and include, respectively, the observables
    $\mathcal{R}_{ee,e\mu}^i$ of \cite{Riembau:2025ppc}.
    The vertical arrows indicate the one-parameter $95\%$ CL limits on
    $\widehat S$ and $ Y$ obtained with $\alphaem$ fixed to its reference value,
    marginalizing over the other input parameters. The orange ellipse in the right panel shows the constraint from fermion pair production above the $Z$-pole alone, with $m_Z$, $m_t$ and $\alphas$ profiled and no prior on $\alphaem$. Its tilt reflects the $\alphaem$ dependence of the above-pole predictions.}
    \label{fig:SYvEMfit}
\end{figure}

We illustrate the two alignments in \cref{fig:SYvEMfit}, showing the joint $95\%$ CL regions in the $(\delta\alphaem/\alphaem,\widehat S)$ and $(\delta\alphaem/\alphaem, Y)$ planes from pole observables and input constraints, marginalizing over the remaining input parameters and setting the other NP parameters to zero in each case. The correlations are very strong in both CONS and AGGR, with $\rho = (-0.91,-0.95)$ for $\widehat S$ and $\rho = (0.73,0.93)$ for  $ Y$ (including above-pole data). Without the additional observables of \cite{Riembau:2025ppc}, EXP also remains strongly degenerate for both, with contours similar to those of AGGR. In both scenarios, the approximate flat directions are constrained predominantly by their common $\alphaem$ prior in \cref{tab:inputs}: the residual pole information in \cref{eq:alphaem_SY_residuals} provides weaker complementary constraints. For $ Y$, fermion pair production above the $Z$-pole, shown separately, provides complementary information along the degeneracy, particularly in CONS, while its projected sensitivity is weaker than the pole constraints in AGGR and EXP. Since its predictions also depend on $\alphaem$, this constraint is itself tilted in the $(\delta\alphaem/\alphaem, Y)$ plane.\footnote{Above the $Z$-pole we use the observables of \cite{Greljo:2024ytg}, namely $R_{b,c,s}$, $R_{e,\mu,\tau}$ and $A_{\rm FB}^{\mu,\tau}$ at $\sqrt s=163$, $240$ and $365$~GeV and $R_t$ at $365$~GeV, with the luminosities of \cite{FCC:2025lpp} and a $0.05\%$ uncertainty on $R_e$, and tree-level SMEFT predictions retaining their full dependence on the SM inputs and Wilson coefficients.} 

The situation changes in EXP when we include the observables $\mathcal{R}_{ee,e\mu}^i$ of \cite{Riembau:2025ppc} to improve the determination of $\alphaem$. These compare electron, positron, and muon angular distributions in the forward region, where $t$-channel photon exchange in Bhabha scattering competes with resonant $Z$ exchange. The photon contribution supplies an $\alphaem$ dependence not aligned with the universal effective angle shift. Including the correlated NP contributions to these bins, the profiled bounds on both $\widehat S$ and $Y$ improve substantially, with their correlations with $\alphaem$ decreasing in magnitude to $0.76$ and $0.73$, respectively. This highlights the importance of these observables and motivates dedicated experimental and theoretical studies to establish whether their projected statistical precision can be reached.

To summarize, allowing $\alphaem$ to vary within the priors of \cref{tab:inputs} weakens the individual oblique parameter bounds: the bounds with $\alphaem$ fixed are stronger by the factors
\begin{equation}
\begin{array}[c]{c@{\;}|ccc}
& \mathrm{CONS} & \mathrm{AGGR} & \mathrm{EXP} \\[1pt]
\midrule
\widehat S & 2.4 & 3.2 & 3.5\;(1.5) \\
\widehat T & 1.8 & 1.8 & 1.7\;(1.3) \\
W          & 1.0 & 1.2 & 1.3\;(1.1) \\
Y          & 1.5 & 2.8 & 3.0\;(1.5)
\end{array} \quad.
\label{eq:oblique_loss}
\end{equation}
The values in parentheses include the $\mathcal{R}_{ee,e\mu}^i$ observables, and the $t\bar t$ top mass determination is always included. The remaining SM inputs are profiled in both cases, with the other NP parameters set to zero, and with above-$Z$ fermion pair production included. The degradation is largest for $\widehat S$ and, in AGGR and EXP, for $Y$, smaller for $\widehat T$ (about $1.8$) and smallest for $W$, consistent with the arguments above.

A combination of pole observables in which the leading $\alphaem$ dependencies cancel, $\mathcal{D}^{\rm em}$, is constructed in \cref{app:Dem}. Its sensitivity is however substantially weaker than that of the global fit. We now turn to example models realizing the flat $\widehat S$ and $ Y$ directions.

\subsubsection{Model examples for $\widehat S$ and $ Y$}
\label{sec:alphaem_example}

In this section, we provide three motivated NP examples which could hide in $\alphaem$.

\paragraph{Composite Higgs Models.} In composite Higgs models, vector resonances generate $\widehat S$ at tree level. As we now show, this can be the leading signal for moderate and large $g_*$ and a mostly
composite $t_R$. In particular, for a custodially symmetric, minimally coupled strong sector with resonance scale $m_*=g_*f$ and $P_{LR}$ protection of $Zb_L\bar b_L$, the leading power counting at the matching scale results in \cite{Giudice:2007fh}
\begin{equation}
\begin{gathered}
\widehat S\sim c_S\frac{m_W^2}{m_*^2},\\
\frac{\delta\kappa_V}{\widehat S}
\sim \frac{2 c_H}{c_S}\frac{g_*^2}{g^2}, \qquad
\frac{ W}{\widehat S}
\sim\frac{c_{2W}}{c_S}\frac{g^2}{g_*^2}, \qquad
\frac{ Y}{\widehat S}
\sim\frac{c_{2B}}{c_S}\frac{g'{}^2}{g_*^2}, \qquad
\frac{\widehat T_{\rm th}}{\widehat S}
\sim\frac{N_c}{8\pi^2g^2}\frac{c_{\rm th}}{c_S}\lambda_L^4.
\end{gathered}
\label{eq:alphaem_CHM_counting}
\end{equation}
Here the $c_i$ are coefficients of $O(1)$, we assumed a common compositeness scale $m_*$, and $\delta\kappa_V=g_{hVV}/g_{hVV}^{\rm SM}-1$. The latter is generated by $\mathcal{O}_{H\Box}=(H^\dagger H)\Box(H^\dagger H)$,
$\delta\kappa_V=v^2C_{H\Box}$ and $C_{H\Box}\sim-c_H\,g_*^2/(2m_*^2)$, with $c_H=1$ in the minimal coset. The estimate for $\widehat T_{\rm th}$ assumes that $q_L$ mixes with a custodial bidoublet and $t_R$ with a singlet, with $\lambda_L=g_*\epsilon_L\simeq y_t/\epsilon_R$ and $\epsilon_R\leq1$, see \cref{sec:mt}. It therefore scales as $y_t^4/\epsilon_R^4$, and is smallest near the composite $t_R$ limit.
Although both $\widehat S$ and $ Y$ exhibit the alignment discussed above, for comparable matching coefficients $ Y$ is accompanied by a larger $ W$, as $ Y/ W\sim(c_{2B}/c_{2W})g'{}^2/g^2$. The weaker $\alphaem$ alignment of $ W$ and its complementary above-pole constraints therefore obstruct a pure $ Y$ flat direction. We focus instead on the $\widehat S$-dominated regime.

The running of $C_{H\Box}$ within the SMEFT also generates additional $\widehat S$ and
$\widehat T$ contributions proportional to $g_*^2$ \cite{Barbieri:2007bh,Elias-Miro:2013mua,Stefanek:2024kds,Haisch:2026hij}. At leading log,
and including the top-enhanced 2-loop double log terms in $\widehat T$,
\begin{equation}
\frac{\widehat S_{\rm RG}}{\widehat S}\sim\frac{2c_H}{3c_S}\,
\frac{g_*^2}{16\pi^2}\log\frac{m_*}{m_Z},
\qquad
\frac{\widehat T_{\rm RG}}{\widehat S_{\rm RG}}\simeq-9\tan^2\theta_W
\left[1-\frac{3y_t^4}{g'{}^2}\,\frac{1}{16\pi^2}\log\frac{m_*}{m_Z}+\dots\right],
\label{eq:alphaem_CHM_RG}
\end{equation}
where $m_Z$ represents the generic running to the electroweak scale. The $y_t^4$ term arises
from the mixing of $C_{H\Box}$ into the $Zt\bar t$ operators, which in turn run into
$\widehat T$, and has opposite sign with respect to the 1-loop gauge running contribution. The dots denote higher orders of the leading-log series, including subleading $y_t^2$ terms. For $m_*\gtrsim10$~TeV the $y_t^4$ term is of order one and the series has to be resummed. Note that no $y_t^2$ correction from
$C_{H\Box}$ to $Zb_L\bar b_L$ is generated at 1-loop: the RGEs only affect
$Zt\bar t$.

\begin{figure}[!htb]
    \centering
    \includegraphics[width=0.75\linewidth]{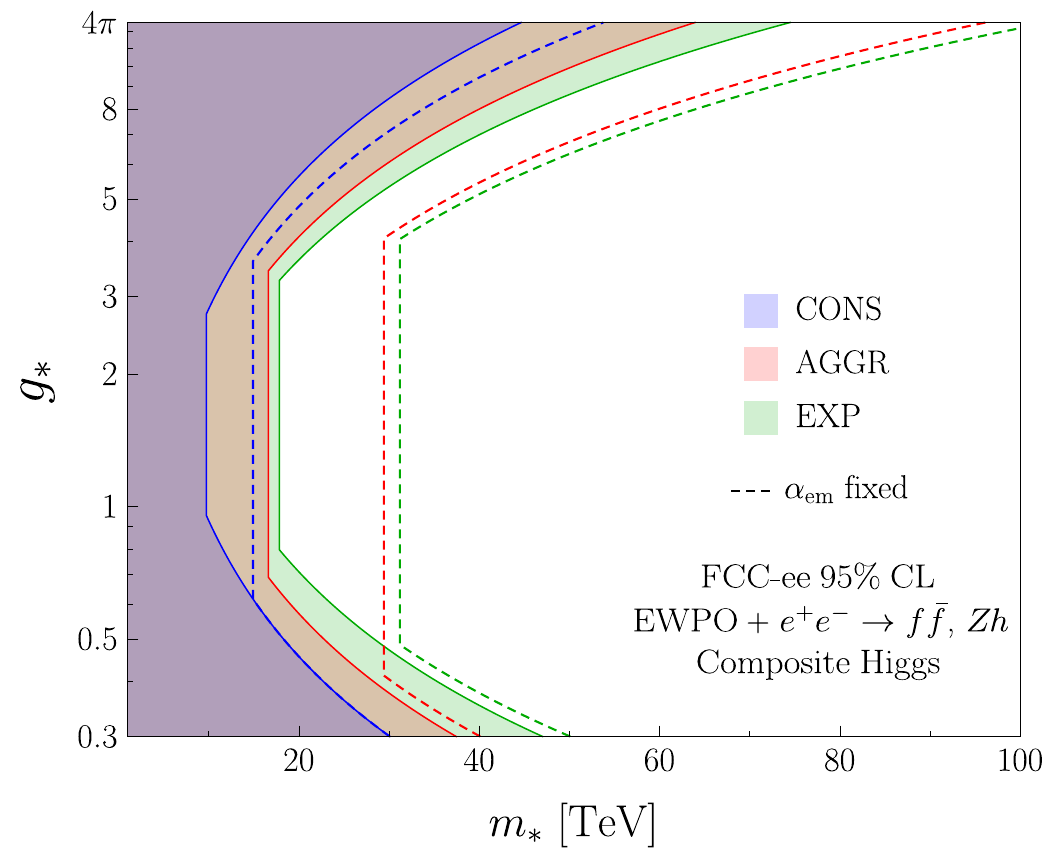}
    \caption{Projected FCC-ee $95\%$ CL regions in the $(m_*,g_*)$ plane for the oblique sector of composite Higgs models, marginalizing over the SM inputs. Dashed lines show the corresponding
    bounds with fixed $\alphaem$. At each $g_*$ the strongest single coefficient bound from \cref{eq:alphaem_CHM_counting} is
    shown.}
\label{fig:CHM_loss}
\end{figure}

The hierarchy in \cref{eq:alphaem_CHM_counting,eq:alphaem_CHM_RG} must be compared with the
experimental sensitivities. \Cref{fig:CHM_loss} shows the $95\%$ CL reach in the ($m_*, g_*$) plane for the combined pole and above-pole likelihood as before, excluding the
$\mathcal{R}_{ee,e\mu}^i$ observables, retaining the $t\bar t$ run and marginalizing over the SM
inputs, with $\alphaem$ either fixed or profiled.\footnote{At each $g_*$ we show the strongest
of the bounds obtained switching on one Wilson coefficient of \cref{eq:alphaem_CHM_counting} at a time
setting $c_i=1$ \cite{Glioti:2024hye,Stefanek:2024kds,Haisch:2026eyq}, with all coefficients evolved from $m_*$ to the electroweak scale with the full 1-loop resummed running,
which includes the RG contributions of \cref{eq:alphaem_CHM_RG} for $c_H$.}
The vertical segments correspond to the reach from the matching contribution to $\widehat S$,
independent of $g_*$, and here the $\alphaem$ degeneracy is the largest. At $g_*\gtrsim 3$--$4$ the RG
contributions in \cref{eq:alphaem_CHM_RG} catch up. The partial cancellation between the 1-loop and 2-loop contributions to $\widehat T_{\rm RG}$ is milder once the logs are resummed, so that $\widehat T_{\rm RG}$ and $\widehat S_{\rm RG}$ are comparable, and the bound is still affected by the degeneracy, although less than for pure $\widehat S$ (see \cref{eq:oblique_loss}). At small $g_* \lesssim 0.5-1$ the bound
is driven by $W$, and the degeneracy is lifted. Corrections to $\sigma(ZH)$ become comparable to the electroweak constraints only in CONS at the largest $g_*$.\footnote{We use the FCC-ee prospects for $\sigma(ZH)$ and $\sigma(ZH)\times{\rm BR}$ at 240 and
365 GeV from \cite{Li:2025kjy,Selvaggi:2025kmd} including systematic uncertainties, with the theory
uncertainties of \cite{deBlas:2026vrz} in CONS and AGGR.} The threshold contribution $\widehat T_{\rm th}$ is also subleading
for $\epsilon_R\gtrsim0.5$.
We conclude that $\widehat S$ is dominant for moderate $g_*$, provided the top is
mostly right composite, and in this regime a degradation of the reach on $m_*$ up to a factor
of $1.8$ can occur due to the $\alphaem$ degeneracy with $\widehat S$. At larger $g_*$ the degradation is smaller but not negligible, due to the partial degeneracy of $\widehat T$ with $\alphaem$ (\cref{eq:oblique_loss}).

These estimates cover the bosonic sector only. Beyond $\widehat T_{\rm th}$ and the top-partner loop
effects of \cref{sec:mt}, the composite top sector can generate four-top operators and modified $Zt\bar t$
couplings, which feed $\widehat T$ through RG running and can dominate the reach at large
$g_*$~\cite{Stefanek:2024kds}. We neglect them here, together with other possible flavor physics
signatures~\cite{Glioti:2024hye}.

\begin{figure}
    \centering
    \begin{subfigure}[b]{0.465\textwidth}
        \centering
        \includegraphics[width=\textwidth]{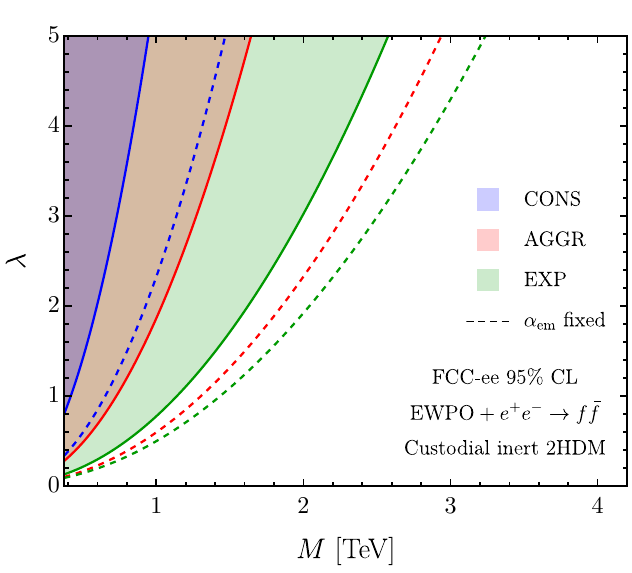}
        \caption{Custodial inert 2HDM.}
        \label{fig:inert2HDM}
    \end{subfigure}
    \hfill
    \begin{subfigure}[b]{0.51\textwidth}
        \centering
        \includegraphics[width=\textwidth]{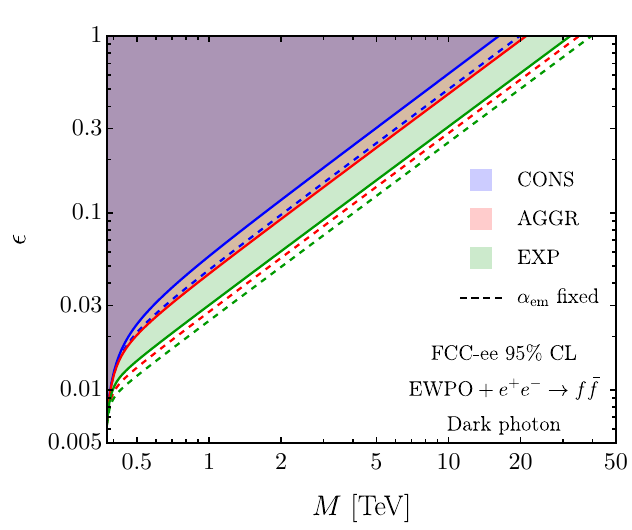}
        \caption{Dark photon.}
        \label{fig:darkphoton}
    \end{subfigure}
    \caption{Projected FCC-ee 95\% CL excluded regions (shaded), marginalizing over the SM inputs. Dashed lines show the corresponding bounds with fixed $\alphaem$. See the text for details.}
    \label{fig:alphaem_models}
\end{figure}

\paragraph{Inert 2HDM.}
A weakly coupled example is the inert 2HDM, a minimal scalar extension
originally motivated by electroweak naturalness and dark
matter~\cite{Barbieri:2006dq}. The model extends the SM by a $Z_2$-odd
scalar doublet $\Phi$ of mass $M\gg v$, with no VEV or Yukawa couplings. The scalar potential reads
\begin{equation}
V_{\Phi} = M^2 |\Phi|^2
+ \lambda_2 |\Phi|^4
+ \lambda_3 |H|^2 |\Phi|^2
+ \lambda_4 |H^\dagger \Phi|^2
+ \frac{\lambda_5}{2} \left[ (H^\dagger \Phi)^2 +  \mathrm{h.c.}\right].
\end{equation}
At 1-loop and leading order in $v^2/M^2$, one
finds~\cite{Barbieri:2006dq,Henning:2014wua}
\begin{equation}
\begin{gathered}
\widehat S=\frac{g^2\lambda_4v^2}{384\pi^2M^2}, \\
\frac{\widehat T}{\widehat S}
=\frac{2(\lambda_4^2-\lambda_5^2)}{g^2\lambda_4},
\quad
\frac{ W}{\widehat S}=\frac{g^2}{10\lambda_4},
\quad
\frac{ Y}{\widehat S}=\frac{g'{}^2}{10\lambda_4}.
\end{gathered}
\label{eq:alphaem_inert_counting}
\end{equation}
Note that $\lambda_{2,3}$ do not enter the oblique parameters at 1-loop, and the custodial limits $\lambda_4=\pm\lambda_5$ cancel the scalar contribution to $\widehat T$ while allowing for nonzero $\widehat S$.
It is useful to define
\begin{equation}
\lambda_{\rm eff,\slashed{\rm CS}}\equiv
\frac{\lambda_4^2-\lambda_5^2}{2\lambda_4},
\qquad
\frac{\widehat T}{\widehat S}=\frac{4\lambda_{\rm eff,\slashed{\rm CS}}}{g^2}.
\end{equation}
Near either custodial branch,
$\lambda_{\rm eff,\slashed{\rm CS}}
\simeq\lambda_4\mp\lambda_5$.
The scalings in \cref{eq:alphaem_inert_counting} then have a simple interpretation: small $|\lambda_4|$ enhances the relative importance of
$ W, Y$, while for larger couplings the
$\widehat T$ bound is weaker only near a custodial branch.
Applying the same criterion as before,
$\widehat S$ gives the strongest oblique bound in all three scenarios
for $|\lambda_4|\gtrsim 4\times10^{-2}$ and
$|\lambda_{\rm eff,\slashed{\rm CS}}|\lesssim0.12$, corresponding to
custodial breaking of order $10\%$ for $O(1)$ quartics. In this regime $\widehat S $ dominates the oblique parameters and the reach can be significantly impacted by the $\alphaem$ degeneracy. We illustrate this in \cref{fig:inert2HDM}, where we set
$\lambda_{\rm eff,\slashed{\rm CS}}=0$ with\footnote{Higgsstrahlung also
depends on $\lambda_3$ at 1-loop. For comparable quartics of $\mathcal{O}(1)$ or smaller, assumed here, we find a weaker individual reach than
$\widehat S$, while Higgsstrahlung can overtake the oblique bounds
for $|\lambda_3|\gg|\lambda|$.
$\lambda_2$ does not enter these observables at this order.}
$\lambda_4=\lambda_5\equiv\lambda$
and restrict the analysis to $M\geq375 \, \mathrm{GeV}$, where the
description in terms of oblique parameters is reliable at all FCC-ee
energies.\footnote{Current LHC searches allow inert scalars with masses as low as $100$ GeV. This $\sqrt{s}/(2M) \gtrsim 1$ regime would require the full 1-loop
amplitudes, together with dedicated direct searches at FCC-ee, and is
beyond the scope of the present work.} The FCC-ee likelihood has been evaluated retaining the full $v^2/M^2$
dependence of the oblique parameters due to the low masses allowed, and marginalizing over all SM input parameters or keeping $\alphaem$ fixed.

\paragraph{Dark Photon.}
As a last example, we consider a massive dark photon $X_\mu$ interacting with the SM exclusively through kinetic mixing with hypercharge,
\begin{align}
    \mathcal{L} \supset
    -\frac{1}{4}X_{\mu\nu}X^{\mu\nu}
    -\frac{\epsilon}{2}X_{\mu\nu}B^{\mu\nu}
    +\frac{M^2}{2}X_\mu X^\mu.
\end{align}
At tree level, integrating out $X_\mu$ modifies the hypercharge gauge boson propagator, generating only the oblique parameter
\begin{align}
     Y \simeq \frac{\epsilon^2 m_W^2}{M^2}.
\end{align}
The model therefore provides a simple realization of the approximate $ Y-\alphaem$ degeneracy discussed earlier. In \cref{fig:darkphoton}, we illustrate its impact on the projected FCC-ee sensitivity in the three scenarios, including the above-pole runs. We retain the full propagator and compare the bounds obtained with fixed and profiled $\alphaem$. For the inert 2HDM, we restrict the analysis to $M\geq 375\,\mathrm{GeV}$ to avoid the regime where on-shell production becomes kinematically accessible and dedicated searches, such as radiative-return ones, provide complementary probes \cite{deBlas:2025gyz}. As $M$ decreases, corrections beyond the leading $ Y$ approximation become increasingly relevant~\cite{Cesarotti:2026kie}, reducing the importance of the approximate degeneracy, as reflected in the convergence of the fixed and profiled $\alphaem$ bounds.

\section{Summary and Conclusions}
\label{sec:conc}

The electroweak precision program of a Tera-$Z$ factory will be limited, for many observables, by the knowledge of the SM parameters entering their predictions rather than by the measurements themselves (\cref{tab:EWPOs}). In this work we have investigated what this implies, first within the SM and then in the presence of new physics.

Within the SM, large parametric uncertainties are not a limitation but rather an opportunity. A simultaneous fit to the projected FCC-ee $Z$- and $W$-pole data determines $\alphas$, $\alphaem$ and $\mt$ with a precision well beyond the independent determinations assumed here (\cref{tab:inputs}). How far beyond depends on theory: the improvement over a lattice determination of $\alphas$ at the $10^{-4}$ level ranges from modest in CONS to a factor of $17$ in EXP, and the indirect top mass precision ranges from $150$~MeV to $12$~MeV. In the latter case, the electroweak fit alone comes within a factor of two of a dedicated $t\bar t$ threshold scan. We note that reaching the EXP precision of $R_b$ would further require a determination of $m_b$ beyond what is currently envisaged.

These determinations, however, hold only if the SM is assumed. New physics whose effect on the EWPOs aligns with that of a parameter variation is absorbed into the fitted value, and its sensitivity is then controlled by the independent determination of that parameter. The scale reach can decrease by factors up to those in \cref{eq:maxLoss}, which grow as the theory uncertainties shrink: the more precise the electroweak fit, the more it relies on external inputs when interpreted beyond the SM. We identified the corresponding directions in the SMEFT and showed that motivated models populate them, as summarized in \cref{tab:summary}. The reported loss in scale reach is considerable relative to the projected improvement, typically about one order of magnitude.

\begin{table}[t]
\centering
\small
\renewcommand{\arraystretch}{1.25}
\setlength{\tabcolsep}{4pt}

\begin{tabular}{@{}c|c|c|c@{\,$|$\,}c@{\,$|$\,}c@{}}
\toprule
Parameter & Aligned new physics & Example
& \multicolumn{3}{c}{Loss in scale reach} \\
& & & CONS & AGGR & EXP \\
\midrule
$m_t$
& $\Delta\rho\simeq 2.22\,\delta g_{\rm eff}^{Zb}$
& \emph{Maximal}, \cref{eq:maxLoss}
& 1.3 & 2.2 & 4.6 \\
 (no $t\bar t$)& & Top partner $\Psi_1$ & 1.3 & 2.2 & 3.0 \\
& & Stops, LH & 1.3 & 2.0 & 1.6 \\
& & Stops, RH ($\Delta\lesssim 0.5$) & 1.2 & 1.9 & 1.9 \\
& & MSSM heavy Higgs doublet & -- & -- & 1.7--1.8 \\
\midrule
$\alphas$
& rescaling of $\Gamma_{\rm had}$
& \emph{Maximal}, \cref{eq:maxLoss}
& 1.2 & 2.4 & 4.1 \\
& & Universal custodial $U+D$ & 1.2 & 2.3 & 1.8 \\
& & Universal custodial $Q$   & 1.2 & 1.8 & 2.0 \\
\midrule
$\alphaem$
& universal shift of $s_{\rm eff}^2$
& \emph{Maximal}, \cref{eq:maxLoss}
& 1.6 & 1.8 & 2.2 \\
& & $\widehat S$: composite Higgs, inert 2HDM
& 1.6 & 1.8 & 1.9 (1.2) \\
& & $ Y$: dark photon
& 1.2 & 1.7 & 1.7 (1.2)\\
\bottomrule
\end{tabular}

\caption{Summary of the approximately flat directions and the associated
losses in scale reach in CONS, AGGR and EXP. For each SM parameter, the
first row gives the maximal loss estimated for exact alignment in
\cref{eq:maxLoss}. The following rows give the losses for the benchmarks discussed in the text. For $m_t$, these compare the mass reach with and
without the $t\bar t$ threshold scan. For $\alphas$ and $\alphaem$, they
compare the reach with the corresponding coupling fixed and profiled
within its independent determination. The $\widehat S$ and $ Y$ entries refer to the individual oblique
directions, with the large-angle Bhabha ratios of \cite{Riembau:2025ppc}
included in the parenthesized EXP values and in the maximal EXP estimate
for $\alphaem$.}
\label{tab:summary}
\end{table}

The top mass is the most consequential case. Correlated corrections to $\Delta\rho$ and to the $Zb\bar b$ vertex are the hallmark of new states coupled to the top quark, and hence of models addressing the electroweak hierarchy problem. A singlet top partner reproduces the SM top mass dependence up to 1-loop in $y_t$, and stops and the heavy Higgs doublet of the MSSM are sufficiently aligned to be affected as well. Without the $t\bar t$ run, the mass reach decreases by up to a factor of 3 for the top partner and by factors of $1.6–2.0$ for stops in AGGR and EXP and for the heavy Higgs doublet in EXP, while the loss is at most
1.3 in CONS. \emph{The threshold scan should therefore be regarded as an integral part of the electroweak precision program, not only as a measurement of top quark properties.}

For $\alphas$ and $\alphaem$, no dedicated FCC-ee run plays the role of the threshold scan, and the sensitivity relies on lattice QCD. For $\alphas$, flavor universal custodial shifts of the quark couplings lose up to a factor of $2.4$ in scale, with the degeneracy partly lifted in EXP by $R_b$ and $R_c$. Determinations of $\alphas$ that do not rely on the hadronic $Z$ and $W$ widths, for instance from event shapes and jet rates, including dedicated runs at lower $\sqrt{s}$~\cite{dEnterria:2025pml}, would not be affected by the same degeneracy and are thus valuable beyond their nominal precision. For $\alphaem$, the degeneracy with $\widehat S$ and $ Y$ is efficiently lifted by large-angle Bhabha scattering at the $Z$-pole~\cite{Riembau:2025ppc}, provided its statistical precision can be matched by the control of systematic and theoretical uncertainties, which strongly motivates dedicated studies.

Finally, combinations of observables in which the leading dependence on a given SM parameter cancels, such as $\mathcal D^t$, $R_{\ell/e}$, $\Gamma_e$ and $\mathcal D^{\rm em}$ isolate the information that is robust against these degeneracies. A global analysis in which the SM parameters and new physics are fitted simultaneously, with all independent determinations included in the likelihood, remains the consistent way to interpret the data.

\acknowledgments
This work was supported by SERI under the ``Swiss High Energy Physics for the FCC" (CHEF) program, and by SNSF under project grant number 10010334. VM is supported by a KCL NMES faculty studentship. VM would like to thank Gino Isidori and the University of Zurich for hospitality while part of this work was carried out. During the preparation of this work, the authors used artificial intelligence in the form of the large language models Claude Opus and Fable (Anthropic) as well as GPT Astra~(OpenAI). It assisted with improving the language and \LaTeX{} typesetting of the manuscript and with cross-checking our computations and figures.

\appendix
\crefalias{section}{appendix}

\section{Input Parameters and Observables}
\label{app:input}

\subsection{Details and Impact}

Expanding the SM predictions to first order in the input shifts gives
\begin{equation}
    \frac{\delta O_i}{O_i^0}
    =
    \kappa_{i,s}^{\rm PS}\,\delta\alphas
    +\kappa_{i,\mathrm{em}}\,\delta\alphaem
    +\kappa_{i,t}^{\rm PS}\,\delta \mt
    +\kappa_{i,Z}\,\delta m_Z,
    \qquad
    \kappa_{i,p}
    \equiv
    \left.\frac{\partial\ln O_i}{\partial p}\right|_{p=p^0},
\end{equation}
with reference inputs
\begin{equation}
    \begin{aligned}
        \alphas^0(m_Z) &= 0.1177,
        & \alphaem^0(m_Z) &= \frac{1}{128.9402},
        \\
        m_t^{\mathrm{pole},0} &= 172.56~\mathrm{GeV},
        & m_Z^0 &= 91.1880~\mathrm{GeV},
        \\
        m_H^0 &= 125.2~\mathrm{GeV},
        & G_F &= 1.166379\times10^{-5}~\mathrm{GeV}^{-2},
        \\
        \alpha_{\mathrm T} &\equiv\alpha(0)
        =\frac{1}{137.035999084}.
    \end{aligned}
\end{equation}
The parametrizations from \cite{Awramik:2003rn, Awramik:2006uz, Dubovyk:2019szj} are evaluated at this common reference
point, taking into account their input normalizations and mixed terms.
Their electromagnetic input $\Delta\alpha$ is converted to
$\alphaem$ using $\alphaem=\alpha_{\mathrm T}/(1-\Delta\alpha)$.
For the top mass, we convert the pole to PS mass with
$m_t^{\rm pole}=m_t^{\rm PS}+S(\alphas)$, assuming negligible conversion errors and using the static PS
subtraction through $\mathcal O(\alphas^4)$ with five massless light
flavors, $\mu_f=\nu=20~\mathrm{GeV}$ and fixed
$\mu_R=91.188~\mathrm{GeV}$
\cite{Beneke:1998rk,Beneke:2013jia,Beneke:2024sfa}.
This gives $m_t^{\rm PS,0}\simeq170.806~\mathrm{GeV}$ and
$B\equiv  dS/d \alphas \simeq25.4~\mathrm{GeV}$. Note that this implies
$\kappa_{i,s}^{\rm PS}
=\kappa_{i,s}^{\rm pole}+B\,\kappa_{i,t}^{\rm pole}$,
while $\kappa_{i,t}^{\rm PS}=\kappa_{i,t}^{\rm pole}$.

The parametric dependence of the $Z$-pole observables is obtained from
\cite{Dubovyk:2019szj}, supplemented by \cite{Awramik:2006uz}
for the charm and strange effective weak mixing angles. The derivatives
of the asymmetries follow from those of the effective weak mixing angles.
For $m_W$, we use the parametrization of \cite{Awramik:2003rn}.

The $R_s$ dependence is derived from the partial width parametrizations
of \cite{Dubovyk:2019szj}. Its relative theory intrinsic and pseudo-observable extraction
uncertainties are taken from $R_c$ and $R_b$, respectively, in the absence of dedicated studies.
Similarly, for $A_{\rm FB}^{0,s}$, the relative intrinsic uncertainty of
$A_{\rm FB}^{0,c}$ and the relative extraction uncertainty of
$A_{\rm FB}^{0,b}$ are used
\cite{deBlas:2025gyz,deBlas:2026vrz}.

For $\Gamma_W$, the dependence is obtained from the CKM unitarity
parametrization of Ref.~\cite{dEnterria:2020cpv}, including the
dependence through the predicted $m_W$.
The available conservative theory projections concern its leptonic
and hadronic partial widths
\cite{deBlas:2025gyz,deBlas:2026vrz};
combining their uncertainties in a conservative way with full positive correlation gives
an intrinsic total width uncertainty of approximately
$0.30~\mathrm{MeV}$, which we add in quadrature to the experimental
uncertainty in CONS.
In AGGR we assume a negligible residual theory contribution, since
no separate aggressive projection is supplied.

For the asymmetries $A_e^{\tau{\rm pol}}$ and $A_\tau^{\tau{\rm pol}}$ we use the projections from $\tau$ polarization alone, since the combined determinations include the information of $A_{\rm FB}^{\ell}$. Their intrinsic theory uncertainty is propagated from that of the leptonic effective weak mixing angle; for $A_\tau^{\tau{\rm pol}}$ we add the extraction uncertainty from the $\tau$-polarization backgrounds~\cite{deBlas:2026vrz}.

To quantify the effect of the bottom and charm mass uncertainties
discussed in \cref{sec:SMfit}, we evolve the low-scale inputs
$\bar m_q(\bar m_q)$ to $m_Z$ using 5-loop QCD running and 4-loop
threshold matching in RunDec~\cite{Herren:2017osy}, and propagate their
uncertainties through the mass corrections to the $Z$ partial widths
of Ref.~\cite{Chetyrkin:1996hm}. Note that varying $\alphas$ at fixed
$\bar m_q(\bar m_q)$ also changes the running masses $\bar m_q(m_Z)$.
For $R_f$ with $f=b,c$, this induces an additional contribution to the
$\alphas$ dependence,
$\Delta\kappa_{f,s} =
\sum_{q=b,c}(\partial\log R_f/\partial\log\bar m_q(m_Z))
(\partial\log\bar m_q(m_Z)/\partial\alphas)$.
We include the analogous contribution for all observables that depend
on the hadronic widths.

We stress that we propagate the input variations only through the SM predictions
for the pseudo-observables. These do not include the input
dependence of the extraction of the pseudo-observables from data, namely of the removal of initial state radiation, of non-resonant $s$-channel photon exchange and its interference with the $Z$, of
$t$-channel contributions (retained instead in the
angular ratios of \cite{Riembau:2025ppc}, see \cref{app:riembau}) and of
the luminosity normalization. This dependence is set by the event selection and fit procedure of the experimental analysis. The sources we use for the experimental and nonparametric theory uncertainties do
not quantify it, so we take their extraction uncertainties as quoted, assuming that they do not already contain this kind of contribution and that it is subleading compared to the ones we consider. A tree-level estimate
indicates indeed that it is the case,
since initial state radiation is governed by $\alpha(0)$ rather than
$\alpha_{\rm em}$ and the non-resonant contributions are suppressed at the pole.
The possible exceptions are $R_e$ and $A_{\rm FB}^{e}$, through $t$-channel
photon exchange; $\sigma^0_{\rm had}$, if the absolute luminosity is obtained
from small-angle Bhabha scattering; the measured quark asymmetries through final state QCD corrections for $\alphas$ (already included instead for the inclusive hadronic ratios \cite{Dubovyk:2019szj}).
A quantitative assessment of these requires a dedicated analysis.

\cref{tab:EWPOs_input_normalized} reports the individual SM input
contributions obtained from the coefficients $\kappa_{i,j}$,
normalized to the experimental uncertainties (EXP), using the priors
specified in the table header and discussed in \cref{sec:SMfit}. 
For completeness, we report in \cref{eq:SMfitCorr} the correlation matrices of the SM fit to $(\alphas,\alphaem,m_t^{\rm PS},m_Z)$ in the CONS, AGGR and EXP scenarios of \cref{tab:inputs}, with and without the $t\bar t$ threshold scan.  In EXP, the beam energy offset $\epsilon$ is marginalized over (see \cref{app:riembau}), with a fitted uncertainty of $7.1$ keV and a correlation of $\approx 0.38$ with $\alphaem$.

\begin{align}
\label{eq:SMfitCorr}
\setlength{\arraycolsep}{3pt}
\begin{array}{l@{\qquad}c@{\qquad}c}
& \text{With }t\bar t & \text{Without }t\bar t
\\[6pt]
\mathrm{CONS:}
&
\begin{pmatrix}
 1     & 0.060 & 0.063 & -0.042 \\
 0.060 & 1     & 0.19  &  0.18  \\
 0.063 & 0.19  & 1     & -0.019 \\
-0.042 & 0.18  & -0.019 & 1
\end{pmatrix}
&
\begin{pmatrix}
 1     & 0.058 & 0.033 & -0.044 \\
 0.058 & 1     & 0.74  &  0.050 \\
 0.033 & 0.74  & 1     & -0.097 \\
-0.044 & 0.050 & -0.097 & 1
\end{pmatrix}
\\[40pt]
\mathrm{AGGR:}
&
\begin{pmatrix}
 1      & -0.033 & 0.096 & -0.15  \\
-0.033  & 1      & 0.15  &  0.66  \\
 0.096  & 0.15   & 1     & -0.071 \\
-0.15   & 0.66   & -0.071 & 1
\end{pmatrix}
&
\begin{pmatrix}
 1     & 0.20  & 0.29  & -0.25  \\
 0.20  & 1     & 0.78  &  0.033 \\
 0.29  & 0.78  & 1     & -0.45  \\
-0.25  & 0.033 & -0.45 &  1
\end{pmatrix}
\\[40pt]
\mathrm{EXP:}
&
\begin{pmatrix}
 1     & -0.15 & 0.049 & -0.31 \\
-0.15  & 1     & 0.15  &  0.64 \\
 0.049 & 0.15  & 1     & -0.12 \\
-0.31  & 0.64  & -0.12 &  1
\end{pmatrix}
&
\begin{pmatrix}
 1     & -0.13 & 0.065 & -0.31 \\
-0.13  & 1     & 0.31  &  0.55 \\
 0.065 & 0.31  & 1     & -0.23 \\
-0.31  & 0.55  & -0.23 &  1
\end{pmatrix}.
\end{array}
\end{align}

\begin{table}[!htbp]
\centering
\renewcommand{\arraystretch}{1.1}

\begin{tabular}{l|c|w{c}{4em}@{\hspace{6.5pt}\ensuremath{|}\hspace{6.5pt}}w{c}{4em}|c|c}
\toprule
 & $\sigma(m_Z)=0.1$ MeV
 & \multicolumn{2}{c|}{$\sigma(m_t^{\rm PS})=6.8\,|\,250$ MeV}
 & $\sigma_{\rm rel}(\alpha_{\rm em})=10^{-5}$
 & $\sigma(\alpha_s)=10^{-4}$
\\
\midrule
\textbf{Obs. }
& $\boldsymbol{\sigma_{m_Z}/\sigma_{\rm exp}}$
& \multicolumn{2}{c|}{$\boldsymbol{\sigma_{m_t}/\sigma_{\rm exp}}$}
& $\boldsymbol{\sigma_{\alpha_{\rm em}}/\sigma_{\rm exp}}$
& $\boldsymbol{\sigma_{\alpha_s}/\sigma_{\rm exp}}$
\\
\midrule

$R_e$
& 0.15
& $<0.1$ & \largeerr{$1.3$}
& 0.67
& \largeerr{7.6}
\\

$R_\mu$
& 0.19
& $<0.1$ & \largeerr{$1.6$}
& 0.83
& \largeerr{9.4}
\\

$R_\tau$
& 0.18
& $<0.1$ & \largeerr{$1.5$}
& 0.79
& \largeerr{8.8}
\\

$R_b$
& $<0.1$
& $0.53$ & \largeerr{$19$}
& 0.27
& 0.97
\\

$R_c$
& $<0.1$
& $0.17$ & \largeerr{$6.4$}
& 0.43
& \largeerr{4.3}
\\

$R_s^\dagger$
& $<0.1$
& $<0.1$ & $0.56$
& $<0.1$
& 0.67
\\

$A_{\rm FB}^e$
& 0.31
& $<0.1$ & \largeerr{$3.2$}
& \largeerr{1.4}
& 0.11
\\

$A_{\rm FB}^\mu$
& 0.37
& $0.10$ & \largeerr{$3.8$}
& \largeerr{1.7}
& 0.13
\\

$A_{\rm FB}^\tau$
& 0.33
& $<0.1$ & \largeerr{$3.4$}
& \largeerr{1.5}
& 0.12
\\

$A_{\rm FB}^b$
& 0.71
& $0.20$ & \largeerr{$7.2$}
& \largeerr{3.2}
& 0.25
\\

$A_{\rm FB}^c$
& 0.44
& $0.12$ & \largeerr{$4.5$}
& \largeerr{2.0}
& 0.16
\\

$A_{\rm FB}^{s\,\dagger}$
& 0.39
& $0.11$ & \largeerr{$4.0$}
& \largeerr{1.8}
& 0.14
\\

$A_e^{\tau{\rm pol}} {}^{\dagger}$
& 0.27
& $<0.1$ & \largeerr{$2.8$}
& \largeerr{1.3}
& $<0.1$
\\

$A_\tau^{\tau{\rm pol}} {}^{\dagger}$
& $<0.1$
& $<0.1$ & $0.29$
& 0.13
& $<0.1$
\\

$\Gamma_Z$
& 0.80
& $0.12$ & \largeerr{$4.5$}
& 0.71
& \largeerr{4.1}
\\

$\sigma_{\rm had}^0$
& 0.12
& $<0.1$ & $0.22$
& $<0.1$
& 0.63
\\

\midrule

$m_W$
& 0.53
& $0.17$ & \largeerr{$6.2$}
& 0.71
& 0.21
\\

$\Gamma_W {}^\dagger$
& $<0.1$
& $<0.1$ & $0.33$
& $<0.1$
& 0.12
\\

\bottomrule
\end{tabular}

\caption{
Impact of input parameter uncertainty normalized to the corresponding experimental uncertainty (EXP), employing the reference determination of \cref{tab:inputs}.
Red cells indicate an individual input-parametric uncertainty at least as
large as the experimental uncertainty, $\sigma_p/\sigma_{\rm exp}\ge1$.
}
\label{tab:EWPOs_input_normalized}
\end{table}

\newpage

\subsection{$\alphaem$ from Large-Angle Bhabha Scattering at the $Z$-pole}
\label{app:riembau}

The angular ratios proposed in Ref.~\cite{Riembau:2025ppc} provide additional
sensitivity to $\alphaem$ at the $Z$-pole. Photon exchange contributes at
tree-level with an angular dependence distinct from resonant $Z$ exchange,
helping distinguish a change in $\alphaem$ from a shift in the effective
weak mixing angle. We include these observables in the simultaneous SM
and NP fit for the EXP scenario, retaining their full dependence on the other SM inputs and on
the Wilson coefficients.

In detail, let $c=\cos\theta$, with $\theta$ measured relative to the incoming
electron, and let $F_{\ell,i}$ and $B_{\ell,i}$ denote the expected numbers
of negatively charged leptons in $c\in[c_i,c_{i+1}]$ and
$c\in[-c_{i+1},-c_i]$ (at this level a forward positron
corresponds to a backward electron). The ratios are
\begin{align}
 \mathcal R_{ee}^i=\frac{F_{e,i}}{B_{e,i}},
 \qquad
 \mathcal R_{e\mu}^i=\frac{F_{e,i}}{F_{\mu,i}}.
 \label{eq:riembau-ratios}
\end{align}
We adopt $125\,\mathrm{ab}^{-1}$ luminosity and the twenty bins of
Ref.~\cite{Riembau:2025ppc}, covering $0<c<0.99$ with width $0.05$
except for the final interval $[0.95,0.99]$. Event numbers are obtained
from the tree-level cross sections, which include the $s$- and $t$-channel
photon and $Z$ exchange for electrons and $s$-channel exchange for muons.
Most of the direct photon sensitivity to $\alphaem$ comes from
$c\gtrsim0.8$, where the forward photon contribution competes with the
$Z$ resonance; the central $\mathcal R_{ee}^i$ bins mainly constrain the
leptonic coupling asymmetry.

For independent Poisson event counts,
\begin{align}
 \frac{\sigma(\mathcal R_{ee}^i)}{\mathcal R_{ee}^i}
 &=\sqrt{\frac{1}{F_{e,i}}+\frac{1}{B_{e,i}}},
 &
 \frac{\sigma(\mathcal R_{e\mu}^i)}{\mathcal R_{e\mu}^i}
 &=\sqrt{\frac{1}{F_{e,i}}+\frac{1}{F_{\mu,i}}}.
 \label{eq:riembau-stat-errors}
\end{align}
At our reference point the relative errors are approximately
$2\times10^{-5}$ centrally and $1.2\times10^{-5}$ in the final bin.
We use these statistical errors in our fit. Ref.~\cite{Riembau:2025ppc}
discusses experimental systematics and checks the effect of NLO rate
corrections on the statistical reach, but does not provide a complete
uncertainty projection for the angular ratios. While absolute luminosity cancels in the ratios, residual experimental
uncertainties associated with angular acceptance and lepton identification,
as well as the theoretical uncertainty on the ratios, remain to be
quantified.
Furthermore, note that the ratios share the forward-electron sample. Their statistical
correlations are
\begin{align}
 \operatorname{Corr}(\mathcal R_{ee}^i,\mathcal R_{e\mu}^j)
 = \delta_{ij}
 \sqrt{\frac{B_{e,i}F_{\mu,i}}
 {(F_{e,i}+B_{e,i})(F_{e,i}+F_{\mu,i})}}.
 \label{eq:riembau-stat-correlation}
\end{align}
The correlation decreases from approximately $0.49$ for small $c$ to $0.01$
in the last bin. While distinct bins are independent in this counting model, the
common experimental systematics can correlate them.
There is also overlap with the leptonic forward-backward asymmetries.
For the same raw electron sample,
\begin{align}
 A_{\rm FB}^{e,\rm raw}
 =\sum_i\frac{F_{e,i}+B_{e,i}}{\sum_j(F_{e,j}+B_{e,j})}
 \frac{\mathcal R_{ee}^i-1}{\mathcal R_{ee}^i+1}.
 \label{eq:riembau-raw-afb}
\end{align}
Since the ``weights'' also enter, this is not an identity involving exclusively
the ratios and $ A_{\rm FB}^{e,\rm raw}$, so they are not 100\% correlated. More importantly, $A_{\rm FB}^{0,e}$ is a pole
pseudo-observable, extracted accounting for the $t$-channel and $s$--$t$
interference contributions and QED radiation
\cite{ALEPH:2005ab}.
Its correlation with the angular ratios therefore depends on the actual
experimental extraction and angular acceptance. The muon asymmetry also
shares the forward muon sample with $\mathcal R_{e\mu}^i$. In the absence of dedicated analyses, our EXP fit neglects
correlations both within the angular ratios and with the standard EWPOs.

\paragraph{SM Input Dependence.} The SM input dependence is different depending on the treatment of
$\Gamma_Z$ in the theoretical predictions of $\mathcal{R}_{ee,e\mu}^i$. We predict the width from the same SM and NP parameters used
for the other EWPOs. As discussed in Ref.~\cite{Riembau:2025ppc}, predicting $\Gamma_Z$
cancels the leading universal top correction to the resonant normalization; the main residual dependence is through the predicted $s_{\rm eff}^2$, as in the leptonic asymmetries.\footnote{Non-universal top corrections to $Zb\bar b$ also survive in
$\Gamma_Z$, but they are suppressed by $\Gamma_b/\Gamma_Z$. The top mass
dependence of $t$-channel $Z$ exchange is numerically subleading.} Given their weaker relative statistical precision, individual
angular bins are less affected than $R_b$ in EXP. With the $t\bar t$ run,
the residual uncertainty becomes negligible. Fixing $\Gamma_Z$ instead
retains both the normalization dependence and requires propagating its
experimental uncertainty.

Predicting the width, however, introduces an appreciable $\alphas$ dependence when the photon and $Z$ contribution are comparable, similarly to what discussed in \cref{sec:alphas}.
The lattice benchmark $\sigma(\alphas)=10^{-4}$ induces relative
shifts of about $4 \times10^{-5}$ in both ratios in the last bin. This sensitivity, even cumulatively, is lower than $R_\ell$ sensitivity on $\alphas$.
The separate evolution from $\alpha(t)$ to $\alphaem$, discussed in
Ref.~\cite{Riembau:2025ppc}, has a subleading $\alphas$ parametric
uncertainty with our lattice prior. For simplicity, in our fit we neglect the momentum dependence of $\alphaem$.

A subtlety is that the beam energy uncertainty in the photon and $Z$ propagators must be treated together with the lineshape
$Z$ mass determination. Defining $\epsilon=\sqrt{s}-m_Z$,
\begin{align}
s-m_Z^2+i\,\frac{s}{m_Z}\Gamma_Z
&= m_Z(2\epsilon+i\Gamma_Z)
   +2i\Gamma_Z\epsilon
   +\mathcal{O}(\epsilon^2).
\label{eq:riembau-detuning}
\end{align}
An offset restores the interference between the resonant $Z$ and
nonresonant photon amplitudes, making the extraction of $\alphaem$
sensitive to this effect. A common
calibration shift instead moves $\sqrt{s}$ and $m_Z$ together and cancels
in $\epsilon$ at the pole. For the fit we therefore vary $m_Z$ at fixed $\epsilon$,
using the $100\,\mathrm{keV}$ mass prior, and introduce a separate
$14\,\mathrm{keV}$ offset prior \cite{FCC:2025lpp}. A complete treatment requires the
joint energy calibration and lineshape covariance, including the residual
correlation between $m_Z$ and $\epsilon$. This energy offset is a
distinct effect from the beam energy spread discussed in
Ref.~\cite{Riembau:2025ppc}.

\paragraph{BSM Dependence.} Beyond the oblique example considered in Ref.~\cite{Riembau:2025ppc},
the ratios are sensitive to operators modifying the $Z$ vertices and four-lepton operators.
At dimension six, $O_{H\ell}^{(1,3)}$ and $O_{He}$ modify the electron
and muon vertices, while $O_{\ell\ell}$, $O_{\ell e}$ and $O_{ee}$
generate contact interactions. Bosonic operators and the operators
entering muon decay also contribute through the electroweak input
relations. Further quark and lepton operators enter through $\Gamma_Z$.
For each ratio, the prediction can be schematically written as
\begin{align}
 \frac{\delta\mathcal R_i}{\mathcal R_i^{\rm SM}}
 ={}&\sum_p\kappa_{ip}\,\delta p
 +\sum_{\ell=e,\mu}\sum_{X=L,R}
 v_{i,\ell X}\,\delta g_X^\ell\big|_{\rm NP}
 \nonumber\\
 &+w_i\,\delta\Gamma_Z\big|_{\rm NP}
 +\sum_a k_{ia}C_a^{4\ell},
 \qquad p=\{\alphas,\alphaem,\mt,m_Z,\epsilon\}.
 \label{eq:riembau-linear-response}
\end{align}
The NP vertex shifts are defined as in \cite{Breso-Pla:2021qoe}, and they also appear in $\delta \Gamma_Z|_{\rm NP}$.
Note that the four-lepton interference with resonant $Z$ exchange vanishes
exactly at the pole for real Wilson coefficients, but the one with the photon $t$-channel does not.

This BSM dependence implies that the angular ratios cannot be automatically replaced by an independent $\alphaem$ prior. However, leptonic pole ratios and asymmetries constrain shifts in the $Z$ couplings, while above-pole fermion pair production constrains four-lepton interactions. Including these measurements alongside $\mathcal{R}_{ee,e\mu}^i$ helps disentangle shifts in $\alphaem$ from NP and allows us to constrain both in the same fit.
To quantify this, \cref{tab:riembau-np-bounds} compares the individual $95\%$ CL bounds for selected SMEFT operators from the combined set $\{ \mathcal{R}_{ee,e\mu}^i \}$ with those from pole EWPOs and above-pole fermion pair production, with the latter based on \cite{Greljo:2024ytg} updated with the latest values of the luminosities from \cite{FCC:2025lpp}. We fix the SM inputs and $\epsilon$ and vary one Wilson coefficient at a time, with NLO EWPOs and 1-loop SMEFT running from $\mu=50$ TeV with the evolution matrix method \cite{Fuentes-Martin:2020zaz}, considering four-lepton operators involving electrons and muons and operators that shift their $Z$ couplings, including $O_{HD}$ and $O_{HWB}$ through the universal shifts. As we can see, the angular ratios give comparable or even stronger bounds for several vertex and four-electron operators. For four-lepton operators involving muons, the reach comes mainly from shifts in the $Z$ couplings induced by RG evolution, with the exception of $O_{ee,1122}$ and as usual $O_{\ell\ell,1221}$. This sensitivity to both $\alphaem$ and NP strongly motivates a dedicated study of their experimental and theoretical uncertainties.

\begin{table}[!htb]
\centering
\begin{tabular}{c|c|c}
\toprule
Operator & $\left\{\mathcal{R}_{ee,e\mu}^i \right\}$ [TeV] & $Z,W$-pole + above pole [TeV] \\
\midrule
$O_{\ell\ell,1111}$  &  32 &  18 \\
$O_{\ell e,1111}$    &  28 &  16 \\
$O_{ee,1111}$        &  30 &  20 \\
$O_{\ell\ell,1122}$  &  24 &  41 \\
$O_{\ell\ell,1221}$  &  70 &  99 \\
$O_{\ell e,1122}$    &   9.9 &  31 \\
$O_{\ell e,2211}$    &  11 &  31 \\
$O_{ee,1122}$        &  9.2  &  33 \\
\midrule
$O_{H\ell,11}^{(1)}$ & 137 & 130 \\
$O_{H\ell,11}^{(3)}$ & 152 & 142 \\
$O_{He,11}$          & 143 & 126 \\
$O_{H\ell,22}^{(1)}$ & 135 & 133 \\
$O_{H\ell,22}^{(3)}$ & 135 & 165 \\
$O_{He,22}$          & 109 & 123 \\
$O_{HD}$             &  56 &  82 \\
$O_{HWB}$            & 134 & 180 \\
\bottomrule
\end{tabular}
\caption{Individual 95\% CL lower bounds on the scale $\Lambda$ in EXP for selected SMEFT operators in the Warsaw basis,
with $C_{O_i}=\Lambda^{-2}$ and fixed SM inputs.
The last column combines $Z,W$-pole EWPOs from \cref{tab:EWPOs} with above-pole observables.}
\label{tab:riembau-np-bounds}
\end{table}

\subsection{$\mathcal{D} ^{\rm em}$}
\label{app:Dem}
As for $m_t$, it is possible to construct a derived parameter in which the leading dependence on $\alphaem$ cancels. We define
\begin{equation}
\begin{aligned}
\mathcal D^{\rm em}
= \Delta\epsilon_3+\frac{c_W^2}{s_W^2}\Delta\epsilon_2
&=\frac{1}{s_W^2}
\left[
c_W^2\,\delta\rho_Z^\ell
-\delta s_{\rm eff}^{2,\ell}
-2c_W^2\,\frac{\delta m_W}{m_W^{\rm SM}}
\right]
\\
&=
\frac{c_W^2}{s_W^2}
\left[
\frac{\delta\Gamma_\ell}{\Gamma_\ell^{\rm SM}}
-2\frac{\delta m_W}{m_W^{\rm SM}}
\right]
+\frac{r_\ell(1+r_\ell^2-8c_W^2r_\ell)}
{4s_W^2(1-r_\ell^2)}
\frac{\delta A_\ell}{A_\ell^{\rm SM}},
\end{aligned}
\label{eq:Nem_definition}
\end{equation}
where the shifts denote total departures from a fixed SM reference prediction, including SM input variations and NP, and $r_\ell = 1 -4 s_{\rm eff} ^{2, \ell}$.
Both the leading $\alphaem$ dependence and the leading quadratic
$\mt$ dependence cancel in this combination.

The quantities in the last line of \cref{eq:Nem_definition} can be
reconstructed from the basic EWPOs of \cref{tab:EWPOs}.
Using the electron channel and propagating their uncertainties gives
$\sigma(\mathcal D^{\rm em})\simeq(21,\,5.2,\,4.2)\times10^{-5}$
for CONS, AGGR, and EXP, respectively.
The residual higher-order dependence on $\alphaem$ and $\mt$ contributes
less than $10\%$ of these uncertainties with the input assumptions of
\cref{tab:inputs}. In EXP without the $t\bar t$ run, the residual
top mass contribution can reach roughly one third of the
$1\sigma$ uncertainty.

For universal NP, \cref{eq:alphaem_oblique_Z} results in
\begin{equation}
\mathcal D^{\rm em} _{\rm NP,universal}
=\widehat S-\frac{ W}{s_W^2}- Y.
\label{eq:Nem_oblique}
\end{equation}
When interpreted one NP parameter at a time, it translates directly into individual constraints on
$\widehat S$ or $ Y$ that are substantially weaker than those
in \cref{fig:SYvEMfit}.
The stronger global fit bounds arise mainly because the $\alphaem$ prior and the $\mathcal{R}_{ee,e\mu}^i$ observables substantially help to lift the flat direction, and because canceling the leading $\mt$ dependence in $\mathcal{D}^{\rm em}$ requires
the leptonic width measurement, whose uncertainty weakens the constraint.

If only the leading $\alphaem$ dependence is to be canceled,
one may instead consider
\begin{align}
\mathcal B^{\rm em}
=-\frac{\delta s_{\rm eff}^{2,\ell}
+2c_W^2\,\delta m_W/m_W^{\rm SM}}{s_W^2},
\qquad
\mathcal B^{\rm em} _{\rm NP, universal}
=\widehat S-\frac{c_W^2}{s_W^2}\widehat T- W.
\end{align}
Using the same electron channel reconstruction as for $\mathcal{D}^{\rm em}$ gives
$\sigma(\mathcal B^{\rm em})\simeq(10   ,\,2.4,\,2.3)\times10^{-5}$
in CONS, AGGR, and EXP, respectively, with the remaining SM inputs
fixed. This combination offers better sensitivity to an individual
$\widehat S$ correction when $\mt$ is independently constrained,
but retains the leading top mass dependence and has no
$ Y$ sensitivity.

\section{Impact of $m_t$ Uncertainty on Linear Standard Model Extensions}
\label{app:LSMEs}
Linear Standard Model Extensions (LSMEs) add a single heavy field with renormalizable interactions linear in that field~\cite{blas_effective_2018,Guedes:2024vuf,gargalionis_linear_2024}. They provide a systematic benchmark for testing how broadly the sensitivity losses identified in \cref{sec:NP} occur. Following \cite{Gargalionis:LSME}, we consider scalar and fermionic LSMEs that can be singlets under $U(2)^5$. We restrict their couplings to SM fermions to the third generation, while retaining the allowed Higgs and gauge interactions. All allowed dimensionless couplings are set to unity and dimension-one couplings to $\SI{5}{\tera\electronvolt}$, held fixed as the heavy mass $M$ is varied.

We perform 1-loop matching at $\mu=M$ and evolve the full matching coefficients, including tree-level and finite 1-loop terms, to $m_Z$. Model predictions are projected onto the $(\Delta\rho_{\rm NP},(\delta g_{\rm eff}^{Zb})_{\rm NP})$ plane using \cref{app:Projection}. The mass bounds use the EWPO likelihood, with the remaining SM inputs marginalized over using the priors of \cref{tab:inputs}.

\subsection*{Top Quark Mass}
\begin{figure}
    \centering
    \includegraphics[width=\linewidth]{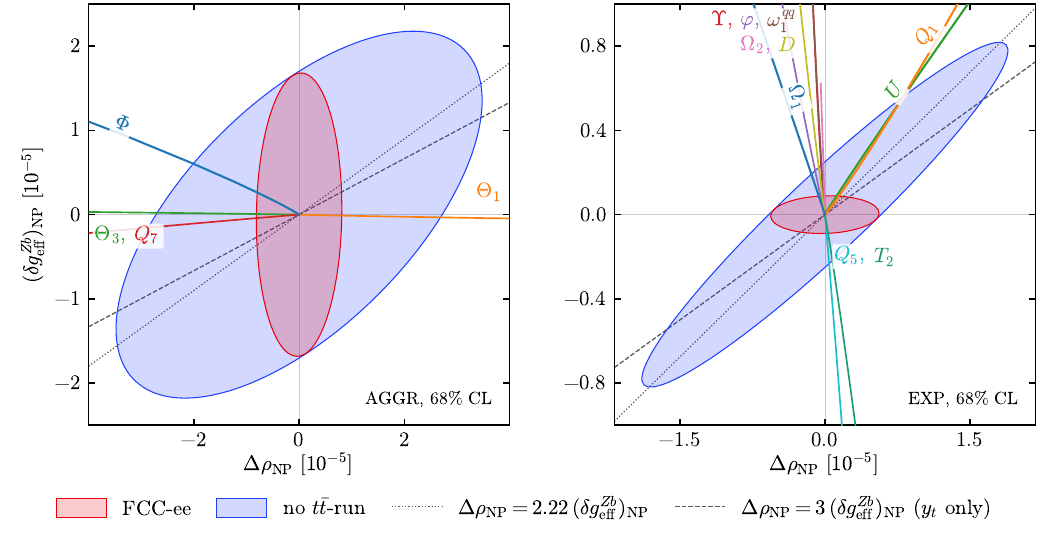}
    \caption{LSME trajectories in the $(\Delta\rho,\delta g_{\rm eff}^{Zb})$ plane for AGGR (left) and EXP (right), overlaid on the $68\%$ CL constraints of \cref{fig:rho_gb_plane}. Only models whose EWPO mass reach decreases by at least a factor $1.5$ without the $t\bar t$ run are shown, each in the scenario with the largest loss. Each trajectory follows increasing mass from $M=1$~TeV towards the origin, with the fixed couplings specified in the text. 
}
    \label{fig:lsme_plane}
\end{figure}

\begin{figure}
    \centering
    \includegraphics[width=\linewidth]{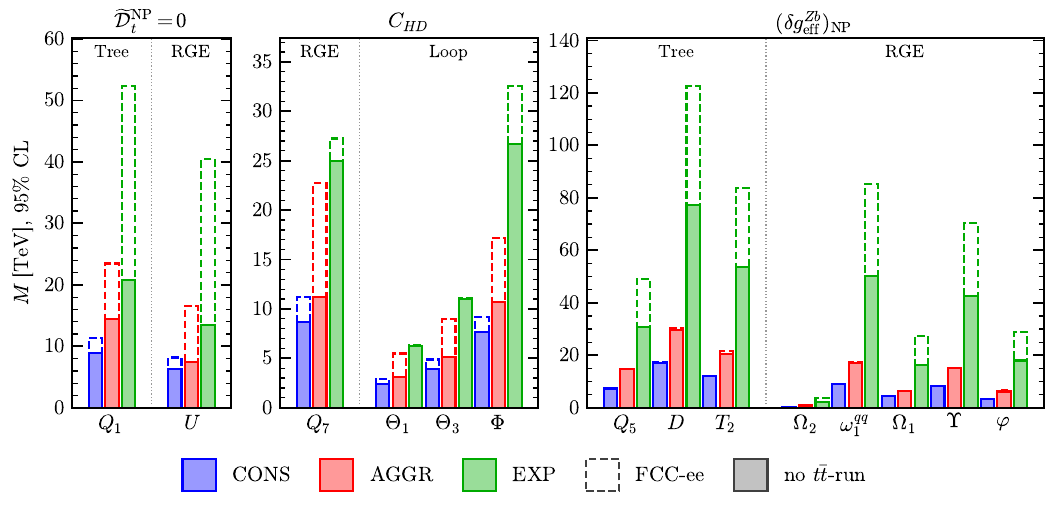}
    \caption{One-sided $95\%$ CL lower mass bounds for the LSMEs of \cref{fig:lsme_plane}, using the EWPO likelihood in CONS, AGGR and EXP. Dashed, open bars include the $t\bar t$ run; solid, filled bars omit it. Models are grouped by approximate alignment with the top mass direction, a predominantly universal correction through $C_{HD}$, or a predominantly bottom vertex correction through $(\delta g_{\rm eff}^{Zb})_{\rm NP}$. Subgroups distinguish tree-level, RG-induced and finite 1-loop contributions. The numerical bounds are listed in \cref{tab:lsme_loss}.}
    \label{fig:lsme_mt_bounds}
\end{figure}

The survey exhibits the three patterns discussed in \cref{sec:mt}: approximate alignment with the correlated top mass dependence, predominantly bottom vertex corrections in EXP, and predominantly $\rho$-parameter corrections in AGGR. \Cref{fig:lsme_plane} shows the projected mass trajectories for models whose reach decreases by at least a factor $1.5$ in one scenario when the $t\bar t$ run is omitted. The corresponding mass bounds and losses are collected in \cref{tab:lsme_loss} and displayed in \cref{fig:lsme_mt_bounds}. 

The vectorlike quarks $U$ and $Q_1$ lie close to the direction $\widetilde{\mathcal D}^t_{\rm NP}=0$. The LSME $U$ with third-generation couplings is the singlet custodial top partner $\Psi_1$ of \cref{sec:mt-direction-custodial-partners}. It remains the most affected model, with losses of $(1.3,2.2,3.0)$ in CONS, AGGR and EXP.

For $Q_1$, the alignment has a different origin. Denoting its new couplings to the right-handed top and bottom by $y_u$ and $y_b$, respectively, the relevant tree-level matching coefficients are~\cite{blas_effective_2018}
\begin{equation}
    [C_{Hu}]_{33} = -\frac{y_u^2}{2 M^2} \qquad  [C_{Hd}]_{33} = \frac{y_b^2}{2 M^2}.
\end{equation}
Here $y_u$ and $y_b$ denote the new-physics couplings, while $y_t$ denotes the SM top Yukawa. The first coefficient contributes to $Z$-pole observables at loop level, mainly from running into $C_{HD}$. The second modifies the right-handed bottom vertex at tree level, with its contribution to $\delta g_{\rm eff}^{Zb}$ weighted by $g_R^{Zb}/g_L^{Zb}$. Starting from the tree-level matching and retaining only $y_t$ in the leading-log running, the two contributions are
\begin{equation}
 \Delta\rho\simeq \frac{v^2}{2}\frac{3|y_t|^2}{2\pi^2}[C_{Hu}]_{33}
\log\frac{m_Z}{M},\qquad
 \delta g_{\rm eff}^{Zb}\simeq-\frac{v^2}{2}\frac{g_R^{Zb}}{g_L^{Zb}}[C_{Hd}]_{33}^{\rm TL}.
\end{equation}
Here $C_{HD}^{\rm LL}$ denotes the coefficient generated by the $y_t$-only running, while TL denotes tree-level matching. The ratio is
\begin{equation}
    r_t = \frac{\Delta \rho}{\delta g^{Zb}_{\rm eff}} = \frac{y_u^2}{y_b^2}\frac{g_L^{Zb}}{g_R^{Zb}}\frac{3 y_t^2}{2\pi^2}\log{\frac{m_Z}{M}},
\end{equation}
which for $M = \SI{1}{\tera\electronvolt}$ and unit couplings gives $r_t = 1.9$, very close to the required $r_t=2.2$. However, the relative size of the two corrections depends on the heavy mass and the ratio of the new couplings, so the approximate alignment is therefore accidental, unlike the leading relation for the custodial singlet. Gauge corrections, finite 1-loop terms and the independent sensitivity to $\delta g_R^{Zb}$ further distinguish the model from a top mass shift. Nevertheless, the mass reach decreases by $(1.3,1.6,2.5)$ in CONS, AGGR and EXP.

In EXP, a second group lies close to the $\delta g_{\rm eff}^{Zb}$ axis. The VLQs $D$, $Q_5$ and $T_2$ generate the relevant vertex corrections at tree level. For $\Upsilon$, $\varphi$, $\omega_1^{qq}$, $\Omega_1$ and $\Omega_2$, the dominant bottom vertex response instead arises through the running of four-quark operators, without a comparably strong universal correction. The mass reach decreases by factors of $1.6-1.8$, consistent with the sensitivity to a predominantly bottom vertex correction discussed in \cref{sec:mt}.

In AGGR, models mainly constrained through $\Delta\rho$ are more strongly affected. These include $Q_7$, whose universal response is generated by running, and $\Theta_1$, $\Theta_3$ and $\Phi$, for which finite 1-loop matching generates custodial-symmetry-breaking corrections. Their mass reaches decrease by factors of $1.6$--$2.0$, while the losses in EXP are much smaller.

The survey confirms that substantial losses are not restricted to models closely aligned with the full top mass dependence. Predominantly $\rho$-parameter corrections in AGGR and bottom-vertex corrections in EXP also show reductions in mass reach of order two.

\begin{table}[t]
\centering
\small
\setlength{\tabcolsep}{4pt}
\begin{tabular}{lccccccccc}
\toprule
 & \multicolumn{3}{c}{CONS} & \multicolumn{3}{c}{AGGR} & \multicolumn{3}{c}{EXP} \\
\cmidrule(lr){2-4}\cmidrule(lr){5-7}\cmidrule(lr){8-10}
\midrule
$m_t$ & with & w/o & ratio & with & w/o & ratio & with & w/o & ratio \\
\midrule
$U$ & 8.2 & 6.3 & 1.3 & \cellcolor{lightred}16.6 & \cellcolor{lightred}7.5 & \cellcolor{lightred}2.2 & \cellcolor{lightred}40.4 & \cellcolor{lightred}13.5 & \cellcolor{lightred}3.0 \\
$Q_1$ & 11.3 & 8.9 & 1.3 & \cellcolor{lightyellow}23.5 & \cellcolor{lightyellow}14.4 & \cellcolor{lightyellow}1.6 & \cellcolor{lightred}52.3 & \cellcolor{lightred}20.7 & \cellcolor{lightred}2.5 \\
$Q_7$ & 11.2 & 8.7 & 1.3 & \cellcolor{lightred}22.7 & \cellcolor{lightred}11.2 & \cellcolor{lightred}2.0 & 27.2 & 25.0 & 1.1 \\
$\Theta_1$ & 2.9 & 2.4 & 1.2 & \cellcolor{lightyellow}5.5 & \cellcolor{lightyellow}3.1 & \cellcolor{lightyellow}1.8 & 6.3 & 6.3 & 1.0 \\
$\Omega_2$ & 0.3 & 0.3 & 1.0 & 0.9 & 0.9 & 1.0 & \cellcolor{lightyellow}3.7 & \cellcolor{lightyellow}2.1 & \cellcolor{lightyellow}1.8 \\
$\Theta_3$ & 4.9 & 4.0 & 1.2 & \cellcolor{lightyellow}8.9 & \cellcolor{lightyellow}5.1 & \cellcolor{lightyellow}1.8 & 11.1 & 11.0 & 1.0 \\
$\omega_1^{qq}$ & 9.2 & 9.1 & 1.0 & 17.3 & 17.2 & 1.0 & \cellcolor{lightyellow}85.3 & \cellcolor{lightyellow}50.2 & \cellcolor{lightyellow}1.7 \\
$\Omega_1$ & 4.5 & 4.5 & 1.0 & 6.5 & 6.5 & 1.0 & \cellcolor{lightyellow}27.4 & \cellcolor{lightyellow}16.4 & \cellcolor{lightyellow}1.7 \\
$\Upsilon$ & 8.2 & 8.1 & 1.0 & 15.2 & 15.1 & 1.0 & \cellcolor{lightyellow}70.3 & \cellcolor{lightyellow}42.6 & \cellcolor{lightyellow}1.6 \\
$Q_5$ & 7.4 & 7.3 & 1.0 & 14.8 & 14.7 & 1.0 & \cellcolor{lightyellow}49.2 & \cellcolor{lightyellow}30.6 & \cellcolor{lightyellow}1.6 \\
$\varphi$ & 3.4 & 3.2 & 1.0 & 6.7 & 6.2 & 1.1 & \cellcolor{lightyellow}28.9 & \cellcolor{lightyellow}18.0 & \cellcolor{lightyellow}1.6 \\
$\Phi$ & 9.2 & 7.6 & 1.2 & \cellcolor{lightyellow}17.1 & \cellcolor{lightyellow}10.7 & \cellcolor{lightyellow}1.6 & 32.5 & 26.7 & 1.2 \\
$D$ & 17.3 & 17.1 & 1.0 & 30.4 & 29.6 & 1.0 & \cellcolor{lightyellow}122 & \cellcolor{lightyellow}77.4 & \cellcolor{lightyellow}1.6 \\
$T_2$ & 12.2 & 11.9 & 1.0 & 21.5 & 20.5 & 1.0 & \cellcolor{lightyellow}83.7 & \cellcolor{lightyellow}53.6 & \cellcolor{lightyellow}1.6 \\
\end{tabular}
\caption{Impact of the top mass determination on the LSME mass reach: one-sided $95\%$ CL lower bounds on $M$ [TeV] ($\Delta\chi^2=2.71$) from the EWPO likelihood, with and without the $t\bar t$ run, and their ratio. All other SM inputs are marginalised over with the priors of \cref{tab:inputs}, using the fixed model couplings specified in the text. Only scalar and fermionic LSMEs losing at least a factor $1.5$ in one scenario are listed. Losses above $2$ are highlighted in red and those between $1.5$ and $2$ in yellow.}
\label{tab:lsme_loss}
\end{table}

\section{Projection onto the $(\Delta\rho_{\rm NP},(\delta g_{\rm eff}^{Zb})_{\rm NP})$ Plane}
\label{app:Projection}

The contours of \cref{fig:rho_gb_plane} come from a fit in which NP enters the EWPOs
through three parameters, each at tree level: $\Delta\rho$, $\delta g_{\rm eff}^{Zb}$ of
\cref{eq:Dt_NP}, and the combination of $\delta g_L^{Zb}$ and $\delta g_R^{Zb}$ orthogonal to
it, which we call $\delta g_\perp^{Zb}$. All quantities in this appendix are NP contributions, so we drop the subscript NP. $R_b$ and the $Z$ widths depend only on $\delta g_{\rm eff}^{Zb}$; the
orthogonal combination changes only $A_{\rm FB}^b$, and it is profiled together with the
SM input parameters.\footnote{Profiling over $\delta g_R^{Zb}$ at fixed
$\delta g_{\rm eff}^{Zb}$ is the same operation, since $\delta g_L^{Zb}$ then moves along with it.
Fixing the orthogonal combination to zero instead would change the contours by less than 1\%.}

\paragraph{Placing a Model in the Plane.}
Call the three fit parameters
$p=(p_1,p_2,p_3)=(\Delta\rho,\,\delta g_{\rm eff}^{Zb},\,\delta g_\perp^{Zb})$. At tree level they
shift each observable linearly, by $\sum_jJ_{ij}\,p_j$, where the constant
$J_{ij}=\partial O_i/\partial p_j$ is the shift of observable $O_i$ per unit of $p_j$; for example
$\partial m_W/\partial\Delta\rho=m_W\,c_W^2/[2(c_W^2-s_W^2)]$. A model instead shifts the
observables by some $\delta O_i$, through all its Wilson coefficients at $\mu=m_Z$ and through
1-loop matrix elements such as those in \cref{eq:mt-direction-eft-amplitudes}. We place it at
the point $p$ that the fit of \cref{fig:rho_gb_plane} would return if the model were realized,
i.e.\ the point that minimizes
\begin{equation}
 \chi^2(p)=\big(\delta O-Jp\big)^T\,\Sigma^{-1}\big(\delta O-Jp\big),
 \label{eq:projection-chi2}
\end{equation}
with $\Sigma$ the covariance matrix of the observables in the given scenario. This is a linear
least-squares fit, whose solution is
\begin{equation}
 p=\big(J^T\Sigma^{-1}J\big)^{-1}J^T\Sigma^{-1}\,\delta O\,.
 \label{eq:projection}
\end{equation}
Here $\delta O$ is computed with the 1-loop SMEFT predictions of \cite{Biekotter:2025nln}, and
the SM inputs are kept at their reference values: if $m_t$ were allowed to vary, it would absorb
part of the model's effect, which is the degeneracy the figure is meant to show. The minimum
value $\chi^2_\perp=\chi^2(p)$ is the part of the model's $\chi^2$ that no point of the plane
reproduces; it measures how faithful the plane is for that model.

\paragraph{Closed Formulas.}
If only the top quark loops of order $y_t^2$ are kept in the 1-loop predictions (the limit
$m_Z^2/m_t^2\to0$), \cref{eq:projection} reduces to closed formulas. These give the colored
regions of \cref{fig:rho_gb_plane}:
\begin{align}
 \Delta\rho&=\widehat T-\widehat S
 +\frac{y_t^2v^2}{16\pi^2}\Big[6\ell_t\big(C_{Hq}^{(1)}-C_{Hu}\big)+3C_{Hq}^{(3)}\Big],
 \label{eq:proj-rho}\\
 \delta g_L^{Zb}&=-\frac{v^2}{2}\big(C_{Hq}^{(1)}+C_{Hq}^{(3)}\big)
 +\frac{y_t^2v^2}{16\pi^2}\Big[\ell_t\big(C_{Hq}^{(1)}-C_{Hq}^{(3)}\big)
 -\Big(\frac{\ell_t}{4}-\frac18\Big)C_{Hu}-\frac32\,\ell_t\,C_{qu}^{(1)}\Big],
 \label{eq:proj-gL}\\
 \delta g_R^{Zb}&=-\frac{v^2}{2}\,C_{Hd}+\frac{y_t^2v^2}{16\pi^2}\,\frac32\,\ell_t\,C_{qd}^{(1)},
 \label{eq:proj-gR}
\end{align}
with $\ell_t=\log(m_Z^2/m_t^2)$, $y_t^2v^2=2m_t^2$ and $\delta g_{\rm eff}^{Zb}$ from \cref{eq:Dt_NP}.
All coefficients are taken at $\mu=m_Z$, after 1-loop running of the full matching, finite terms
included. The brackets formally need only tree-level coefficients; the full ones also capture the
$C_{Hq}^{(1)}$ and $C_{Hu}$ that the heavy doublet generates through running. In the Higgs currents $C_{Hf}$ ($f=q,u,d$)
only the third-generation excess $[C_{Hf}]_{33}-[C_{Hf}]_{11}$ enters; the universal part goes into
$\widehat S$ and $\widehat T$. The four-quark coefficients are the purely third generation entries. For
$C_{Hq}^{(1)}=-C_{Hq}^{(3)}=C_{Hq}^-/2$ and $C_{Hu}=0$, \cref{eq:proj-rho,eq:proj-gL} reduce to
\cref{eq:mt-direction-eft-amplitudes} at $\mu=m_Z$.

\paragraph{Oblique Part.}
$\widehat T$ and $\widehat S$ are the oblique parameters of the SILH basis~\cite{Giudice:2007fh},
written in Warsaw coefficients. In the Warsaw basis, universal effects appear in $C_{HD}$ and $C_{HWB}$ or, after
the equations of motion, partly as universal vertex corrections, Higgs currents equal in all
generations~\cite{Wells:2015uba}, as in our stop and heavy-doublet matching. Reading these off the
first generation, which is purely universal for models coupling directly only to the third,
\begin{align}
 \widehat T&=v^2\Big(-\frac12\,C_{HD}+6\,[C_{Hq}^{(1)}]_{11}\Big),\label{eq:proj-T}\\
 \widehat S&=\frac{c_W}{s_W}\,v^2\,C_{HWB}
 +m_W^2\Big(\frac{4}{g^2}\,[C_{Hq}^{(3)}]_{11}+\frac{12}{g'^2}\,[C_{Hq}^{(1)}]_{11}\Big).\label{eq:proj-S}
\end{align}
The current terms are not an extra contribution: they return to $\widehat S$ what the equations of
motion moved into the currents,\footnote{With the operators $O_W$ and $O_B$ of
\cite{Giudice:2007fh}, $\widehat S=m_W^2(c_W+c_B)$, and the equations of motion turn them into
currents with $C_{Hq}^{(3)}=g^2c_W/4$ and $C_{Hq}^{(1)}=g'^2c_B/12$ in every generation.} and the
$[C_{Hq}^{(1)}]_{11}$ term removes the accompanying piece of $C_{HD}$. Without currents they reduce
to $\widehat T=-\tfrac{v^2}{2}C_{HD}$ and $\widehat S=\tfrac{c_W}{s_W}v^2C_{HWB}$. We neglect
$ W$ and $Y$, whose currents would otherwise enter \cref{eq:proj-S}.

$\widehat S$ appears in \cref{eq:proj-rho} because the observables that fix $\Delta\rho$ respond to
it almost as to $\Delta\rho=-\widehat S$: the asymmetries as to $-\widehat S/c_W^2$, $m_W$ as to
$-2\widehat S\,s_W^2/c_W^2$ (\cref{eq:alphaem_oblique_Z}). Projecting a pure $\widehat S$ gives
$\Delta\rho=-1.00$, $-1.05$ and $-0.98$ per unit of $\widehat S$ in CONS, AGGR and EXP.

\paragraph{Accuracy.}
On the grids of \cref{fig:rho_gb_plane}, \cref{eq:proj-rho,eq:proj-gL,eq:proj-gR} reproduce the
projection \eqref{eq:projection} to a median of 3--8\% in $\Delta\rho$ for the stops and $\Psi_1$,
10\% for $\Psi_6$ and about 20\% for $\Psi_9$ and the heavy doublet, and 1--8\% in
$\delta g_{\rm eff}^{Zb}$. Inside the panels no point moves by more than $0.25\,\sigma$
($0.5\,\sigma$ for $\Psi_6$), with $\sigma$ the uncertainty without the $t\bar t$ scan; tree-level
terms alone would misplace $\Delta\rho$ by 13--80\%. The exception is $\Psi_9$ at small coupling,
where gauge contributions dominate and more than 10\% of the model's $\chi^2$ lies outside the
plane. There, and to a lesser degree for right-handed stops at large splitting, neither the plane
nor the formulas describe the model well.


\bibliographystyle{JHEP}
\bibliography{refs}

\clearpage

\end{document}